# What a virtual stain reads from the specimen and what it fills in from training

Pholpat Durongbhan[1,*], Kosaku Kurata[1], Taiji Adachi[2], Jeonghyun Kim[1,*]

[1] Department of Mechanical Engineering, Graduate School of Engineering, Kyushu University, Fukuoka, Japan
[2] Department of Biosystems Science, Institute for Life and Medical Sciences, Kyoto University, Kyoto, Japan

* Corresponding authors: Pholpat Durongbhan, p.durongbhan@kyudai.jp, and Jeonghyun Kim, jkim@mech.kyushu-u.ac.jp, Department of Mechanical Engineering, Graduate School of Engineering, Kyushu University, Fukuoka 819-0395, Japan.

E-mail addresses and ORCID iDs:
p.durongbhan@kyudai.jp, 0000-0002-5164-3482 (P. Durongbhan);
kurata@mech.kyushu-u.ac.jp, 0000-0002-3261-5363 (K. Kurata);
adachi@infront.kyoto-u.ac.jp, 0000-0001-5280-4156 (T. Adachi);
jkim@mech.kyushu-u.ac.jp, 0000-0002-3157-3878 (J. Kim).

Images and scored results: https://doi.org/10.5281/zenodo.25549612. Code and trained models: https://github.com/PDurongbhan/label-free-spheroid-recovery, archived at https://doi.org/10.5281/zenodo.25549496. The supplementary information is appended after Table 1.

# Abstract

Virtual staining predicts the stained counterpart of an unstained image. Predictions may look convincing and score well even when parts are filled in from training and not read from the specimen. However, measurements from filled-in regions may miss changes caused by disease or treatment. This work shows that a virtual stain can reproduce local detail in one region while filling in another from training. The spatial input ablation strategy introduced here trains separate models on human mesenchymal stem cell spheroids as brightfield information is progressively restored. The outline alone is sufficient to predict their characteristic bright rim and dark core in actin filament staining. Restoring interior texture improves prediction of nuclei but adds little for actin filaments. In two independent mouse spheroid datasets with relatively brighter actin filament cores, models given the full image follow local detail at the rim but retain the dark core, overstating the shell-to-core ratio roughly two- to fivefold. Conventional scores largely miss an error of this size. The predicted ratio depends on the network’s convolutional receptive field but not consistently on the training spheroids’ average filamentous actin distribution. For quantitative comparisons, virtual stains should be tested on specimens known to differ in the measured feature.

# Introduction

Virtual staining uses an image of a specimen acquired without a particular stain to predict how it would appear with that stain. In histology, haematoxylin and eosin (H&E) staining has been predicted from brightfield images of unstained tissue sections[1]. Virtual stains are also used for quantitative analysis[2]. In breast tissue, Bai et al. (2022) compared nuclear counts and connectedness of membrane staining in virtual and conventional HER2 stains of the same sections[3]. In three-dimensional stem cell cultures, Atwell et al. (2023) used predictions of nuclear fluorescence from brightfield images to track individual nuclei during differentiation[4].

However, a predicted image is not a measurement of the stained specimen. Part of it is read from the input image of the specimen, while the rest is filled in. Filling in is expected, since a model draws on what it learnt during training to predict what it does not read from the image[5]. Measurements in the filled-in regions may therefore reflect the training specimens more closely than the specimen being examined. If disease or treatment alters staining[6] in a region filled in from training, that change may go undetected[7].

In image reconstruction, a model of the imaging process can help establish which features are recoverable from the measurements[8]. In computed tomography, Bubba et al. (2019) trained a neural network to predict edge information missing from the acquired projections[9]. In magnetic resonance imaging, Bhadra et al. (2021) separated a reconstructed image into two components according to whether each could be recovered reliably from the measurements[10]. This distinction was used to locate false structures when reconstructing paediatric brain images. The influence of the training images can also be examined by varying the training set while keeping the input image fixed. Cohen et al. (2018) trained networks to predict one magnetic resonance contrast from another and reported that a tumour could appear or disappear in the prediction depending on the proportion of images containing tumours in the training set for the contrast being predicted[11].

Conversely, the input image can be varied to examine what the model reads from the specimen. In virtual fluorescence staining, the brightfield image and the fluorescence image arise from different sources of contrast. How much information a brightfield image contains about the distribution of a particular protein may therefore be difficult to establish[12,13]. Ben Nedava et al. (2026) instead introduced noise into selected regions of the brightfield image to identify those on which a trained model relied[14]. A complementary approach would be to compare predictions from separate models trained and tested with and without the texture in a given region.

Both approaches can show that a model draws little information from a region, but not whether its prediction there would hold for a specimen that stains differently. If the staining pattern in that region is typical of the training specimens, the prediction may agree closely with the acquired image of the stained specimen (the ground truth) even when the brightfield texture is withheld. Conventional scores, such as Pearson correlation and the structural similarity index, measure agreement over the image as a whole[15] and may give little indication of whether this has occurred[16,17]. Testing the model on specimens that stain differently in this region may help distinguish what was read from what was filled in.

In histology, two tissue sections may have similar overall densities of labelled nuclei but differ in how these nuclei are distributed between layers[18]. For a comparison between layers, the virtual stain would need to reproduce this difference. A prediction could reproduce the overall density in both sections while missing the patterns specific to each layer. In spheroids, a similar comparison can be made within a single optical section[19,20]. Fluorescence can vary along the rim as well as from the rim to the core[21]. Paired brightfield and fluorescence images of the same section would allow local variations in fluorescence and the relative brightness of the rim and the core to be assessed separately.

Which specimens provide an informative test depends on what is to be measured from the virtual stain. For some stains, it may be enough to compare spheroids of the same cell type at different passage numbers or culture ages. In spheroids of mouse chondrocyte precursors, for example, type X collagen staining was concentrated near the surface on day 2 of culture. On days 7 and 14, it extended throughout the section[22]. For others, an informative comparison can also be made across cell types. In spheroids of human bone marrow mesenchymal stem cells (hMSC), filamentous actin (F-actin) has been observed prominently near the surface[23], where its organisation changes with osteogenic culture conditions[24]. In the optical sections used in this study, mouse pre-osteoblast (MC3T3-E1) and mouse chondrocyte precursor (ATDC5) spheroids showed stronger F-actin fluorescence in the core relative to the rim than hMSC spheroids.

In this work, a spatial input ablation strategy is introduced to examine what a virtual stain reads from the specimen and what it fills in from training. Starting with the spheroid outline alone, brightfield information is progressively restored, and a separate model is trained at each stage. Each prediction is compared with the corresponding fluorescence image, with local agreement and the shell-to-core ratio assessed separately. In hMSC spheroids, restoring brightfield texture in the interior does little to improve the prediction of F-actin. The mouse spheroid images, in which the F-actin cores were relatively brighter, therefore provide an informative test. Given the full brightfield image, the model trained on hMSC spheroids follows local variations along the rim but retains the dark core typical of its training specimens and overestimates the shell-to-core ratio. These findings suggest that test specimens should differ in the feature being measured, particularly in regions from which the model draws little information.

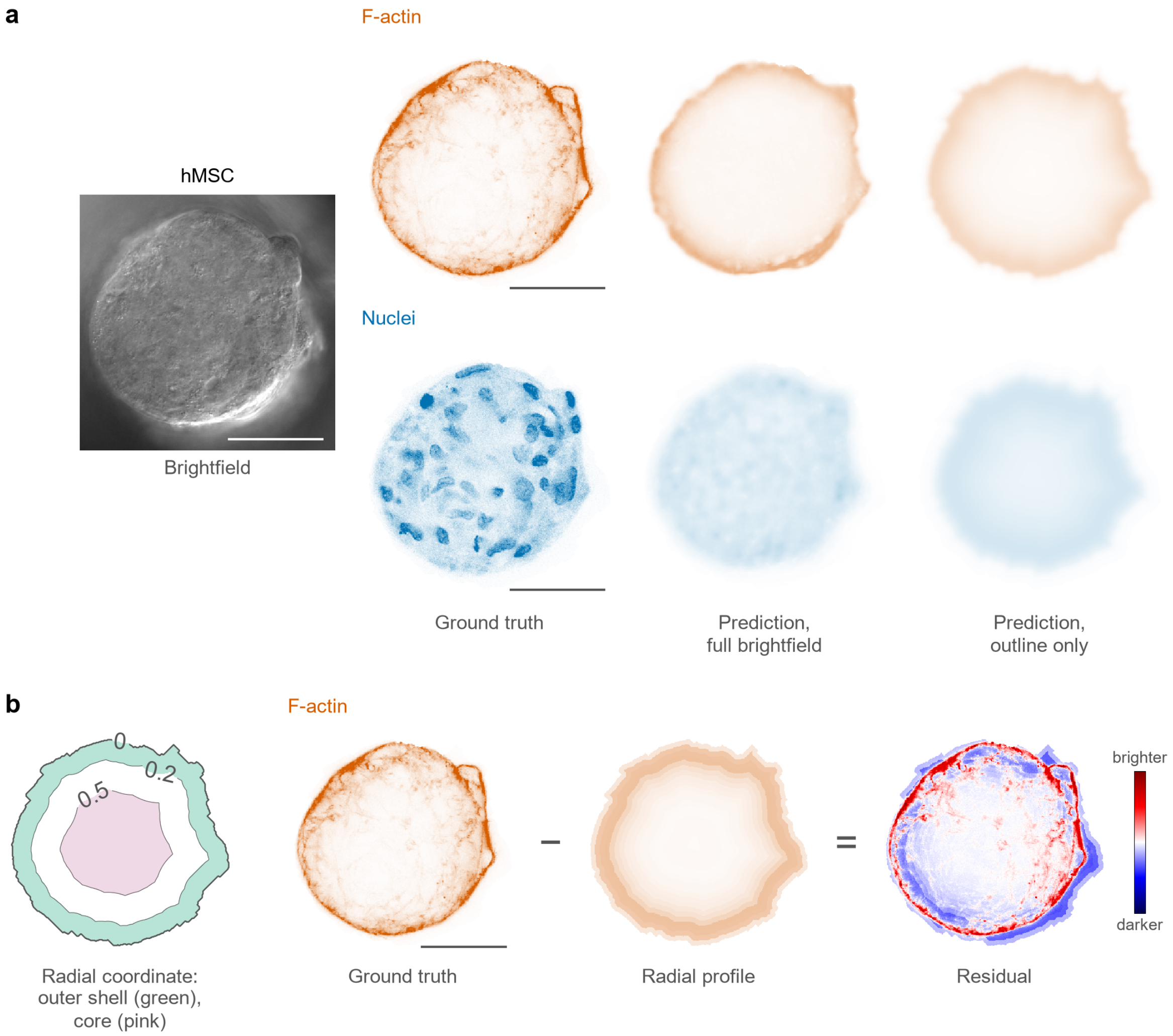

**Fig. 1 |** Radial organisation of measured and predicted fluorescence in an exemplar hMSC spheroid. (a) Transmitted-light brightfield image with F-actin and nuclei fluorescence images of the same optical section, as acquired (ground truth) and as predicted by the full-brightfield model and the outline-only model. The outline-only model received only the spheroid outline. Both models were trained at the primary initialisation on sections acquired on the other five imaging days. White represents zero normalised fluorescence and the full stain colour represents 1. Predictions are shown on the same scale without further rescaling. (b) Radial coordinate derived from the brightfield image, running from 0 at the spheroid outline to 1 at the deepest point of the section, with the outer shell (green, $\rho \leq 0.2$) and the core (pink, $\rho \geq 0.5$). The radial profile replaces each pixel of the F-actin image with the mean intensity of the pixels at a similar distance from the outline. Subtracting this profile from the image gives the residual. Thus, the residual shows where the section is brighter (red) or darker (blue) than the profile. Scale bars, 50 μm.

# Results

## Conventional scores indicate agreement in the training cell type

F-actin and nuclear fluorescence were predicted for 30 optical sections from 27 hMSC spheroids imaged on six days. In these sections, F-actin fluorescence generally formed a bright layer just inside the outline and faded towards the centre, leaving a characteristically dark core, whereas nuclei were distributed throughout the section (Fig. 1a). Sections from each imaging day were held out in turn and predicted by a model trained on sections from the other five.

Unless stated otherwise, the model was a standard U-Net, a convolutional network that maps an input image to an output image of the same size (Methods).

Both visual inspection and conventional scores indicated agreement between the predictions and the ground truth for both targets (Fig. 1a; Supplementary Fig. 1). The median Pearson correlation was 0.72, the structural similarity index (SSIM) 0.56, and the normalised root mean squared error (NRMSE) 0.14 for F-actin. The corresponding values for nuclei were 0.62, 0.49, and 0.13 (Supplementary Table 1). However, a model that received only the outline of each spheroid already reached a median Pearson correlation of 0.59 for F-actin and 0.56 for nuclei, against 0.72 and 0.62 for the model that received the full brightfield image (Supplementary Table 1). The outline alone therefore accounted for much of the agreement measured by Pearson correlation. However, these scores could not establish where in the spheroid the additional brightfield information improved the prediction.

## The same image is read differently for F-actin and nuclei

To determine where in the spheroid the full brightfield image improved prediction over the outline alone, a radial coordinate $\rho$ was derived from the brightfield image, running from 0 at the spheroid outline to 1 at the deepest point of the section (Fig. 1b). The F-actin profiles of the hMSC spheroids were used to define two regions. These were an outer shell ($\rho \leq 0.2$) extending from the rim and containing the brightest layer, and a core ($\rho \geq 0.5$) beginning where the signal levels off (Methods). The interior ($\rho > 0.2$) comprises the core and the region between the outer shell and the core. The same radial coordinate is used to construct the radial profile of an image by assigning each pixel the mean intensity of all pixels with approximately the same value of $\rho$. Subtracting this profile from the image gives the residual, which records where the image is brighter or darker than that average.

To compare how closely the two models reproduced local variations in fluorescence, local agreement was measured by residual correlation ($r_{\mathrm{res}}$), defined as the Pearson correlation between the residuals of the prediction and the ground truth (Eq. 2). This measures whether regions that are brighter than average for their distance from the outline are also brighter than average in the prediction, irrespective of the general radial trend. For nuclei, the residuals were computed from density fields, since the brightfield image does not resolve individual nuclei. Density fields were obtained by smoothing both the prediction and the ground truth over about one nuclear radius (Methods). The measure was validated on ground-truth images purposefully altered in known ways, as reported below. In this work, an improvement in local agreement over the outline-only model indicates that the prediction reads information from the specimen. Where this improvement is small, the prediction may largely be filled in from training.

In hMSC spheroids, both predictions followed the specimen mainly in the outer shell. The residual correlation of the full-brightfield model exceeded that of the outline-only model in every one of the 30 optical sections for both targets, with medians of 0.48 against 0.16 for F-actin and 0.33 against 0.13 for nuclei (Fig. 2b, c). Within the outer shell, the median gain in residual correlation of the full-brightfield model over the outline-only model was +0.309 for F-actin, against only +0.043 within the core. For nuclei, the median gain in residual correlation was +0.261 within the outer shell, against only +0.053 within the core (Supplementary Table 1). Local variation in the core was also underestimated. The standard deviation of the predicted residual in the core was 28.5 per cent of the corresponding ground-truth value for F-actin and 40.1 per cent for nuclei. For both stains, the full brightfield image therefore improved local agreement mainly in the outer shell.

The preceding comparison identified where in the predicted image local agreement improved. Spatial input ablation was then used to determine which regions of the brightfield image contributed to this improvement. A separate model was trained on each of five versions of the input image (Fig. 2a). Residual correlation was then compared across the five models over the whole optical section (Supplementary Fig. 2). At Step 1, the spheroid outline was represented by the distance of each pixel inside the spheroid from its boundary. Step 2 added the surroundings. Step 3 replaced the distances inside the spheroid with the radial profile of the brightfield image. Step 4 restored the local brightfield texture in the outer shell, and Step 5 used the full, unmodified image. The outline-only model (Step 1) served as the baseline for the other four models, including the full-brightfield model (Step 5).

For F-actin, the dominant cue was the texture of the outer shell (Fig. 2b). Restoring that texture to the radially averaged input (Step 3 to Step 4) raised residual correlation in all 30 hMSC optical sections, by a median of +0.36. Restoring the texture of the interior as well (Step 4 to Step 5) added a median of only +0.06 (Supplementary Table 2), and adding the surroundings outside the outline (Step 1 to Step 2) raised residual correlation in only 11 of 30 sections.

To examine whether the limited contribution of the interior was specific to F-actin, nuclear fluorescence was predicted from the same brightfield images. Restoring the outer-shell texture (Step 3 to Step 4) raised residual correlation by a median of +0.16. In the section shown in Fig. 2c, the predicted nuclear fluorescence formed a ring with an empty centre at Step 4 and extended into the centre when the interior texture was restored at Step 5. Across the 30 sections, this step raised residual correlation by a median of +0.20, with an increase in 27 sections (Supplementary Table 2).

In contrast, the dark interior of the F-actin prediction depended little on the brightfield texture in that region. The distribution of the two stains in hMSC spheroids was particularly suited to examining this behaviour. Within the same optical sections, F-actin fluorescence showed a pronounced contrast between the bright outer shell and the dark core, whereas nuclei were distributed throughout (Fig. 1a). To quantify this contrast for both stains, the mean fluorescence intensity in the outer shell was divided by that in the core, giving the shell-to-core ratio (Eq. 3).

Across the 30 hMSC optical sections, the median measured ratio was 6.5 for F-actin and 0.77 for nuclei. The outline-only model already reproduced the bright outer shell and dark interior characteristic of F-actin staining in these spheroids (Fig. 1a). The predicted F-actin shell-to-core ratio tracked the measured ratio about as closely with the full brightfield image as with the outline alone (Spearman rank correlations of 0.63 and 0.58), whereas for nuclei the rank correlation was higher with the full brightfield image (0.87 against 0.65, Supplementary Table 1). However, a dark F-actin core is also typical of hMSC spheroids, so these sections could not show whether the darkness of the predicted core had been read from each specimen or filled in. To distinguish between these possibilities, the models had to be tested on spheroids with more F-actin in the interior.

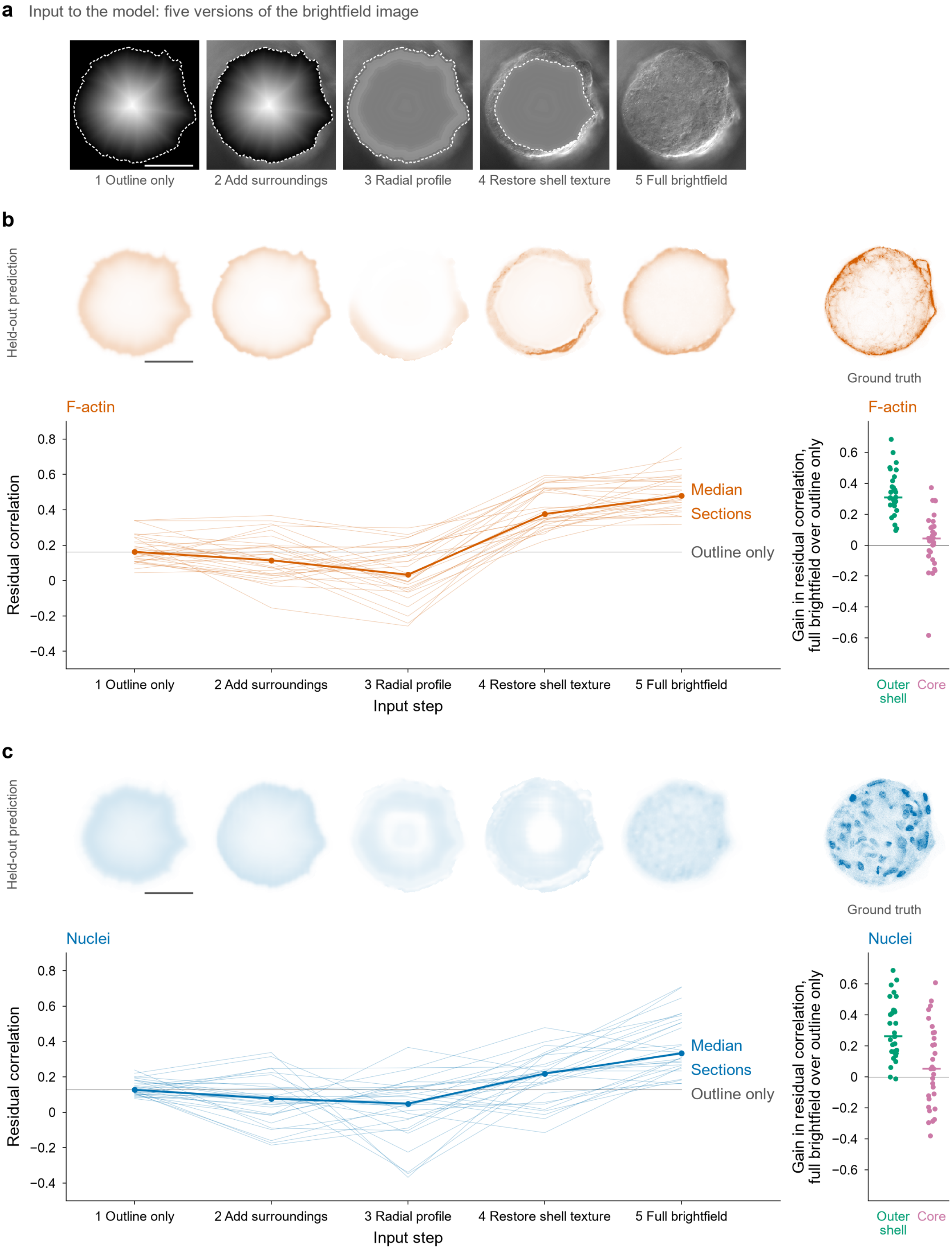

**Fig. 2 |** Residual correlation across the five steps of spatial input ablation in held-out hMSC sections ($n = 30$). (a) The five inputs prepared from the brightfield image of an exemplar optical section, from the outline alone (Step 1) to the full brightfield image (Step 5). The white dashed line marks the edge of the region altered in each step. This edge is the outline in Steps 1 to 3 and the inner edge of the outer shell in Step 4. (b, c) F-actin (b) and nuclei (c) of the same section as predicted at each step, with its ground truth, on one intensity scale. Each section was predicted by models trained on sections acquired on the other five imaging days. The larger plots show residual correlation over the whole section at each step. Thin lines follow individual sections, the thick line shows the

median, and the grey line marks the median at Step 1. The smaller plots show the gain in residual correlation from Step 1 to Step 5 within the outer shell and the core. Each point represents one section, with positive values indicating closer local agreement at Step 5. Bars show medians. For nuclei, residual correlation was computed on density fields (Methods). Scale bars, 50 μm.

## F-actin predictions remain dark in brightly stained cores

Two separately acquired cohorts of mouse spheroids provided this opportunity (Table 1). In the acquired optical sections, both MC3T3-E1 and ATDC5 spheroids showed stronger F-actin fluorescence in the interior relative to the rim than hMSC spheroids. The median measured F-actin shell-to-core ratio was correspondingly lower, at 0.88 in the 11 MC3T3-E1 sections and 2.73 in the 7 ATDC5 sections. By contrast, the median nuclear ratios of 0.76 and 0.85, respectively, were similar to that of hMSC spheroids. The models trained on all 30 hMSC sections were applied to both cohorts without retraining. Throughout the Results, paired values for the test cell types are given in the order MC3T3-E1 and ATDC5. Unless stated otherwise, the values are from the primary initialisation (seed 0, the random starting point of training, fixed in advance).

In both test cell types, the F-actin model still read the outer shell (Fig. 3a; Supplementary Fig. 3). The full-brightfield model achieved a higher residual correlation than the outline-only model in 17 of the 18 sections. Its median residual correlation was 0.35 in MC3T3-E1 and 0.29 in ATDC5 (Fig. 3b; Supplementary Table 1). The gain in residual correlation came mainly from the outer shell, where the median gains were +0.238 and +0.221 (Fig. 3c).

In the core, the F-actin predictions followed the specimen little more closely than the outline-only predictions did. The median F-actin gain in residual correlation over the outline-only model was only +0.020 and +0.009 in the core (Fig. 3c), and the standard deviation of the predicted residual in the core was 8.8 and 7.8 per cent of the corresponding ground-truth values.

Despite following the local F-actin pattern along the rim, the model overestimated the shell-to-core ratio in all 18 test sections. At the primary initialisation, the model predicted a brighter outer shell in all 11 MC3T3-E1 sections, although the core was brighter in six (Supplementary Fig. 3a). The median predicted ratios were 6.95 in MC3T3-E1 and 11.17 in ATDC5 (Fig. 4a, c). To quantify the error in radial placement, the predicted shell-to-core ratio was divided by the measured ratio for each optical section. The median of these values is reported for each cell type (Methods). A value of 1 indicates agreement between the two ratios, whereas a value above 1 gives the factor by which the prediction overestimates the ratio. A value below 1 indicates that the model underestimates the shell-to-core ratio.

At the primary initialisation, the model overestimated the F-actin shell-to-core ratio by a median factor of 4.5 in MC3T3-E1 and 3.8 in ATDC5. Across the ten initialisations, the median error ranged from 2.1 to 4.8 in MC3T3-E1 and from 1.6 to 3.8 in ATDC5, with medians of 3.41 and 1.98, respectively. In each run, the predicted ratio exceeded the measured ratio in 16 to 18 of the 18 sections (Fig. 4a, Supplementary Tables 3 and 4). The overestimation arose mainly from the predicted core being too dark. At the primary initialisation, the predicted F-actin intensity in the core was 0.17 and 0.35 times the measured intensity, whereas in the outer shell it was near or above the ground-truth value (1.07 and 1.35, Supplementary Fig. 4). Across the ten initialisations, the predicted core intensity ranged from 0.17 to 0.31 times the measured intensity in MC3T3-E1 and from 0.35 to 0.76 times in ATDC5. In both cell types, the predicted intensity relative to the measured intensity was lower in the core than in the outer shell at every initialisation.

When residual correlation was calculated over the whole section, the median gain remained positive for both stains in both cell types across all ten initialisations. In each run, the full-brightfield model achieved a higher residual correlation than the outline-only model in 30 to 34 of the 36 evaluations (18 sections, two targets; Supplementary Table 3). In contrast to the F-actin model, the nuclei model read the core of the test spheroids. In the core, the median gains in residual correlation over the outline-only model were +0.138 and +0.256 (Fig. 3c). The gain for nuclei exceeded that for F-actin in eight of the ten runs for MC3T3-E1 and in all ten for ATDC5. At the primary initialisation, the ratio of predicted to measured residual standard deviation in the core was 3.6 times as large for nuclei as for F-actin in MC3T3-E1 and 4.5 times as large in ATDC5. In both cell types, it was more than twice as large for nuclei at every initialisation (Supplementary Tables 1 and 3). The nuclei model therefore read local variation in the core, whereas the F-actin model largely filled it in.

For nuclei, the error in radial placement was 0.64 and 1.07, far smaller than for F-actin, and ranged from 0.45 to 1.03 and from 0.96 to 1.33 across the ten initialisations (Fig. 4b). However, the three cell types had similar median nuclear shell-to-core ratios, leaving little opportunity to test whether the model would reproduce a shift in this ratio between cell types.

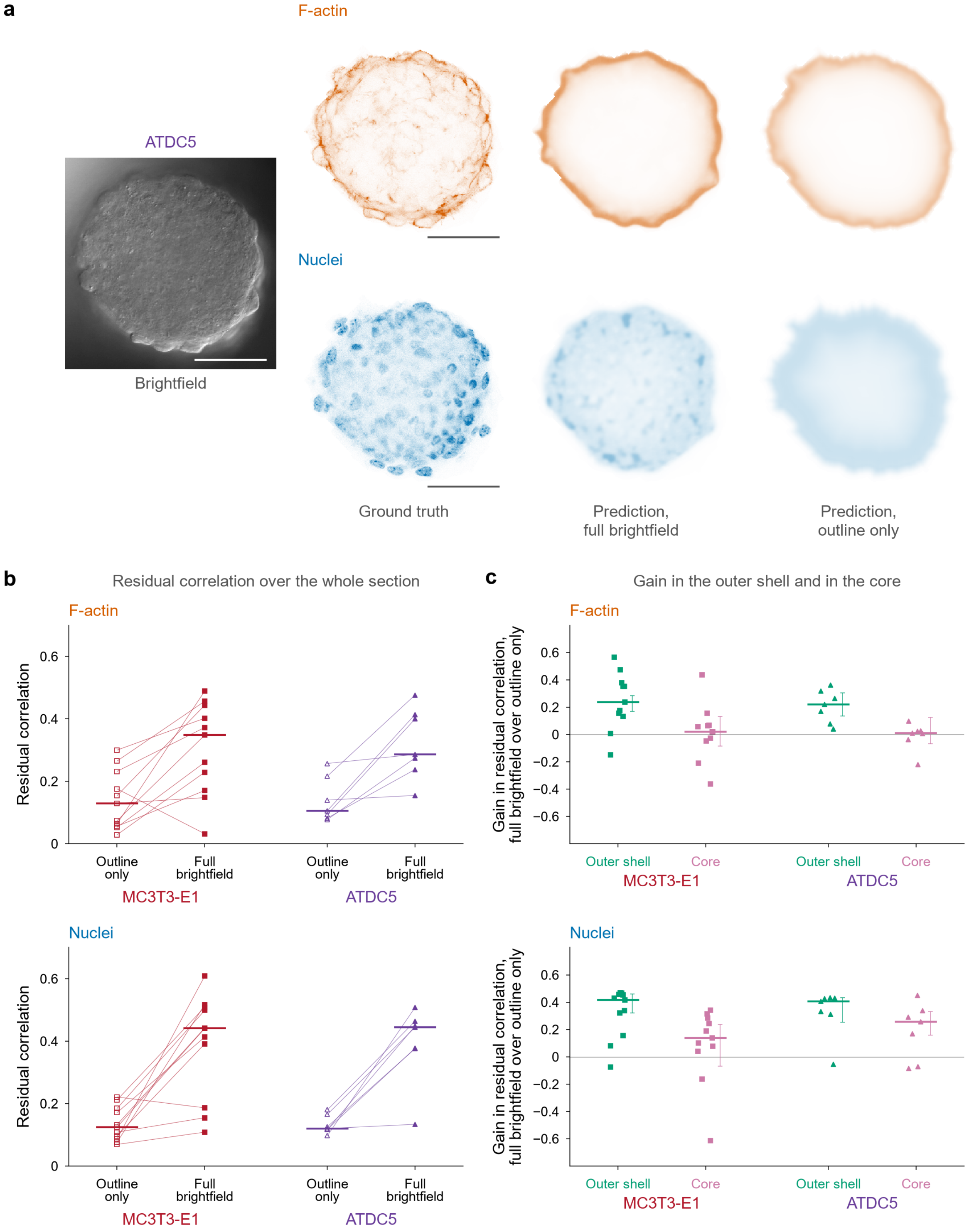

**Fig.** 3 | Residual correlation on transfer to MC3T3-E1 ($n = 11$) and ATDC5 ($n = 7$) optical sections, predicted by models trained on all 30 hMSC sections. Squares denote MC3T3-E1 sections and triangles denote ATDC5 sections. Markers show results at the primary initialisation. (a) Brightfield image of an exemplar ATDC5 spheroid, with its F-actin and nuclei fluorescence as acquired (ground truth) and as predicted by the full-brightfield and outline-only models, on one intensity scale. (b) Residual correlation over the whole section for MC3T3-E1 (red) and ATDC5 (violet). Thin lines connect the outline-only (open) and full-brightfield (filled) predictions for each section. A rising line indicates closer local agreement with the full brightfield image. Bars show medians. (c) Gain of the full-brightfield model over the outline-only model within the outer shell (green markers) and the core (pink markers), with medians (bars). Positive values indicate closer local agreement with the full brightfield image. The

thin bar beside each median shows the range of medians across ten initialisations. In (b) and (c), F-actin and nuclei are shown in separate rows. For nuclei, residual correlation was computed on density fields (Methods). Scale bars, 50 μm.

## Predicted F-actin distribution reflects spheroid geometry and training cell organisation

In both mouse cell types, the full-brightfield and outline-only models tended to rank the sections similarly by their predicted F-actin shell-to-core ratios (Supplementary Fig. 5). On MC3T3-E1 ($n = 11$), the predicted ratio correlated with the ground-truth ratio and with the ratio from the outline-only model, which sees only the shape of the spheroid (Spearman rank correlations of 0.79 and 0.77). Across the ten initialisations, the correlation with the ground-truth ratio ranged from 0.77 to 0.93. The correlation with the ratio from the outline-only model ranged more widely, from 0.18 to 0.80. On ATDC5 ($n = 7$), the predicted ratio correlated positively with the ratio from the outline-only model (0.61) and negatively with the measured ratio (−0.71). The latter correlation was negative at all ten initialisations. In ATDC5, spheroids with a higher measured shell-to-core ratio therefore tended to have a lower predicted ratio.

The tendency to predict a bright F-actin rim around a dark core most likely came from the training images (Fig. 4c). To determine what a model would predict if it reproduced only the average organisation of the training cells, the mean radial F-actin profile of the 30 hMSC training images was mapped onto the outline of each test section. The resulting median shell-to-core ratio was 5.2 in both cell types. Thus, the training average alone reproduced the direction of the error. However, the predicted ratio varied between initialisations trained on the same images. Its median ranged from 3.69 to 6.95 in MC3T3-E1 and from 4.67 to 11.17 in ATDC5 (Supplementary Table 5), so the U-Net did not simply reproduce this average. On transfer, the F-actin predictions therefore combined an outer shell that followed the specimen with a core that resembled those of the training cells. For nuclei, the mean radial profile of the 30 hMSC training images gave a median shell-to-core ratio of 0.88 in both cell types, against measured ratios of 0.76 and 0.85 (Fig. 4d).

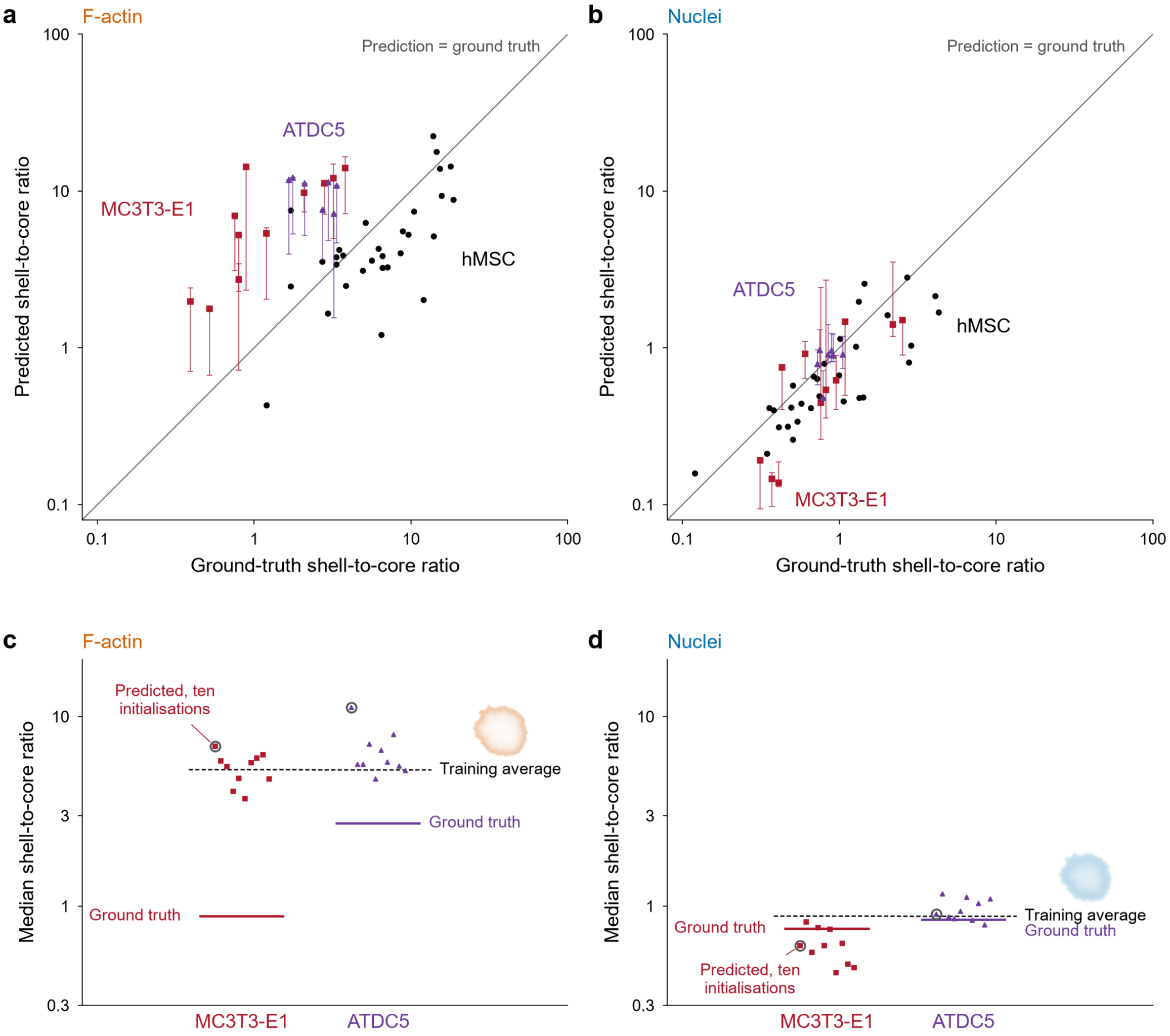

**Fig.** 4 | Predicted and measured shell-to-core ratios in relation to the training average. All predictions are from the full-brightfield U-Net. (a, b) Predicted against ground-truth shell-to-core ratio of each optical section for F-actin (a) and nuclei (b), on logarithmic axes. Each hMSC section (black circles, $n = 30$) was predicted by a model trained on sections acquired on the other five imaging days. MC3T3-E1 (red squares, $n = 11$) and ATDC5 sections (violet triangles, $n = 7$) were predicted by the model trained on all 30 hMSC sections. Markers are from the primary initialisation. Vertical bars show the range of predictions across ten initialisations for each mouse section. The diagonal marks equality. A point one major tick above the diagonal represents a tenfold overestimate of the shell-to-core ratio. (c, d) Median shell-to-core ratio across the test sections of each cell type for F-actin (c) and nuclei (d). Each marker shows the median predicted ratio at one of the ten initialisations. The ring identifies the primary initialisation. Solid lines indicate the ground truth. Dashed lines indicate the training average. The training average is the ratio obtained when the mean radial profile of the 30 hMSC training images is mapped onto the outline of each test section (image: one ATDC5 section). Where the two lines nearly coincide, agreement with the measured ratio alone cannot distinguish a prediction specific to the specimen from one that reproduces the training average.

## Conventional scores largely miss an error of this size

To determine whether conventional scores could detect an error in radial placement of the size observed on transfer, F-actin fluorescence in the ground-truth images of the 30 hMSC optical sections was redistributed towards the rim or the core (Fig. 5). The redistribution preserved the position of each local feature and the total fluorescence intensity. Each altered image was then scored against the unaltered one. Graded alterations of real images have been used before to test image scores[17]. The parameter $\alpha$ controlled the extent of redistribution. At $\alpha = 2$ and $\alpha = 3$, the shell-to-core ratio increased to 2.9 and 4.9 times its original value, respectively. These alterations spanned the median errors observed in the F-actin predictions at the primary initialisation (4.5-fold in MC3T3-E1 and 3.8-fold in ATDC5, Supplementary Tables 6 and 7). Even when the extent of redistribution matched the error observed in each cell type, Pearson correlation between the altered and original images remained at 0.97 and 0.98, respectively, and SSIM at 0.78 and 0.81, compared with 1 for an unaltered image. Across the ten initialisations, the median error ranged from 1.6- to 4.8-fold. At the largest of these errors, the interpolated median Pearson correlation between the altered and original images was approximately 0.97 and the median SSIM was 0.76 (Supplementary Table 7).

The residual correlation and shell-to-core ratio were complementary, each registering what the other ignored (Fig. 5; Supplementary Table 7). In this experiment, the shell-to-core ratio tracked the imposed redistribution continuously and monotonically across the whole scale. By contrast, it remained almost unchanged as each image was progressively blended with its own radial profile, even when the profile replaced the entire image. Residual correlation, which the redistribution left at 0.97 or above, fell to 0.15 when the profile replaced the image. To construct the replacement profile, the range of radial coordinate $\rho$ was divided into 64 equal intervals and each pixel was assigned the mean intensity of all pixels in its interval. The profile subtracted to obtain the residual was constructed in the same way using 20 wider intervals (Methods). Pixels within the same wider interval could therefore still differ in intensity after complete replacement, so the residual correlation did not fall to zero. Supplementary Fig. 6 shows the corresponding results for nuclei and the effects of amplitude scaling, blur, and additive noise for both stains.

On the predictions themselves, the conventional scores did not consistently separate the full-brightfield model from the outline-only model. The median Pearson correlation of the transferred F-actin predictions was lower than on hMSC, at 0.53 in MC3T3-E1 and 0.55 in ATDC5 compared with 0.72 in hMSC. However, the median Pearson correlation of the outline-only model was 0.47 and 0.48 on the same optical sections. Among these 18 sections, Pearson correlation favoured the full-brightfield model over the outline-only model in 11 and SSIM in 12, whereas NRMSE favoured the outline-only model in 12. Residual correlation favoured the full-brightfield model in 17 of the 18 sections (Supplementary Table 1). The conventional scores therefore largely missed the error in radial placement and did not consistently reflect the improvement in local agreement obtained with the full brightfield image.

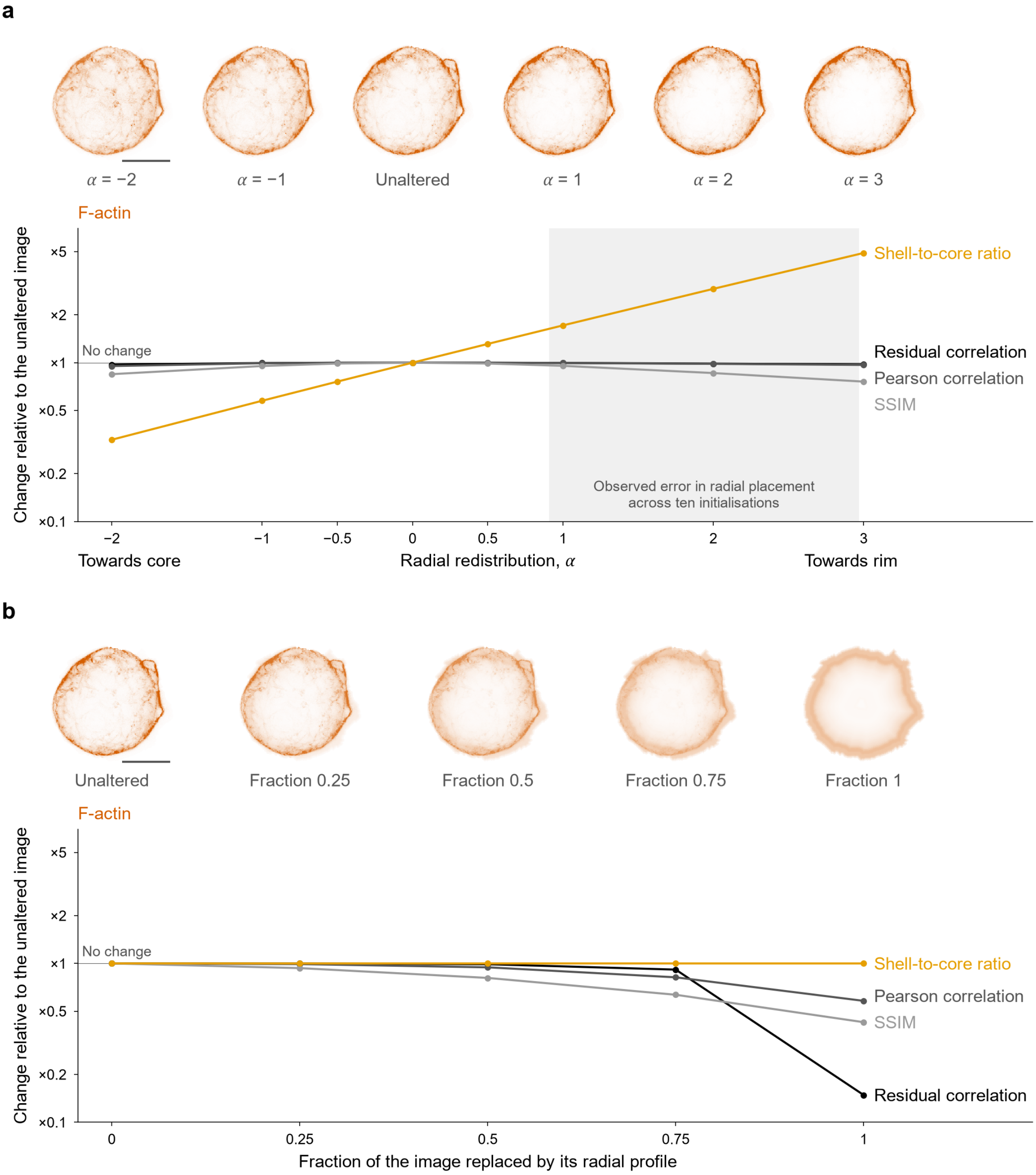

**Fig. 5 |** Response of the four measures to two controlled alterations of ground-truth F-actin images. Each altered image was scored against the original. Curves show the median across the 30 hMSC optical sections for each measure expressed as a multiple of its unaltered value. Images show one example. The measures are the residual correlation ($r_{\mathrm{res}}$, Eq. 2), shell-to-core ratio (SCR, Eq. 3), Pearson correlation, and SSIM. Both vertical axes are logarithmic. Values above and below ×1 indicate increases and decreases, respectively. (a) Radial redistribution, which moves intensity towards the core ($\alpha < 0$) or the rim ($\alpha > 0$) while preserving total intensity and the position of every local feature. Images show the unaltered image ($\alpha = 0$) and the alterations at integer values of $\alpha$. The shaded band marks the range of redistribution that reproduced the median F-actin errors in radial placement observed across ten initialisations in MC3T3-E1 and ATDC5. Pixels with intensities above 1 are shown in the full stain colour. (b) Structure replacement, which blends the image with its own radial profile from fraction 0 (unaltered) to 1 (the profile alone). Scale bars, 50 μm.

## The F-actin error depends on the network’s receptive field

To determine whether the error in radial placement was specific to the U-Net, F-actin fluorescence was predicted using networks that differed in how much of the brightfield image they could see around each pixel (Supplementary Table 8). A network predicting F-actin fluorescence near the rim needs only a small region of the brightfield image to locate the spheroid outline. When predicting fluorescence deep in the core, however, the network needs a wider view to locate the same outline. If the network relied on the outline to predict a dark core, the predicted shell-to-core ratio should therefore depend on the size of its receptive field — the region of the brightfield image that the convolutions can draw on to predict a single pixel.

The F-actin predictions generally became more rim-heavy as the receptive field widened (Fig. 6a). Four compact convolutional networks were compared. All had the same number of learnt weights and used no downsampling. They differed only in their receptive fields, which measured 19, 37, 79, and 259 pixels (8 to 107 μm). In ATDC5, the predicted shell-to-core ratio increased from 0.74 times the measured ratio at 19 pixels to 2.40 times at 259 pixels, changing from an underestimation to an overestimation. This increase occurred at each step in nine of the ten runs, including the primary run. In held-out hMSC sections, the predicted ratio also increased with the receptive field, from 0.36 times the measured ratio at 19 pixels to 0.79 times at 259 pixels (Fig. 6a; Supplementary Table 9). In MC3T3-E1, all four compact networks overestimated the shell-to-core ratio, with errors of 1.85, 2.22, 3.25, and 2.76 (Supplementary Table 9). The error at the largest receptive field exceeded that at the smallest at nine of ten initialisations (Supplementary Table 3). The error was therefore not specific to the U-Net. At the primary initialisation, the outline-only networks tended to predict higher F-actin shell-to-core ratios than their full-brightfield counterparts at all four receptive fields in ATDC5 and at the three smaller fields in MC3T3-E1 (Supplementary Fig. 7c).

In both test cell types, the network with the narrowest receptive field reproduced the measured F-actin shell-to-core ratio more closely than the network with the widest receptive field. It also predicted a brighter core. As a fraction of the measured intensity, the predicted core intensity was 0.37 against 0.23 in MC3T3-E1 and 0.68 against 0.49 in ATDC5 (Supplementary Fig. 7a; Supplementary Table 9). However, the network with the narrowest receptive field also showed lower local agreement in hMSC spheroids, suggesting that it reproduced local F-actin detail less closely. F-actin residual correlation was 0.27 for the narrowest receptive field and 0.45 for the widest (Fig. 6b). In addition, no single receptive field reproduced the measured ratio in both test cell types, since the 37-pixel network had an error of 0.93 on ATDC5, close to the correct value of 1, and of 2.22 on MC3T3-E1. A linear model, a ridge regression that fits each output pixel as a weighted sum of 13 fixed local image features, showed a similar pattern. Its error was 1.58 and 0.64, against 4.5 and 3.8 for the U-Net (Fig. 6a). With the full brightfield image, its median residual correlation was below 0.2 for both targets on held-out hMSC sections, against 0.48 and 0.33 for the U-Net (Fig. 6b; Supplementary Figs 8 and 9b).

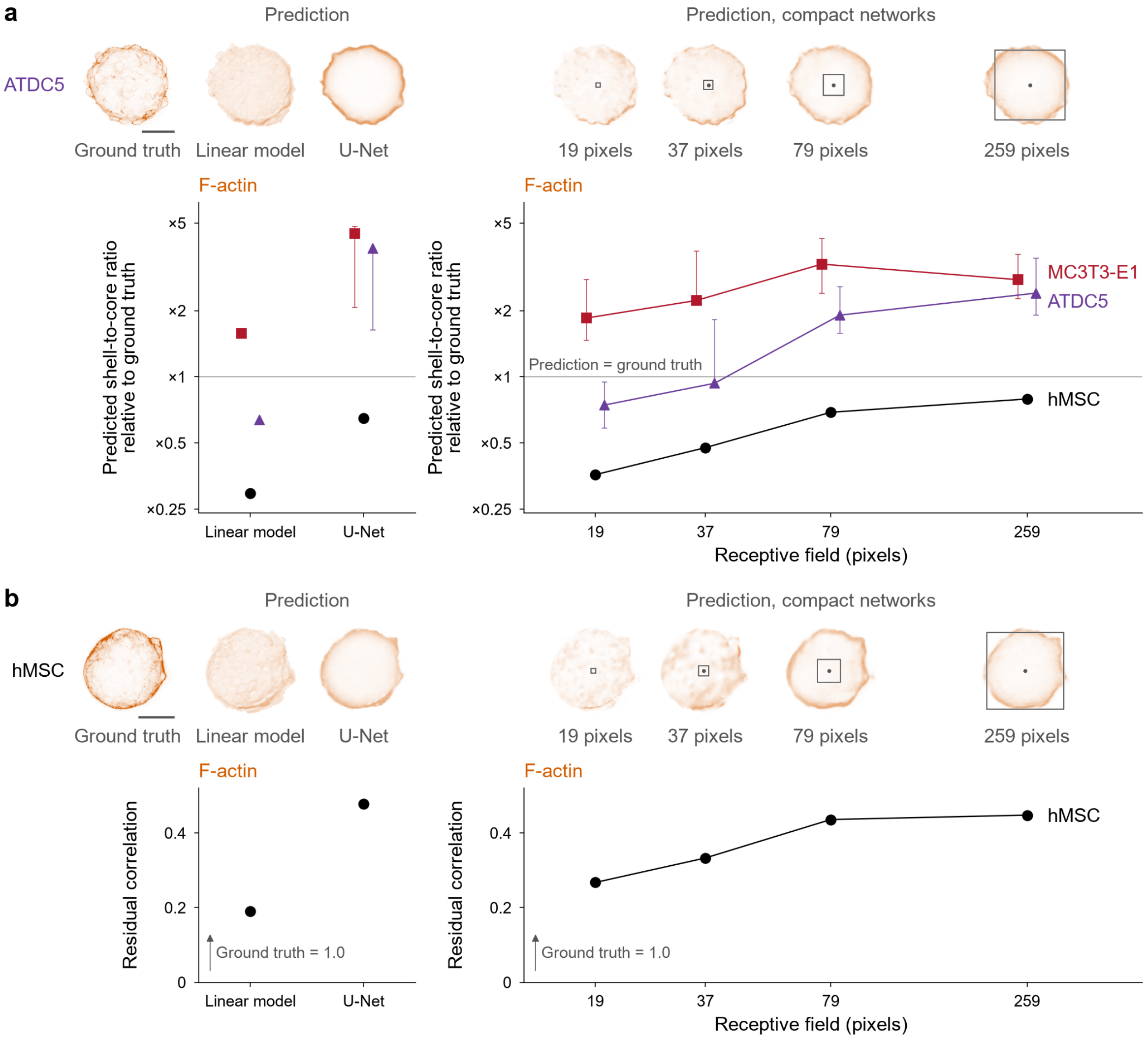

**Fig.** 6 | F-actin error in radial placement and residual correlation across models and receptive fields. (a) F-actin of an exemplar ATDC5 spheroid as acquired (ground truth) and as predicted by the linear model (ridge regression), the U-Net, and the compact network at each of four receptive fields, on one intensity scale; each receptive field is drawn at true scale (square) around the pixel farthest from the outline (dot). Plots show the predicted shell-to-core ratio relative to the ground-truth one across hMSC (black circles, $n = 30$), MC3T3-E1 (red squares, $n = 11$), and ATDC5 (violet triangles, $n = 7$) sections, for the linear model and the U-Net and for the compact networks against receptive field. Markers represent the median over optical sections at the primary initialisation; bars span ten initialisations of each network on the mouse sections. Values above ×1 indicate overestimation of the shell-to-core ratio. Each hMSC section was predicted by a model trained on sections acquired on the other five imaging days. The mouse sections were predicted by models trained on all 30 hMSC sections. (b) The same models for an exemplar hMSC spheroid, with their F-actin residual correlation as medians over the 30 hMSC sections held out by imaging day. Higher residual correlation indicates closer local agreement. A prediction identical to the ground truth scores 1. All models received the full brightfield image; the compact networks have 74,913 parameters at every receptive field. The same comparison for nuclei is shown in Supplementary Fig. 9. Scale bars, 50 μm.

The dark cores predicted by the U-Net resembled those of the hMSC spheroids on which it was trained. Including spheroids with more F-actin in the interior during training was therefore expected to reduce the overestimation in the predicted shell-to-core ratio. However, adding one mouse cell type to training did not consistently improve the predicted ratio in the other.

For this comparison, the U-Net trained on the 30 hMSC sections was used as the reference (MX0, Supplementary Table 8). The training set was expanded by adding the 7 ATDC5 sections (MX1) or the 11 MC3T3-E1 sections (MX2). To test the effect of a second cell type without increasing the training set size, an equal number of hMSC sections was replaced with ATDC5 (MX3) or MC3T3-E1 sections (MX4). Each model was tested on the mouse cell type excluded from training and compared with MX0 at each of ten matched initialisations (Fig. 7a; Supplementary Fig. 10). The mean radial F-actin profile of each training set was mapped onto the outline of each test section to obtain the ratio expected if the U-Net reproduced that profile alone.

In all four mixed training sets, F-actin was less concentrated towards the rim on average than in MX0. If the U-Net simply reproduced the average radial organisation of its training images, the predicted shell-to-core ratio would therefore be expected to decrease by 13.7 to 44.4 per cent relative to MX0. The actual predictions, however, showed no consistent decrease. Within each of the four training sets, the predicted ratio increased at some initialisations and decreased at others (Supplementary Fig. 10a; Supplementary Table 3). On MC3T3-E1, the median error in radial placement across the ten initialisations was 3.93 for MX1 and 3.52 for MX3, against 3.41 for MX0 (Fig. 7a). On ATDC5, the median error was 2.56 for MX2 and 1.94 for MX4, against 1.98 for MX0. Even in MX4, where the expected decrease was largest, the predictions remained above the ground-truth ratio at nine of ten initialisations (Fig. 7a; Supplementary Fig. 11).

Adding MC3T3-E1 sections also slightly lowered local agreement on the hMSC sections used to train both the mixed-training U-Net and MX0 (Fig. 7b). In both MX2 and MX4, F-actin residual correlation was lower than in MX0 at nine of ten initialisations (Supplementary Fig. 10b). In contrast, adding ATDC5 sections (MX1 and MX3) made no consistent difference. The predicted distribution of F-actin therefore depended in part on the network’s receptive field but did not consistently follow changes in the average distribution of F-actin in the training images.

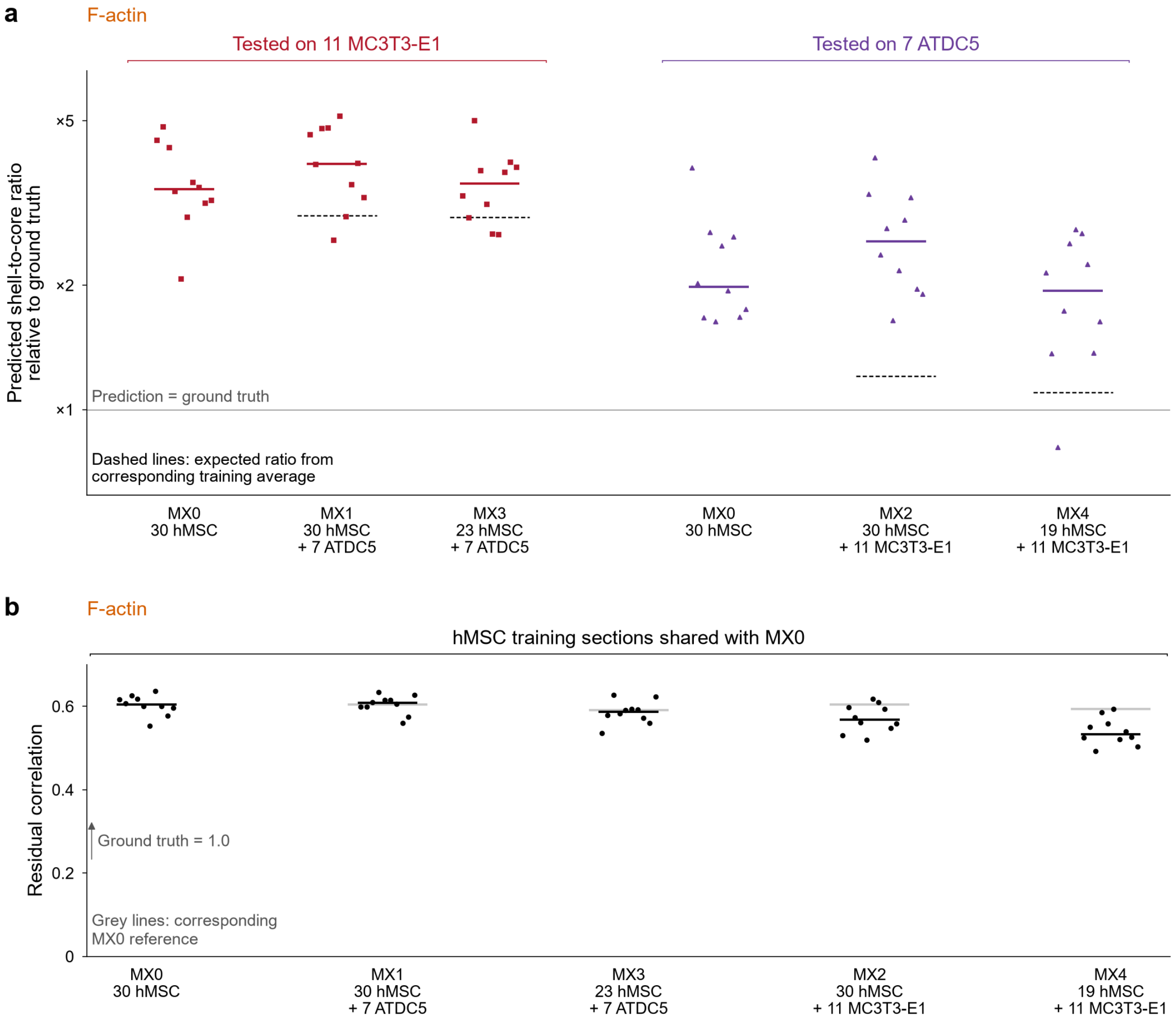

**Fig. 7 |** Effect of adding a second cell type to training. The U-Net was trained on hMSC sections alone (MX0), with the sections of one mouse cell type added (MX1, MX2), or with them in place of an equal number of hMSC sections (MX3, MX4). Solid bars show the median across ten initialisations. (a) For each section of the mouse cell type excluded from training, the predicted F-actin shell-to-core ratio was divided by the measured ratio. Each point shows the median across test sections for one initialisation. Values above 1 indicate overestimation. The training average of a set is the ratio obtained by mapping the mean radial F-actin profile of its training images onto the outline of each test section. The dashed lines show where the MX0 median would fall if the predicted ratio changed in the same proportion as the training average. (b) Each mixed-training model and MX0 were compared on the hMSC sections used to train both models (all 30 for MX1 and MX2, 23 for MX3, and 19 for MX4). Each point shows the median F-actin residual correlation across these sections for one initialisation. Grey lines show the corresponding MX0 median across the ten initialisations for the same sections. Higher residual correlation indicates closer local agreement. A prediction identical to the ground truth scores 1. All predictions use the full brightfield image.

## Discussion

A virtual stain can reproduce local detail in one region of a specimen while filling in another from training. In both mouse cell types, the F-actin model followed local variations in fluorescence along the rim. In the same predictions, the core retained the dark appearance observed in the hMSC training images, resulting in a roughly two- to fivefold overestimation of the shell-to-core ratio. In MC3T3-E1 spheroids, the predictions suggested a marked concentration of F-actin near the rim, although the measured fluorescence intensities in the outer shell and the core were comparable. In ATDC5 spheroids, the rim was brighter than the core in both the measured and predicted images. However, among the seven ATDC5 sections, those with a higher measured ratio tended to have a lower predicted ratio. This was the case across all ten initialisations. Thus, correcting the average error by scaling the predicted ratios could still leave individual specimens ranked incorrectly.

In hMSC spheroids, the outline alone was sufficient to predict a dark F-actin core. Since the measured core was also dark, agreement with the ground truth gave little indication of how much the model had read from the interior. The two mouse cohorts provided an informative test because their F-actin distribution differed markedly from that of the hMSC images in this particular region. For nuclei, however, restoring the brightfield texture of the interior improved the prediction in hMSC spheroids. In both mouse cell types, the full-brightfield model also reproduced local variations in nuclear fluorescence in the core more closely than the outline-only model did. Even so, the smaller error in the nuclear shell-to-core ratio is more difficult to interpret. Since the measured ratios were similar across all three cohorts, a model that simply reproduced the ratio typical of hMSC spheroids could appear to transfer well to both mouse cell types.

The reliability of a virtual stain may also depend on which features of the specimen are being examined. In virtual histology, for example, Winetraub et al. (2024) could distinguish tissue layers and hair follicles in virtual H&E images generated from optical coherence tomography of human skin[25]. The authors cautioned, however, that the apparent nuclei should be interpreted as texture and could not be used to locate individual cells. Additionally, in cultured cells, Sun et al. (2022) found that a model reproduced the shapes of desmosomes but failed to reproduce their distribution within the cell[26]. Similarly, the F-actin predictions in the present study followed local variations in fluorescence along the rim of the spheroid but considerably overestimated the shell-to-core ratio.

Examining which regions of the input image contribute to a prediction may help determine how reliably these features are reproduced. Previous studies have mapped these regions for individual stains[2] and used such maps to locate prediction errors[14]. While such maps show which parts of the image influence a prediction, they do not necessarily show whether the prediction follows the specimen there. In this study, spatial input ablation was therefore combined with a test on specimens that stain differently. In hMSC spheroids, the outline alone reproduced the F-actin shell-to-core ratio about as closely as the full brightfield image did, whereas local detail required brightfield texture. Thus, the feature that could be predicted in hMSC spheroids without local texture was the one that the model failed to reproduce in the two mouse cohorts. To the authors' knowledge, this has not been shown previously for a virtual stain.

In practice, spatial input ablation can also guide the choice of test specimens when a prediction appears accurate. If the usual staining pattern can be reproduced without local texture, specimens that depart from that pattern in the same region provide a particularly informative test. The two mouse cohorts met this condition for F-actin but not for nuclei, whose measured shell-to-core ratio differed little across the three cohorts. A similar distinction arises in virtual histology. In breast tissue, Bai et al. (2022) found greater membrane staining in sections with higher HER2 scores, whereas nuclear counts and mean nuclear area had similar distributions in the two groups[3]. The comparison between HER2 score groups therefore allowed the authors to assess whether the virtual stain reproduced the difference in membrane staining. For nuclear counts and mean nuclear area, however, there was little difference between groups for the virtual stain to reproduce.

Where specimens do differ in the feature being measured, an error in its prediction may still go undetected. In mouse kidney tissue, Guo et al. (2020) found that predictions with similar Pearson correlations and SSIM values differed in which nuclei were visible and whether F-actin structures appeared connected[15]. On transfer to both mouse cell types, Pearson correlation decreased but gave little indication of how much the F-actin shell-to-core ratio was overestimated. Graded alterations of measured images allow the effect of a particular error to be examined in isolation[17]. When fluorescence was redistributed towards the rim of hMSC spheroids to the extent observed on transfer, the median Pearson correlation between the original and altered images was approximately 0.97 even at the largest median error. The shell-to-core ratio and residual correlation captured different aspects of agreement between the predicted and measured images. As fluorescence was progressively redistributed towards the rim, the shell-to-core ratio increased, while residual correlation remained high because the positions of local features were preserved. Conversely, replacing each image with its radial profile alone reduced residual correlation to 0.15 but left the shell-to-core ratio almost unchanged. Agreement in local detail therefore provided little assurance that the radial distribution of fluorescence was reproduced accurately, and vice versa.

These measures do not explain why the model predicted a dark core in the mouse spheroids. In computed tomography[9] and magnetic resonance imaging, a model can draw on patterns learnt during training to reconstruct features poorly constrained by the acquired measurements[8,10]. The tendency to predict a bright F-actin rim surrounding a dark core is consistent with a similar learnt spatial prior. Since the outline identifies where the rim and core lie in each specimen, distance from the outline could also serve as a shortcut for predicting F-actin fluorescence[27]. Similarly, when Ben Nedava et al. (2026) trained a model on images centred on single cells, it no longer relied on the interior of the nucleus to predict the nuclear envelope[14]. In human fibroblasts, Li et al. (2024) predicted the likely positions of actin stress fibres from the cell outline alone[28]. However, whether the interior of the brightfield image holds information about F-actin that the present models did not use, or too little for any model to use, was not tested. This distinction may matter for improving the prediction, but does not change the interpretation of the measurement.

The comparison across networks lends some support to the suggestion that the spheroid outline served as a cue for predicting F-actin fluorescence. For a pixel deep in the core, the extent to which the network can locate the outline depends in part on its receptive field[29]. Reducing the receptive field from 259 to 19 pixels resulted in a brighter predicted core and a more accurate shell-to-core ratio in both mouse cell types. However, the network with the narrower receptive field also recovered less local F-actin detail in hMSC spheroids.

If the U-Net simply reproduced the average F-actin distribution of the training spheroids, including spheroids with relatively brighter cores in training would be expected to reduce the predicted shell-to-core ratio. Applying the average hMSC profile to the mouse spheroids reproduced the direction of the error. When a second cell type was included in training, the average profile showed less F-actin near the rim relative to the core in all four training sets. However, compared with training on hMSC alone, the predicted ratio in the remaining mouse cell type increased at some initialisations and decreased at others. Thus, including spheroids with more F-actin in the interior did not consistently correct the error.

One possibility is to penalise differences between the predicted and measured radial profiles during training. This would allow errors in the distribution of fluorescence between the shell and the core to be penalised explicitly, even when local detail is reproduced well. However, a reduction in the average error may give little indication of the improvement for individual specimens. For example, Tonks et al. (2026) found that two models for virtual staining of nuclei performed similarly when assessed across a cell population but differed in accuracy for individual cells[30]. In ATDC5 spheroids used in this study, sections with higher measured shell-to-core ratios tended to have lower predicted ratios across all ten initialisations. Correcting the average error alone could therefore leave individual sections ranked incorrectly. To improve comparisons between spheroids, the predictions would need to follow differences in core fluorescence between individual specimens while retaining the local detail already recovered along the rim.

The broader implication of these findings concerns how virtual stains are evaluated for quantitative use. The measurement to be made from a virtual stain can guide the choice of test specimens. An informative test need not involve a change in cell type. For example, Imboden et al. (2023) found that a model trained on untreated prostate cancer cells only partly reproduced the reduction in lipid droplet fluorescence following drug treatment[7]. In spheroids, a model trained on the outline alone provides a baseline that retains the shape of each specimen. Comparison with models trained with the brightfield texture restored in successive regions indicates where this texture improves prediction. If the outline alone reproduces the usual staining pattern in a region, the full-brightfield model can then be tested on specimens with a different pattern in that region. One such comparison could be made in hMSC spheroids, since the peripheral distribution of F-actin varies with osteogenic culture conditions[23,24]. The predicted and measured shell-to-core ratios could then be compared to determine both how closely the values agree and whether the sections are ranked in the same order.

The same principle could be applied to other measurements of spatial organisation. In both two-dimensional cultures of lymphatic endothelial cells[31] and lymphatic vessels engineered in collagen gels[32], staining for the junctional protein VE-cadherin can be continuous along some cell boundaries and interrupted along others. Cell contacts of similar length and shape that differ in the continuity of staining could be compared to establish whether a virtual stain reproduces the number and location of these interruptions. In virtual histology, an informative comparison may arise within a single tissue section. Keratinocytes normally lose their nuclei as they reach the outermost layer of the epidermis[33]. In psoriatic skin, however, regions in which these cells retain their nuclei (parakeratosis) can occur alongside regions in which they do not[34]. A virtual H&E stain generated from an unstained skin section[35] could be compared with conventional H&E staining of the same section to assess both the extent and location of parakeratosis. Reliance on a staining pattern learnt during training could lead to opposite errors in these two examples. A model could fill in interruptions in VE-cadherin staining where it expects a continuous border, or omit nuclei where it expects none.

The present study was limited to individual optical sections of intact spheroids. The networks examined were all convolutional and were trained in the same way, so virtual stains produced by transformers or generative models were not tested. The transfer tests comprised 11 MC3T3-E1 sections from 9 spheroids and 7 ATDC5 sections from 7 spheroids. Although the predicted F-actin shell-to-core ratio exceeded the measured ratio in at least 16 of the 18 sections in each of ten training runs, these runs used the same specimens. The three cohorts were imaged on separate days and differed in species and passage. In some cases, they also differed in phalloidin conjugate, seeding density, culture age, laser power, detector voltage, and the exact depth of the optical section. Therefore, neither the differences in fluorescence distribution between the cohorts nor the transfer error can be attributed to cell type or species alone. The transfer tests required only that the measured F-actin distributions differed from those of the hMSC training images, regardless of the cause. However, transfer was examined from hMSC to the two mouse cell types, and the mouse cell type included in training was never the one tested. Whether a model trained on the test cell type itself would read the F-actin core or fill in the pattern typical of that cell type remains an open question.

Taken together, these findings suggest that a virtual stain intended for quantitative comparisons should be tested on specimens known to differ in the feature being measured. A virtual stain can reproduce a familiar staining pattern accurately whether the model reads it from the specimen or fills it in from training. The distinction matters because a departure from that pattern may be the very effect an experiment is designed to detect.

# Methods

## Study design

F-actin and nuclear fluorescence targets were predicted separately from the same brightfield image. For spatial input ablation, five versions of each hMSC image were prepared, starting with the spheroid outline alone and progressively restoring brightfield information. A separate model was trained for each step and target. Using the same cross-validation folds at each step allowed predictions to be compared within each section.

To test whether predictions followed differences in staining between cohorts, models trained on all 30 hMSC sections were applied to MC3T3-E1 and ATDC5 spheroids without retraining (Table 1). Local agreement and shell-to-core ratio were assessed separately.

The sensitivity of these measures and of conventional similarity scores was tested by introducing known changes into the measured fluorescence images. Further experiments varied the network architecture, the receptive field, and the composition of the training set.

## Cell culture and spheroid formation

Human bone marrow-derived mesenchymal stem cells (hMSC) from five donors were obtained from PromoCell (C-12974, Germany) and RIKEN BRC (MSC-R37, MSC-R43, MSC-R44, and MSC-R50, Japan). The cells were maintained in low-glucose Dulbecco's Modified Eagle Medium (DMEM; Gibco, USA) with 10% foetal bovine serum (FBS; Gibco, USA) and 1% antibiotic-antimycotic (Gibco, USA), passaged every 3 to 4 days at 80 to 90% confluence, and used at passages 4 to 12. The osteogenic induction medium was high-glucose DMEM with 50 μM ascorbic acid (Wako, Japan), 10 mM β-glycerophosphate (Sigma, USA), and 100 nM dexamethasone (Nacalai Tesque, Japan). The donor line and culture medium were unknown for individual hMSC spheroids. Mouse pre-osteoblasts (MC3T3-E1) and chondrocyte precursors (ATDC5) were obtained from RIKEN BRC, Japan. MC3T3-E1 cells were maintained in α-minimum essential medium with 10% FBS and 1% antibiotic-antimycotic (Gibco, USA), and ATDC5 cells in DMEM/F12 (Gibco, USA) with 5% FBS (Gibco, USA) and 1% antibiotic-antimycotic (Nacalai Tesque, Japan). Cultures were kept at 37 °C in 5% $CO_2$ and passaged at 80 to 90% confluence. The cell lines were used as supplied, without further authentication, and the cultures were not tested for mycoplasma. Experiments involving human-derived cells were approved by the Ethics Committee of the Institute for Frontier Life and Medical Sciences, Kyoto University (Clinical Protocol No. 89).

Scaffold-free spheroids were formed in ultra-low-attachment round-bottom plates (Nunclon Sphera, Thermo Fisher Scientific, USA) at 2,500 cells per well[23,36,37]. For MC3T3-E1 spheroids, a seeding density of 1,000 cells per well was also used. The hMSC spheroids were cultured for 2 or 7 days in either basal or osteogenic induction medium[23,24]. Both mouse cell types were cultured without differentiation supplements. MC3T3-E1 spheroids were cultured for 2 or 7 days, and ATDC5 spheroids were cultured for 2 days. Of the 11 MC3T3-E1 sections, five came from spheroids seeded at 1,000 cells per well and three at 2,500. The seeding density was unknown for the other three. Supplementary Table 10 gives passage and culture age where known.

## Staining and imaging

Spheroids were fixed in 4% paraformaldehyde (Wako, Japan), permeabilised with 0.1% Triton X-100 in phosphate-buffered saline (PBS) for 30 min, and washed three times with PBS. F-actin was labelled with Alexa Fluor 488- or 546-conjugated phalloidin (Invitrogen, USA) and nuclei with DAPI (Sigma, USA). The conjugate varied between acquisitions, and the channel carrying each stain is recorded per section (Supplementary Table 10).

Stained spheroids were mounted on glass slides and imaged on a confocal laser-scanning microscope (FLUOVIEW FV3000, Olympus, Japan) with a 60× objective. The objective was a silicone-immersion UPLSAPO 60XS (numerical aperture, NA, 1.3) for 47 sections and an oil-immersion UPLSAPO 60XO (NA 1.35) for one, and one section was imaged at 1.5× zoom. The transmitted-light brightfield image and the fluorescence images of each optical section were acquired in the same session without moving the specimen, so that the pairs were already registered by acquisition. Of the 48 sections, 42 were exported from z-stacks near the stack midpoint and 6 were acquired as single-plane scans. The field of view was 212 μm, so one pixel of the 512-pixel working frame corresponds to 0.41 μm (0.28 μm for the section imaged at 1.5× zoom). Laser power and detector voltage varied between sections, from 0.3 to 1.0% of full output and 420 to 600 V for F-actin, and from 0.2 to 2.7% and 440 to 640 V for nuclei.

## Image selection

Comparing the effects of restoring brightfield texture on the prediction of F-actin and nuclei required fluorescence images of both stains paired with the same brightfield image. Of the 21 resources examined, three described brightfield images of intact cell aggregates paired with nuclear fluorescence, but none reported such pairs for F-actin (Supplementary Table 11). For the present study, 56 optical sections with matching brightfield, F-actin, and nuclear images acquired with a 60× objective were assessed for image quality. Four sections were excluded because part of a neighbouring spheroid entered the field of view, three because the section was out of focus, and one because the brightfield image was saturated. Exclusions were decided from the brightfield images before the corresponding predictions were evaluated (Supplementary Table 10).

The 48 included sections came from 43 spheroids (30 sections from 27 hMSC spheroids, 11 from 9 MC3T3-E1 spheroids, and 7 from 7 ATDC5 spheroids). For each of three spheroids, two sections were exported from the same z-stack. Two other spheroids were each imaged twice. Sections from the same spheroid were kept together in all training and evaluation splits. To assess the effect of including both sections, the full-brightfield U-Net was also trained on one section per hMSC spheroid, and results were summarised by spheroid as well as by section (Supplementary Methods).

## Image preparation

The starting images were the 8-bit RGB exports of each channel. Details of prior image processing are given in the section manifest. Fluorescence intensity was taken from the RGB plane specified by the export's lookup table, and the brightfield image $B$ was converted to greyscale by luminance. Images were resampled to $512 \times 512$ pixels by area averaging from native frames of 512, 640, or 1,024 pixels, and each frame was min-max normalised once to the range of 0 to 1 before further processing. The models therefore predicted the normalised image. Their sigmoid output bounds each pixel to the same range of 0 to 1, and the predictions were compared with the normalised ground truth without further scaling. In the figures, the measured and predicted fluorescence images were displayed on this range, from white at 0 to the full stain colour at 1. Unless stated otherwise, only the pixels inside the spheroid outline were shown. During training, one of the eight flips and 90° rotations of the square was applied with equal probability to each brightfield image and its fluorescence target, while held-out images were not augmented.

## Spheroid mask, radial coordinate, and bands

The spheroid mask $M$ was obtained from the brightfield image (Fig. 2a). The image was first smoothed with a Gaussian filter of standard deviation 1 pixel at native resolution, and edges were detected by thresholding the Sobel magnitude at its 90th percentile. A 3% margin at the frame edge was then cleared, and the edge map was closed, filled, and opened. Among the resulting components larger than 2% of the frame area, the one nearest the frame centre was kept. To enclose faint fluorescence at the rim, a wider evaluation region $V$ was formed by downsampling $M$ to $256 \times 256$ pixels, dilating it by 12 pixels, smoothing it with a Gaussian filter of standard deviation 8 pixels, and thresholding it at 0.5. Both regions were then carried onto the 512-pixel working frame. The parameters were set on the 33 candidate hMSC frames before the exclusions and applied without section-specific adjustment, as in quantitative morphometry[38,39] (Supplementary Table 12). Containment, the fraction of F-actin-positive pixels (normalised intensity of 0.06 or more) lying within $V$, was checked by inspection, and no optical section was excluded on it. Containment was at least 99.9% in 46 of the 48 sections, and 98.6% and 93.7% in the remaining two, both ATDC5 sections (Supplementary Fig. 12b; Supplementary Table 10).

For each pixel inside $M$ the distance from the outline was computed at native resolution and divided by its maximum within the mask. The resulting radial coordinate $\rho$ runs from 0 at the rim to 1 at the deepest point of the section and is 0 outside $M$ (Fig. 1b). Each brightfield-fluorescence pair consists of a single optical section, so $\rho$ measures distance within the image plane and not depth along the optical axis. The radial profile $R(I)$ of an image $I$ was computed by dividing the range of $\rho$ into 20 equal bins and assigning each pixel inside $M$ the mean intensity of the pixels in its bin,

$$R(I)(x) = \text{mean}\{I(x') : x' \in M, \text{bin}(\rho(x')) = \text{bin}(\rho(x))\} \tag{1}$$

so that $R(I)$ keeps the variation of intensity with distance from the rim and $I - R(I)$ is the residual used in Eq. 2. The outer shell ($\rho \leq 0.2$) and the core ($\rho \geq 0.5$) were placed from the F-actin profiles of the 30 hMSC sections. These profiles peaked at a median $\rho$ of 0.125 and levelled off from a median of 0.525 on the 27 profiles that reached a plateau, defined as the point from which intensity stays within a tenth of its range above its minimum (Supplementary Fig. 13a; Supplementary Table 13; Supplementary Methods). The interior ($\rho > 0.2$) comprises the core and the region between the outer shell and the core. The sensitivity of the shell-to-core ratio to the band edges was tested on a grid that moved the shell edge from 0.10 to 0.30 and the core edge from 0.40 to 0.60. Across the grid the F-actin shell-to-core ratio varied by at most a factor of 1.92, and the three cell types kept the same order in all 15 settings (Supplementary Fig. 13b).

## Prediction models and training sets

A standard U-Net[40], a convolutional network that maps an input image to an output image of the same size, was used for both targets. It had four encoder levels, a base width of 32 channels, group normalisation[41], and a sigmoid output head, with 7,765,409 parameters in total. The network was kept conventional because it is the object under study. Models were trained for 400 epochs (passes over the training set) on $512 \times 512$ images with an $L_1$ loss, using the Adam optimiser at a learning rate of $10^{-3}$ and a batch size of 16. Training ran with automatic mixed precision (bfloat16) on a single GPU. The weights of the final epoch were used, without selecting an earlier epoch or stopping early. Both targets were predicted as acquired, so the nuclei target was the raw DAPI image (Fig. 1a), and smoothing was applied only in the scoring of nuclei (below).

Five input steps were prepared from each brightfield image (Fig. 2a; Supplementary Table 14), and one model per step was trained under identical settings. Step 1 was the distance transform $D$ of $M$ inside the mask and 0 outside. Step 2 restored the acquired brightfield intensities outside the mask. Step 3 replaced $D$ inside the mask by the radial profile $R(B)$ of the brightfield image, Step 4 added the residual $B - R(B)$ within the outer shell, and Step 5 was the unmodified brightfield image. The order was specified before any result was examined. The difference between consecutive steps measures the contribution of the change made at that step given what the model already had, so the differences cannot be summed into independent contributions.

Two further model families received the Step 5 input (Supplementary Table 8). The linear model was a per-pixel ridge regression on 13 fixed local features: the input itself and its Gaussian mean, local standard deviation, and gradient magnitude at scales of 1, 2, 4, and 8 pixels. The features were standardised, and the model was fitted in closed form with a regularisation weight of 1.0, without feature search or subsampling (Supplementary Table 15). It predicted within $M$ only.

The compact networks consisted of a $3 \times 3$ input convolution and eight blocks of dilated $3 \times 3$ convolutions at 32 channels, each with group normalisation and without downsampling, followed by a $1 \times 1$ sigmoid head. Their receptive field was set to 19, 37, 79, or 259 pixels by the dilation schedule[42], which spaces the filter taps apart to widen the receptive field without adding parameters, keeping each network at 74,913 parameters (Supplementary Table 16). The schedules cycle the dilation to avoid a lattice pattern in the output, which was checked on the radial power spectra of the predictions (Supplementary Fig. 14; Supplementary Methods). The receptive field describes what the convolutions can reach. Group normalisation computes its statistics over the whole image in all four networks, so each output pixel also receives image-wide information. A compact-network setting was included in the transfer results when it was admissible on the training cell type, meaning that in each of the six folds of hMSC cross-validation its median residual correlation at Step 5 was positive and exceeded the Step 1 value. The criterion was fixed before any transfer result was inspected, and the one setting that failed it, nuclei at 19 pixels, was excluded (Supplementary Table 17).

For mixed training, optical sections of a test cell type were added to the training set and the U-Net was retrained under the same settings, with MX0 as the hMSC-only reference (Supplementary Table 8). MX1 and MX2 added the 7 ATDC5 and the 11 MC3T3-E1 sections, respectively, to the 30 hMSC sections. MX3 and MX4 added the same cohorts while removing 7 and 11 hMSC sections, respectively, so that the training size stayed at 30. For MX3 and MX4, hMSC spheroids were drawn at random within each imaging day, keeping paired sections from the same specimen together. The number of sections retained was proportional to the number imaged each day, with a minimum of one per day. The removed sections were scored as a separate set (Supplementary Fig. 10b). Each model was evaluated on the test cell type it had not seen. For each training set, the expected shell-to-core ratio on each evaluated section was computed from the average radial profile of its images applied to that section's outline, before any model output was examined.

## Training and evaluation

For cross-validation, sections from each hMSC imaging day were held out in turn and models were trained on sections from the other five days. The six folds (H1 to H6, Supplementary Table 10) gave one held-out prediction per section for each target and input step.

In the development fold, predictions for the six held-out sections from H2 were used to choose an input resolution of 512 pixels over 256 pixels for all subsequent comparisons. The smoothing scale for nuclei was estimated from the 24 training sections. Results are reported across all six folds. Changes in agreement from Step 3 to Step 4 and from Step 4 to Step 5 were also assessed in the 24 sections from the other five days (Supplementary Table 2).

Neither mouse cohort was used for model selection. To test whether the predicted shell-to-core ratio depended on which hMSC sections were used for training, the six full-brightfield models from cross-validation were also applied to both mouse cohorts. Results are reported per model (Supplementary Table 5).

The primary initialisation (seed 0) was fixed in advance. For each target and input step, the six models trained for cross-validation used only this initialisation. Training was repeated at nine additional initialisations for the full-brightfield and outline-only U-Nets trained on all 30 hMSC sections for each target, the mixed-training U-Nets, and the compact networks used for transfer. Results across the ten initialisations are given in the text or in Supplementary Table 3. Initialisation and data order were identical by construction where matched comparisons were required and were verified by comparing their hashes. Pixels outside the spheroid mask were set to zero at Step 1. In each run, the final inputs were checked to confirm that these pixels were identical across Steps 2 to 5. The spheroid mask, evaluation region, bands, and nuclei smoothing scale were fixed before the test cohorts were examined.

## Evaluation measures

**Residual correlation.** The residual of an image is $I - R(I)$. The first measure is the Pearson correlation between the residuals of the prediction $P$ and of the ground-truth image $T$ within $M$ (Fig. 1b),

$$r_{\text{res}} = \text{corr}(P - R(P), T - R(T)) \tag{2}$$

which asks whether the prediction is brighter where the ground truth is brighter among pixels at the same distance from the rim, and not whether by the same amount. This property is referred to as local agreement.

For nuclei, Eq. 2 was computed on density fields, obtained by smoothing the prediction and the ground truth alike with a Gaussian kernel of standard deviation $\sigma = 5.52$ pixels over the whole frame before $M$ was applied (Supplementary Fig. 12a). This was done because the brightfield image does not resolve individual nuclei, and raw intensity would reward staining texture over nuclear organisation. The scale was the median nuclear radius in the 24 optical sections used for training in the development fold. Each image was thresholded within $V$ by Otsu's method[43], its 8-connected components were labelled, and components below 9 pixels were discarded. The area of each remaining component was converted to an equivalent radius, and the median was taken within each image and then across images (median 38.5 components per image; no image collapsed to one). For comparison, the radial profile of the ground truth computed with 64 bins gave a residual correlation of 0.15 for both targets when scored as a prediction (Supplementary Table 7). The similar values for the outline-only model (0.16 for F-actin and 0.13 for nuclei) suggest that some of this agreement reflects radial variation within the 20 bins used to calculate the residual.

To locate where the prediction follows the ground truth, Eq. 2 was also computed within the outer shell and within the core. The residuals were formed over the whole of $M$ and the correlated pixels were restricted to the band, so the band values do not sum to the whole-mask value. Within each band, the standard deviation of the predicted residual was divided by that of the measured residual. This ratio compares the magnitude of local fluctuations. Residual correlation measures how closely their locations agree.

**Shell-to-core ratio.** The second measure is the mean intensity in the outer shell divided by the mean intensity in the core (Fig. 1b),

$$\text{SCR}(I) = \frac{\text{mean}\{I(x) : x \in M, \rho(x) \leq 0.2\}}{\text{mean}\{I(x) : x \in M, \rho(x) \geq 0.5\}} \tag{3}$$

computed in the same way for every cell type on the normalised ground truth and on the model output without rescaling. The ratio computed on the ground-truth image is referred to as the measured ratio. The error in radial placement of a prediction is $\text{SCR}(P)/\text{SCR}(T)$, which is above 1 when the prediction places more intensity towards the rim than the ground truth. The shell-to-core ratio depends on the normalisation, since min-max normalisation subtracts the frame minimum (Supplementary Methods). It is therefore interpreted under the fixed processing protocol, as in other quantitative imaging studies[44]. A separate control for fluorescence detection in the spheroid core is described in the Supplementary Methods (Supplementary Fig. 15).

**Conventional scores.** Pearson correlation, the structural similarity index measure[45] (SSIM), mean absolute error (MAE), and normalised root mean squared error (NRMSE) were computed over $V$ on the images as acquired and reported beside the two measures. SSIM used an $11 \times 11$ Gaussian window of standard deviation 1.5 and a data range of 1.0 and was averaged within the region, and NRMSE was normalised by the range of the ground truth within the region. In Steps 3 to 5, the input images differ within $M$ and are identical outside $M$ (Supplementary Table 14). For the comparisons between Steps 3 and 4 and between Steps 4 and 5, the four conventional scores were calculated within $M$ for F-actin and within $V$ for nuclei (Supplementary Table 2). A footprint correlation, the Pearson correlation of the images as acquired within the stained region of the ground truth (for F-actin, the pixels above the Otsu threshold of the whole frame; for nuclei, the pixels within $V$ above the Otsu threshold of the ground truth smoothed at $\sigma/2$), was computed as a check that agreement within the stained region matches the whole-region scores; it is reported in the released tables and not used in the main text.

**Undefined values and statistics.** Within the conventional scores, a correlation was set to 0 when either image had near-zero variance, and a score was undefined when fewer than two pixels were available. Eq. 2 was undefined when either residual had near-zero variance or fewer than three pixels were available, so a degenerate case was never counted as 0. Differences between models were taken within each optical section and summarised as the median with the number of sections in which the difference was positive. Ratios of a predicted to a ground-truth quantity were summarised as the exponentiated median of per-section log-ratios. Correlations between two shell-to-core quantities were computed on logarithms, because the ground-truth ratios span more than an order of magnitude. Where the question was whether two quantities rank the sections in the same order, the Spearman coefficient was used.

## Validation of the measures

To establish which errors each measure detects, the ground-truth F-actin and nuclei images of the 30 hMSC optical sections were altered in five known ways, and each altered image was scored as a prediction of the original with the same code path (Fig. 5; Supplementary Fig. 6; Supplementary Table 18). The conventional scores of the altered images were computed within $M$ for F-actin and within $V$ for nuclei, as for the input steps. Radial redistribution multiplied the image within $M$ by $\exp(-\alpha\rho)$, moving intensity towards the rim for $\alpha > 0$ and towards the core for $\alpha < 0$ without displacing any pixel. Structure replacement blended the image with its own radial profile, computed on 64 bins. The remaining families were uniform scaling of intensity, Gaussian blur, and additive Gaussian noise. Except for uniform scaling and noise, altered images were rescaled to the original total intensity within $M$. With the unaltered image as a control, 24 settings per target gave 1,440 scorings over 30 sections and two targets, of which 1,380 were alterations and 60 were controls. Both measures returned the no-error value on these controls. For radial redistribution, the multiplier actually achieved on the shell-to-core ratio was measured per section, and the observed transfer errors were located on this scale by interpolation (Supplementary Table 6; Supplementary Table 7).

## Statistics and reproducibility

All 48 sections that passed the image quality assessment were analysed. Sample size was not predetermined statistically. Spheroids that contributed two sections are listed in Supplementary Table 19, and the results obtained with one section per spheroid in Supplementary Tables 4 and

20. Cell type determined the cohorts, so sections were not randomly assigned. Investigators were not blinded. All measures were computed by code from the images. Values are reported per section in the released tables and summarised as medians with the number of sections in each direction. Counts and rank correlations in the test cohorts ($n = 11$ and $n = 7$) are descriptive. No inferential tests were applied. Training at ten initialisations assessed variation between models trained on the same specimens. The code checks the numerical results in the text against the released tables.

### Implementation

Models were implemented in PyTorch 2.11.0 with CUDA 12.8 and trained on one consumer GPU (GeForce RTX 5080 Laptop GPU, 17.1 GB; NVIDIA, USA). The random seeds of the alterations were derived from the section identifiers, and all models were scored by the same code. Each reported number can be regenerated from the released code, data, and checkpoints without retraining.

### Use of large language models

Claude Opus 4.8, 5.0, 5.5 (Anthropic, USA) were used to support code development, debugging, and refactoring. Claude Fable 5.0, 5.1, and 5.2 (Anthropic, USA) and ChatGPT 5.6 Sol and Astra (OpenAI, USA) were used to draft and edit text under the authors' direction. After using these tools, the authors reviewed and edited the content as necessary and take responsibility for the content of the published article.

## References

1. Khan, U., Koivukoski, S., Valkonen, M., Latonen, L. & Ruusuvuori, P. The effect of neural network architecture on virtual H&E staining: Systematic assessment of histological feasibility. *Patterns* **4**, 100725 (2023).

2. Cheng, S. *et al.* Single-cell cytometry via multiplexed fluorescence prediction by label-free reflectance microscopy. *Sci. Adv.* **7**, (2021).

3. Bai, B. *et al.* Label-Free Virtual HER2 Immunohistochemical Staining of Breast Tissue using Deep Learning. *BME Front.* **2022**, (2022).

4. Atwell, S. *et al.* Label-free imaging of 3D pluripotent stem cell differentiation dynamics on chip. *Cell Reports Methods* **3**, 100523 (2023).

5. Elmalam, N., Ben Nedava, L. & Zaritsky, A. In silico labeling in cell biology: Potential and limitations. *Curr. Opin. Cell Biol.* **89**, 102378 (2024).

6. Dilek, Y. *et al.* Spatial and longitudinal monitoring of cartilage and intervertebral disc extracellular matrix formation using proteoglycan building blocks and click chemistry: specificity, quantification, and detection upon subcutaneous implantation. *Acta Biomater.* **222**, 274–288 (2026).

7. Imboden, S., Liu, X., Payne, M. C., Hsieh, C.-J. & Lin, N. Y. C. Trustworthy in silico cell labeling via ensemble-based image translation. *Biophysical Reports* **3**, 100133 (2023).

8. Arridge, S., Maass, P., Öktem, O. & Schönlieb, C.-B. Solving inverse problems using data-driven models. *Acta Numerica* **28**, 1–174 (2019).

9. Bubba, T. A. *et al.* Learning the invisible: a hybrid deep learning-shearlet framework for limited angle computed tomography. *Inverse Probl.* **35**, 064002 (2019).

10. Bhadra, S., Kelkar, V. A., Brooks, F. J. & Anastasio, M. A. On Hallucinations in Tomographic Image Reconstruction. *IEEE Trans. Med. Imaging* **40**, 3249–3260 (2021).

11. Cohen, J. P., Luck, M. & Honari, S. Distribution Matching Losses Can Hallucinate Features in Medical Image Translation. in *Medical Image Computing and Computer Assisted Intervention – MICCAI 2018* (eds. Frangi, A. F., Schnabel, J. A., Davatzikos, C., Alberola-López, C. & Fichtinger, G.) 529–536 (Springer, Cham, Granada, Spain, 2018). doi:10.1007/978-3-030-00928-1_60.

12. Ounkomol, C., Seshamani, S., Maleckar, M. M., Collman, F. & Johnson, G. R. Label-free prediction of three-dimensional fluorescence images from transmitted-light microscopy. *Nat. Methods* **15**, 917–920 (2018).

13. Elmalam, N. & Zaritsky, A. Cell context-dependent in silico organelle localization in label-free microscopy images. *Nat. Methods* **23**, 405–416 (2026).

14. Ben Nedava, L. *et al.* Trustworthy in silico labeling via semantic visual interpretability of image-to-image translation. *bioRxiv preprint* https://doi.org/10.64898/2026.08.13.744455 (2026) doi:10.64898/2026.08.13.744455.

15. Guo, S.-M. *et al.* Revealing architectural order with quantitative label-free imaging and deep learning. *Elife* **9**, (2020).

16. Chen, J., Viana, M. P. & Rafelski, S. M. When seeing is not believing: application-appropriate validation matters for quantitative bioimage analysis. *Nat. Methods* **20**, 968–970 (2023).

17. Li, W. & Way, G. P. On doubting image quality assessment metrics for microscopy virtual staining. *bioRxiv preprint* https://doi.org/10.64898/2026.08.31.748410 (2026) doi:10.64898/2026.08.31.748410.

18. Medina, D. L. *et al.* TrkB regulates neocortex formation through the Shc/PLCγ-mediated control of neuronal migration. *EMBO J.* **23**, 3803–3814 (2004).

19. Dolega, M. E. *et al.* Cell-like pressure sensors reveal increase of mechanical stress towards the core of multicellular spheroids under compression. *Nat. Commun.* **8**, 14056 (2017).

20. Durongbhan, P. *et al.* From imaging to mechanical inference: A systematic review of characterisation fidelity in scaffold-free 3D biological constructs. *Mater. Today Adv.* **33**, 101108 (2027).

21. Lee, W. *et al.* Dispersible hydrogel force sensors reveal patterns of solid mechanical stress in multicellular spheroid cultures. *Nat. Commun.* **10**, 144 (2019).

22. Tomida, K., Kim, J., Maeda, E., Adachi, T. & Matsumoto, T. Spatiotemporal analysis of multi-scale cell structure in spheroid culture reveals hypertrophic chondrocyte differentiation. *Cell Tissue Res.* **397**, 263–274 (2024).

23. Kim, J. & Adachi, T. Cell-fate decision of mesenchymal stem cells toward osteocyte differentiation is committed by spheroid culture. *Sci. Rep.* **11**, (2021).

24. Kim, J., Inagaki, T., Sunaga, J., Adachi, T. & Matsumoto, T. Effect of chemically induced osteogenesis supplements on multicellular behavior of osteocytic spheroids. *Biochem. Biophys. Res. Commun.* **622**, 79–85 (2022).

25. Winetraub, Y. *et al.* Noninvasive virtual biopsy using micro-registered optical coherence tomography (OCT) in human subjects. *Sci. Adv.* **10**, (2024).

26. Sun, H., Fu, X., Abraham, S., Jin, S. & Murphy, R. F. Improving and evaluating deep learning models of cellular organization. *Bioinformatics* **38**, 5299–5306 (2022).

27. Geirhos, R. *et al.* Shortcut learning in deep neural networks. *Nat. Mach. Intell.* **2**, 665–673 (2020).

28. Li, H., Liu, S., Deguchi, S. & Matsunaga, D. Diffusion model predicts the geometry of actin cytoskeleton from cell morphology. *PLoS Comput. Biol.* **20**, e1012312 (2024).

29. Araujo, A., Norris, W. & Sim, J. Computing Receptive Fields of Convolutional Neural Networks. *Distill* **4**, (2019).

30. Tonks, S. *et al.* A Proper Scoring Rule for Virtual Staining. *arXiv preprint* arXiv:2602.23305 (2026).

31. Kakei, Y., Akashi, M., Shigeta, T., Hasegawa, T. & Komori, T. Alteration of Cell–Cell Junctions in Cultured Human Lymphatic Endothelial Cells with Inflammatory Cytokine Stimulation. *Lymphat. Res. Biol.* **12**, 136–143 (2014).

32. Ilan, I. S., Yslas, A. R., Peng, Y., Lu, R. & Lee, E. A 3D Human Lymphatic Vessel-on-Chip Reveals the Roles of Interstitial Flow and VEGF-A/C for Lymphatic Sprouting and Discontinuous Junction Formation. *Cell. Mol. Bioeng.* **16**, 325–339 (2023).

33. Fischer, H. *et al.* DNase1L2 Degrades Nuclear DNA during Corneocyte Formation. *Journal of Investigative Dermatology* **127**, 24–30 (2007).

34. Wolberink, E. A. W., van Erp, P. E. J., Teussink, M. M., van de Kerkhof, P. C. M. & Gerritsen, M. J. P. Cellular features of psoriatic skin: Imaging and quantification using in vivo reflectance confocal microscopy. *Cytometry B Clin. Cytom.* **80B**, 141–149 (2011).

35. Asaf, M. Z. *et al.* Dual contrastive learning based image-to-image translation of unstained skin tissue into virtually stained H&E images. *Sci. Rep.* **14**, 2335 (2024).

36. Kim, J., Tomida, K., Matsumoto, T. & Adachi, T. Spheroid culture for chondrocytes triggers the initial stage of endochondral ossification. *Biotechnol. Bioeng.* **119**, 3311–3318 (2022).

37. Kim, J., Kigami, H. & Adachi, T. Characterization of self-organized osteocytic spheroids using mouse osteoblast-like cells. *Journal of Biomechanical Science and Engineering* **15**, (2020).

38. Durongbhan, P., Davey, C. E. & Stok, K. S. SPHARM-PDM based image preprocessing pipeline for quantitative morphometric analysis (QMA) for in situ joint assessment in rabbit and rat models. *Sci. Rep.* **12**, 1113 (2022).

39. Durongbhan, P. *et al.* Improving comparability of microCT assessment and reporting of subchondral bone in mouse models of osteoarthritis. *Osteoarthritis Cartilage* **34**, 1161–1175 (2026).

40. Ronneberger, O., Fischer, P. & Brox, T. U-net: Convolutional networks for biomedical image segmentation. in *Medical Image Computing and Computer-Assisted Intervention – MICCAI 2015* (eds. Navab, N., Hornegger, J., Wells, W. M. & Frangi, A. F.) vol. 9351 234–241 (Springer Verlag, 2015).

41. Wu, Y. & He, K. Group Normalization. *Int. J. Comput. Vis.* **128**, 742–755 (2020).

42. Yu, F. & Koltun, V. Multi-scale context aggregation by dilated convolutions. in *4th International Conference on Learning Representations, ICLR 2016 - Conference Track Proceedings* (San Juan, Puerto Rico, 2016). doi:https://doi.org/10.48550/arXiv.1511.07122.

43. Otsu, N. A Threshold Selection Method from Gray-Level Histograms. *IEEE Trans. Syst. Man Cybern.* **9**, 62–66 (1979).

44. Durongbhan, P., Davey, C. E. & Stok, K. S. Empirical Modelling Workflow for Resolution Invariant Assessment of Osteophytes. *IEEE Trans. Biomed. Eng.* **71**, 3523–3530 (2024).

45. Wang, Z., Bovik, A. C., Sheikh, H. R. & Simoncelli, E. P. Image quality assessment: from error visibility to structural similarity. *IEEE Transactions on Image Processing* **13**, 600–612 (2004).

## Acknowledgements

The contributions of Jeonghyun Kim and Pholpat Durongbhan were supported by the Grant-in-Aid for JSPS Research Fellows (JSPS KAKENHI Grant Number JP26KF0146) and the Tateisi Science and Technology Foundation Research Grant. Pholpat Durongbhan is an International Research Fellow of the Japan Society for the Promotion of Science (Postdoctoral Fellowships for Research in Japan (Standard); Fellowship ID P26065). Jeonghyun Kim and Taiji Adachi were also partially supported by the Cooperative Research Program (Joint Usage/Research Center program) of the Institute for Life and Medical Sciences, Kyoto University (fiscal years 2025 and 2026), and by the Japan Science and Technology Agency (JST) through the Core Research for Evolutionary Science and Technology (CREST) program (JPMJCR22L5). The funders had no role in the writing of the manuscript or in the decision to submit the manuscript for publication.

The authors thank Dr Saemi Choi for her insightful comments and for helpful discussions that contributed to the revision of the manuscript.

## Author contributions

PD and JK conceived the study, curated the data, and administered the project. PD, TA and JK acquired funding; PD, KK, TA and JK contributed resources. PD developed the methodology and software, performed the analysis, validation, and visualisation, and wrote the original draft. All authors reviewed and edited the manuscript. PD and JK take responsibility for the integrity of the work as a whole.

## Competing interests

The authors declare no competing interests.

## Data availability

The paired brightfield and fluorescence images of all 48 optical sections, the section manifest, and every scored per-section table are deposited at Zenodo under a CC BY 4.0 licence (https://doi.org/10.5281/zenodo.25549612).

## Code availability

The training, scoring, and table code and the trained checkpoints are released under an MIT licence at Zenodo (https://doi.org/10.5281/zenodo.25549496), with the GitHub repository linked from the record.

# Tables

**Table 1 |** Spheroid cohorts used for model training and evaluation

| Cohort | Candidates | Excluded | Included sections (spheroids) | Imaging days ($n$) | Culture age, days ($n$) | Input and target channels ($n$) | Role in the primary experiments |
| --- | --- | --- | --- | --- | --- | --- | --- |
| hMSC | 33 | 3 | 30 (27) | 6 | 2 (16); 7 (6); not available (8) | brightfield, F-actin (Alexa Fluor 488), nuclei (9); brightfield, F-actin (Alexa Fluor 546), nuclei (21) | Spatial input ablation, cross-validation, and training for transfer |
| MC3T3-E1 | 16 | 5 | 11 (9) | 6 | 2 (4); 7 (2); not available (5) | brightfield, F-actin (Alexa Fluor 488), nuclei (1); brightfield, F-actin (Alexa Fluor 546), nuclei (10) | Evaluation of transfer from hMSC |
| ATDC5 | 7 | 0 | 7 (7) | 2 | not available (7) | brightfield, F-actin (Alexa Fluor 546), nuclei (7) | Evaluation of transfer from hMSC |

Only imaging days represented among the included sections are counted. The number of spheroids is given in parentheses after the number of included sections, since five spheroids contributed two sections each (Supplementary Table 19). For culture age and channel assignment, numbers in parentheses count optical sections. The Methods describe the culture periods for each cell type. ‘Not available’ indicates that the culture age could not be confirmed from the records for that section. In the mixed-training experiments, sections from one mouse cell type were included in training and the model was tested on the other.

# Supplementary materials

## What a virtual stain reads from the specimen and what it fills in from training

Pholpat Durongbhan[1, *], Kosaku Kurata[1], Taiji Adachi[2], Jeonghyun Kim[1, *]

[1]Department of Mechanical Engineering, Graduate School of Engineering, Kyushu University, Fukuoka, Japan

[2]Department of Biosystems Science, Institute for Life and Medical Sciences, Kyoto University, Kyoto, Japan

[*]Corresponding authors:

Pholpat Durongbhan (p.durongbhan@kyudai.jp)

Jeonghyun Kim (jkim@mech.kyushu-u.ac.jp)

# Supplementary Methods

## Radial-profile landmarks and sensitivity to the band edges

The peak and the plateau of each ground-truth radial profile were located using the 20-bin radial profile of Eq. 1 (Supplementary Fig. 13a; Supplementary Table 13). The peak was taken as the bin with maximum intensity, and the plateau as the first bin from which intensity stays within a tenth of the peak-to-minimum range above the minimum. The plateau is undefined for a radial profile that does not exhibit these characteristics.

For F-actin, the peak lay at a median $\rho$ of 0.125 in hMSC (all 30 optical sections) and ATDC5 (all 7), and at 0.225 in MC3T3-E1 (all 11). The plateau lay at a median $\rho$ of 0.525 in hMSC (27 sections), 0.875 in ATDC5 (6), and 0.625 in MC3T3-E1 (4). The median F-actin peak thus lay near the rim in all three cell types. The cell types differed in how far the decline behind the peak extended, which is consistent with their different radial organisation. These differences do not affect shell/core band definitions, which were fixed from the hMSC profiles alone.

For nuclei, a plateau was defined in only 5 of 30 hMSC, 2 of 11 MC3T3-E1, and no ATDC5 sections, so the nuclei profiles were not used to place the bands. The sensitivity of the shell-to-core ratio to the band edges was tested on a grid that moved the outer-shell edge across 0.10, 0.15, 0.20, 0.25, and 0.30 and the core edge across 0.40, 0.50, and 0.60 (Supplementary Fig. 13b). Across the 15 settings, the median ground-truth F-actin shell-to-core ratio of the hMSC sections ranged from 4.14 to 7.95, and the medians of the three cell types kept the same order (MC3T3-E1 below ATDC5 below hMSC).

## Sensitivity of the shell-to-core ratio to normalisation

The shell-to-core ratio depends on the min-max normalisation, which subtracts the minimum of each frame before scaling. As the shell-to-core ratio is a ratio of two mean intensities, it is unaffected by scaling, whereas subtraction will move it away from 1. In the 30 hMSC optical sections, the median frame minimum was 8 of 255 grey levels for F-actin and 9 of 255 for nuclei. Therefore, the absolute value of a shell-to-core ratio is specific to the normalisation used in this study. The normalisation shift in Supplementary Table 13 is the change in the ground-truth shell-to-core ratio of the hMSC sections caused by the subtraction, in either direction, as a percentage of the ratio without the subtraction. The models were trained to predict the normalised ground truth, and the shell-to-core ratio of each prediction was computed on the model output without further scaling. The shell-to-core ratios of a prediction and of its ground truth are thus on the same scale.

## Fluorescence detection in the spheroid core

To assess whether fluorescence could still be detected in regions of weak F-actin staining, nine optical sections from seven hMSC spheroids stained for both filamentous and globular actin (G-actin) were examined. G-actin was labelled with Alexa Fluor 488-conjugated deoxyribonuclease I (Invitrogen, USA) for 15 min at room temperature and F-actin with Alexa Fluor 546-conjugated phalloidin. The two fluorescence images were normalised separately and compared using the same spheroid mask and bands within each section.

In all nine sections, the normalised core intensity was higher for G-actin than for F-actin, and the shell-to-core ratio was lower (Supplementary Fig. 15). The median shell-to-core ratios were 10.41 for F-actin and 4.75 for G-actin. Fluorescence was therefore detectable in the same regions where F-actin staining was weak, although this comparison cannot exclude attenuation in either channel.

## Mean and median forms of the hMSC average profile

The hMSC average profile used in this study is the mean radial profile of the 30 training images, applied to the outline of each test section. A second form can also be computed from the median radial profile. For F-actin, the two forms differed by about 13 per cent, with a median shell-to-core ratio of 5.24 and 5.22 for the mean form against 5.93 and 5.91 for the median form (MC3T3-E1 and ATDC5, respectively). For nuclei, the two forms differed by about 3 per cent. Across the ten initialisations, the median F-actin ratio predicted by the U-Net on the same optical sections ranged from 3.69 to 6.95 in MC3T3-E1 and from 4.67 to 11.17 in ATDC5 (Supplementary Table 5). This range was wider than the difference between the two forms and extended on both sides of them. Neither form therefore reproduces the U-Net's predictions. Both forms were more rim-heavy than the ground truth of either test cell type. Therefore, the conclusion of this manuscript remains valid for either form.

## Nuclei smoothing scale

The smoothing scale $\sigma = 5.5218$ pixels was derived once, from the 24 optical sections used for training in the development fold (imaging day H2 held out), and was then fixed. The Gaussian kernel was applied over the whole 512-pixel frame, with reflecting boundaries and truncation at four standard deviations, before the mask was applied, and the smoothed image was not renormalised. Recomputing the rule on the training sections in each of the other five folds gave scales of 5.89 to 6.09 pixels. These scales were not used. Every nuclei density field in this paper was computed at the fixed scale. Because residual correlation for nuclei was computed after this smoothing, this measure is insensitive to blur below the smoothing scale (Supplementary Table 7).

## Admissibility of the compact networks and the window of the linear model

Under the admissibility criterion, a compact-network setting was included in the transfer comparison only if its median residual correlation at Step 5 (full-brightfield) was positive and exceeded its Step 1 (outline-only) value in each of the six folds (Supplementary Table 17). The nuclei setting at 19 pixels was excluded because its Step 5 value was positive in five of the six folds and exceeded its Step 1 value in only three. Every other setting passed in every fold. The features of the linear model are truncated at four standard deviations, so its window spans about 67 pixels, which lies between the receptive fields of the 37- and 79-pixel compact networks.

## Check for a lattice pattern in the compact-network output

Dilated convolutions can leave a lattice pattern in the output at the spacing of the dilation. The dilation schedules of the compact networks cycle the dilation to avoid this (Supplementary Table 16). As a check, the radial power spectra of the compact-network predictions of three hMSC optical sections were compared with those of the ground-truth images (Supplementary Fig. 14). At the largest receptive field (259 pixels), the nuclei spectra showed a faint feature at the 4-pixel lattice frequency, and five of the six spectra, across both targets, rose faintly towards the 2-pixel lattice frequency. Both features lay 2.2 to 3.0 decades below the ground-truth spectrum. No feature appeared at the 8-, 16-, or 32-pixel lattice frequencies.

## Effect of optical sections from the same spheroid

The 48 optical sections were obtained from 43 spheroids. Three hMSC and two MC3T3-E1 spheroids each contributed two sections (Supplementary Table 19). For two of the hMSC spheroids and one MC3T3-E1 spheroid, the two sections were exported from one z-stack and lay 14 to 24 μm apart along the optical axis. The other hMSC spheroid and the other MC3T3-E1 spheroid were each imaged twice, 76 s and 41 min apart, respectively. Sections were assigned to spheroids from the acquisition records of the microscope and the brightfield images.

No model in this study was trained on one section of a spheroid and scored on the other as an unseen section. Each pair of sections was acquired on the same imaging day. Within the hMSC cohort, both sections of a pair were therefore held out together in cross-validation. On transfer, both belonged to the training cell type or to a test cell type. In the mixed training sets, the sections of the added cell type were used during training as a whole cohort. MX0, MX1, and MX2 were trained on all 30 hMSC sections, so no hMSC section was removed from training in these three. In MX3 and MX4, the retained hMSC sections were drawn by spheroid, so that the two sections of a spheroid were retained or removed together (Methods).

Training on one section per hMSC spheroid changed the transfer results by less than the variation across initialisations. Three hMSC spheroids were each represented by two sections among the 30 training sections. To assess the effect, the full-brightfield U-Net model was also trained on 27 sections, one per hMSC spheroid, at the same ten initialisations and for both targets. For a spheroid with two sections, the section nearer the midpoint of the z-stack or the first of the two scans was kept. The F-actin error in radial placement had a median across the ten initialisations of 3.65 and 2.15 with 27 sections, against 3.41 and 1.98 with all 30 sections (MC3T3-E1 and ATDC5, respectively). The predicted F-actin shell-to-core ratio exceeded the ground-truth ratio in 17 or 18 of the 18 test sections at each initialisation with 27 sections, against 16 to 18 with 30 sections. For both targets and both test cell types, the median error in radial placement with 27 sections lay within the range of the ten initialisations with 30 sections, as did the median residual correlation (Supplementary Table 4).

Counted by spheroid, the error in radial placement and the residual correlation changed little. For this count, the values of the two sections of a spheroid were averaged. In addition, the summaries were recomputed for each choice of one section per spheroid, with four choices in MC3T3-E1 and eight in hMSC (Supplementary Table 20). At the primary initialisation, the F-actin error in radial placement on MC3T3-E1 was 4.48 by section, 4.48 with the two sections averaged, and 4.01 to 4.70 across the four choices. The predicted F-actin shell-to-core ratio exceeded the ground-truth ratio in each of the 9 MC3T3-E1 spheroids. In hMSC, the median residual correlation of the held-out predictions was 0.48 for F-actin by either count, and 0.33 by section against 0.34 by spheroid for nuclei. The value that changed most was the median predicted F-actin shell-to-core ratio on MC3T3-E1, at 6.95 by section and 5.36 by spheroid. In hMSC, the standard deviation of the predicted F-actin residual in the core was 28.5 per cent of the measured value by section and 25.6 per cent by spheroid. Therefore, either approach would lead to the same conclusions.

# Supplementary Figures

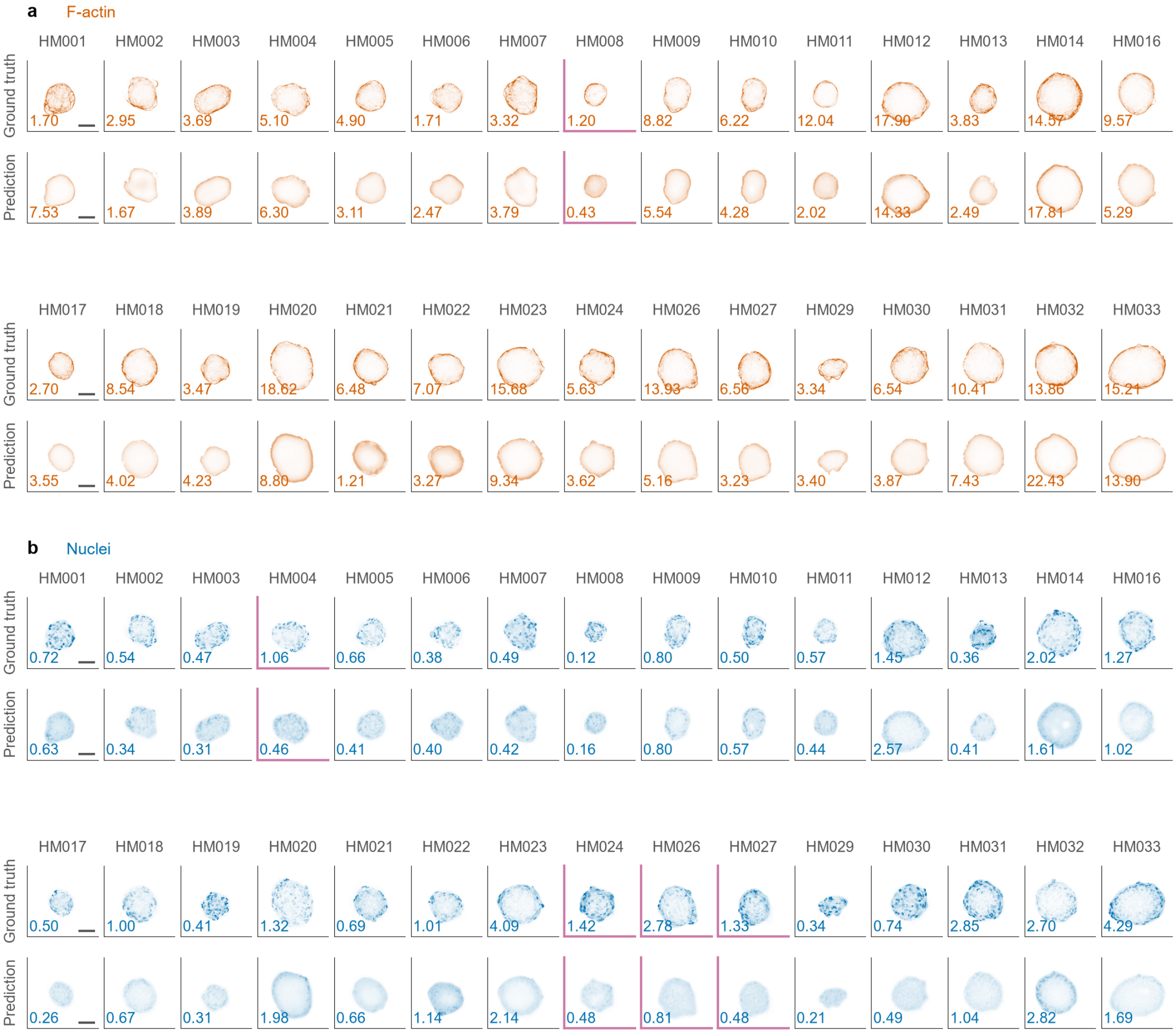

**Supplementary Fig. 1 |** Ground-truth and predicted images of all 30 hMSC optical sections for (a) F-actin and (b) nuclei. In each pair of rows, the upper row shows the ground truth and the lower row shows the prediction of the full-brightfield model trained at the primary initialisation on sections acquired on the other five imaging days. Both targets are shown as acquired, without the smoothing used to score nuclei. Each image is labelled with its shell-to-core ratio. Fluorescence is shown inside each section’s outline, on one intensity scale. The images of each row are drawn at one spatial scale. Coloured frames mark sections in which the prediction reversed the measured contrast between the outer shell and the core. A pink frame marks a prediction that is brighter in the core where the ground truth is brighter in the outer shell. No hMSC section shows the reverse. Section identifiers follow the released manifest. Scale bars, 50 μm.

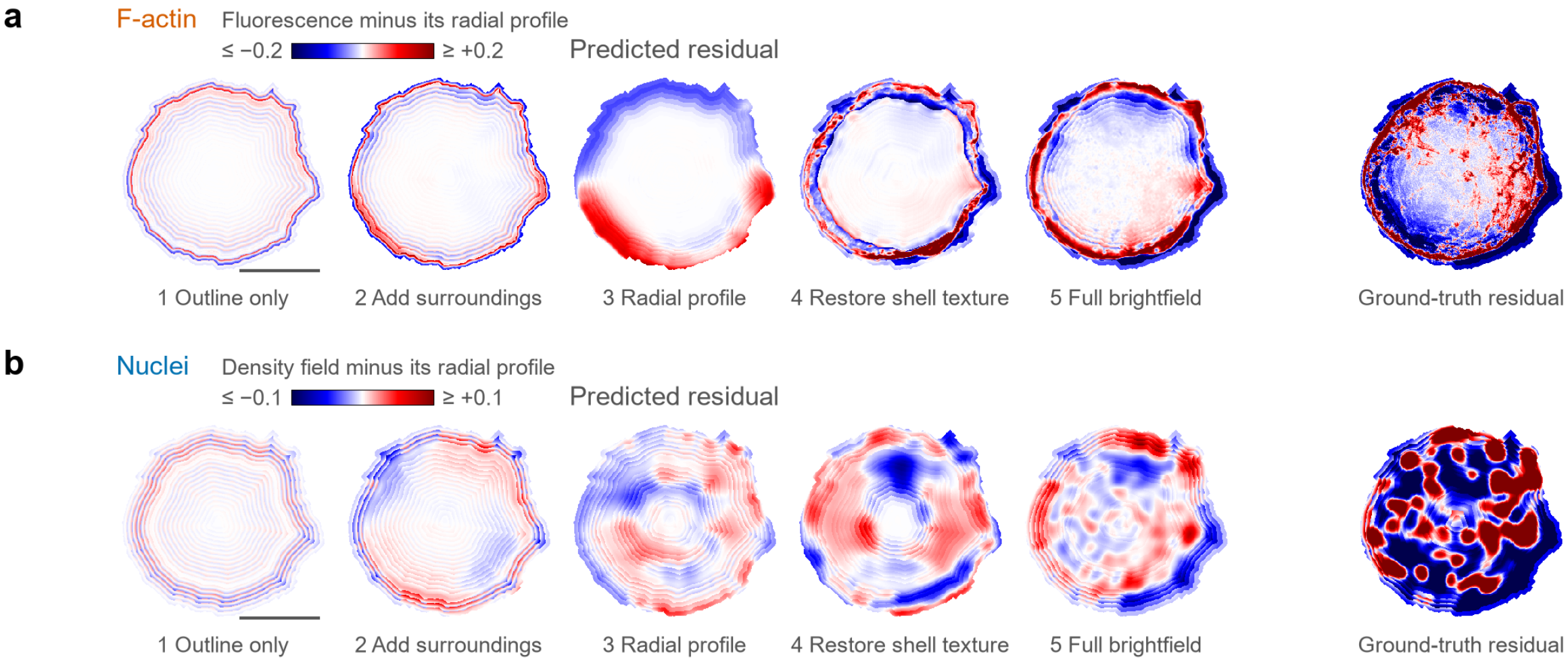

**Supplementary Fig. 2 |** Residuals of the held-out predictions of an exemplar hMSC spheroid at each input step, for (a) F-actin and (b) nuclei. For each step, a model trained on sections acquired on the other five imaging days predicted the fluorescence of the same section. Each row shows the residuals of these predictions and of the ground truth, as compared in Fig. 2. Red and blue indicate values above and below the radial profile, respectively. For nuclei, the radial profile was subtracted from each smoothed density field ($\sigma = 5.52$ pixels). Colour scales are clipped at ±0.2 for F-actin and ±0.1 for nuclei. Values beyond these scales cover 16.1 per cent (F-actin) and 34.8 per cent (nuclei) of the pixels inside the outline in the ground-truth residuals. In the predicted residuals, such values cover at most 5.6 per cent. Scale bars, 50 μm.

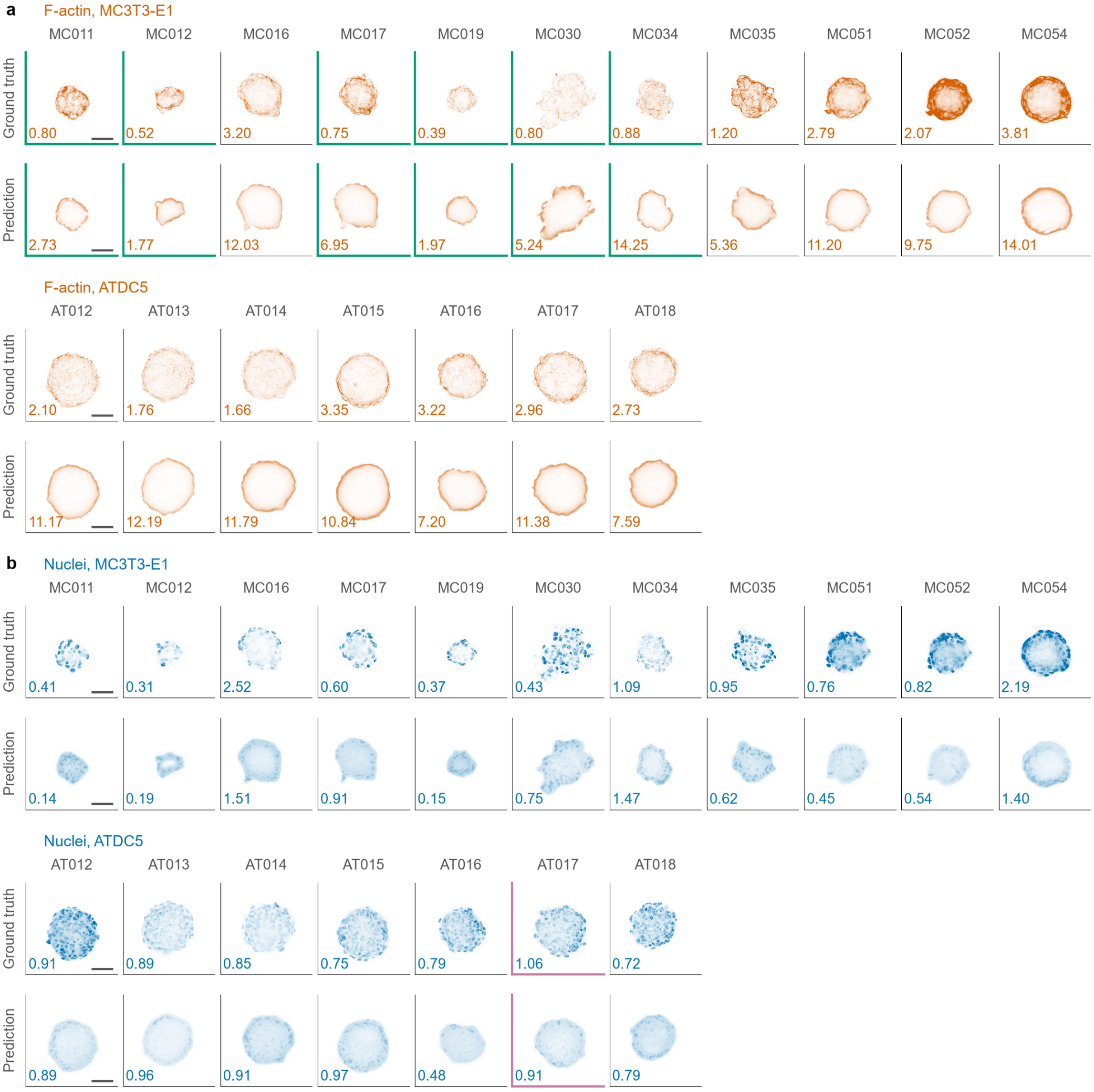

**Supplementary Fig. 3 |** Ground-truth and predicted images of the 11 MC3T3-E1 and 7 ATDC5 optical sections for (a) F-actin and (b) nuclei. In each pair of rows, the upper row shows the ground truth and the lower row shows the prediction of the full-brightfield model trained on all 30 hMSC sections, at the primary initialisation. Both targets are shown as acquired, without the smoothing used to score nuclei. Each image is labelled with its shell-to-core ratio. Fluorescence is shown inside each section’s outline, on one intensity scale. The images of each row are drawn at one spatial scale. MC034 was acquired at a smaller field of view and therefore appears smaller within its tiles. Coloured frames mark sections in which the prediction reversed the measured contrast between the outer shell and the core. A green frame marks a prediction that is brighter in the outer shell where the ground truth is brighter in the core. A pink frame marks the reverse. Section identifiers follow the released manifest. Scale bars, 50 μm.

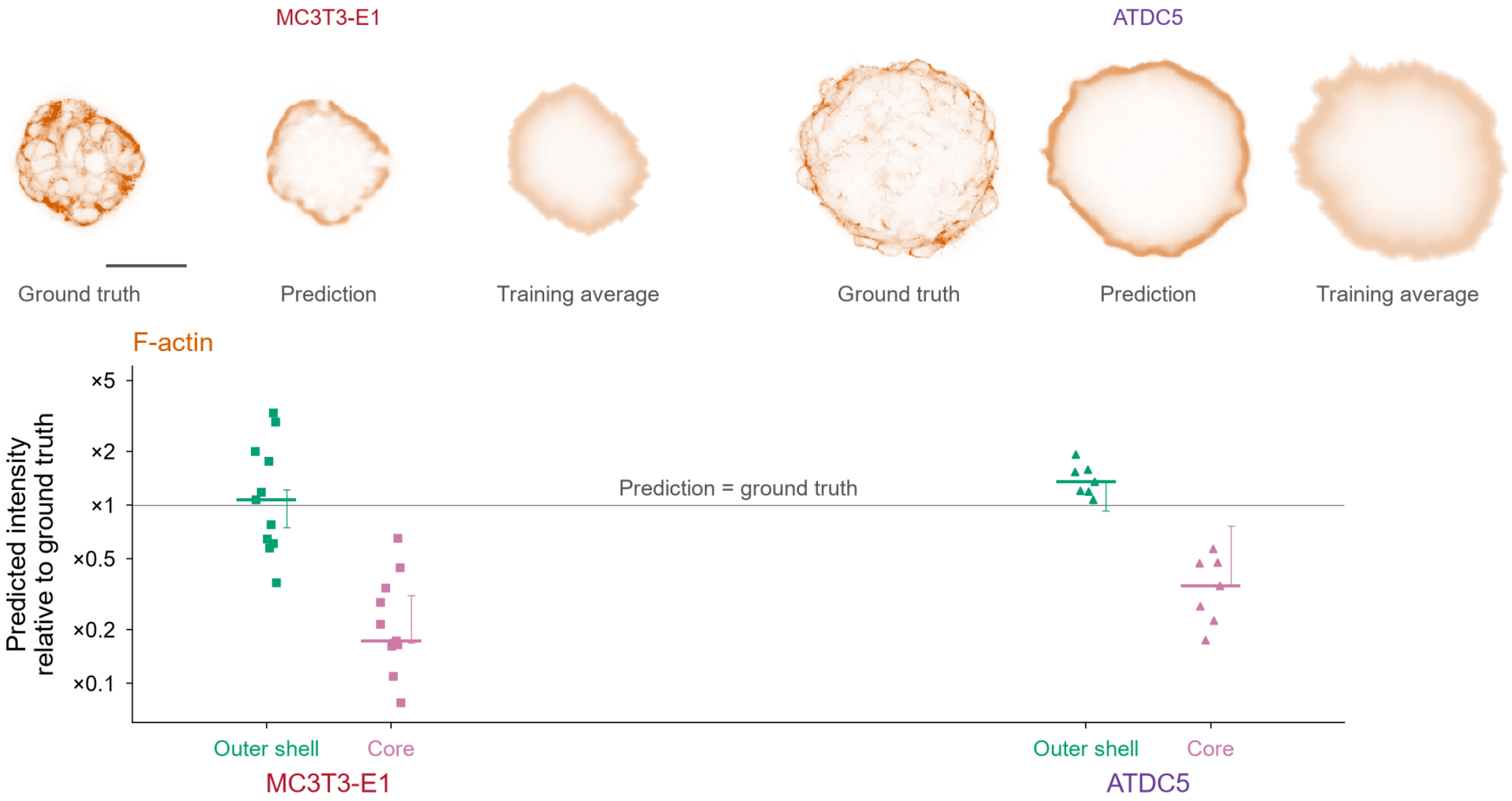

**Supplementary Fig. 4 |** Predicted F-actin intensity in the outer shell and the core on transfer. Images show F-actin of an exemplar MC3T3-E1 and ATDC5 spheroid on one intensity scale: the ground-truth image, the prediction of the full-brightfield model trained on all 30 hMSC sections, and the training average. The training average is the mean radial F-actin profile of the 30 hMSC training images mapped onto the outline of the spheroid. The plot shows, for each MC3T3-E1 (squares, $n = 11$) and ATDC5 section (triangles, $n = 7$), the mean predicted over the mean ground-truth intensity within the outer shell (green) and the core (pink), with medians (bars). The axis is logarithmic. A point below the line at ×1 (Prediction = ground truth) marks a region predicted darker than measured. Images and markers are from the primary initialisation. The thin bar beside each median spans its range over ten initialisations. Where the median at the primary initialisation lies near one end of that range, the bar extends mainly to one side. Scale bar, 50 μm.

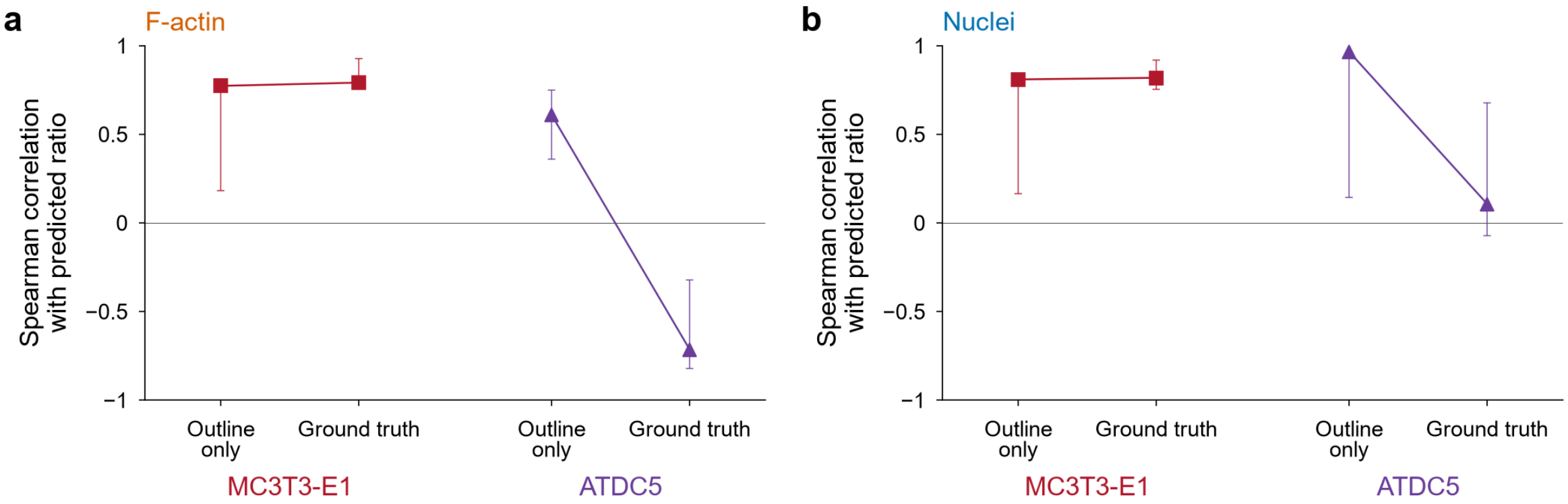

**Supplementary Fig. 5 |** Rank order of the predicted shell-to-core ratio on transfer, for (a) F-actin and (b) nuclei. Each marker is the Spearman correlation of the shell-to-core ratio predicted by the full-brightfield model with one of two references: the ratio predicted by the outline-only model, which sees only the shape (Outline only), and the ratio from the ground-truth image (Ground truth). Correlations were computed separately across MC3T3-E1 (red squares, $n = 11$) and ATDC5 (violet triangles, $n = 7$) sections, predicted by models trained on all 30 hMSC sections. Markers show the primary initialisation. Bars span ten initialisations. A correlation near 1 indicates close agreement in rank order. A negative correlation means that sections ranked higher by one measure tend to rank lower by the other.

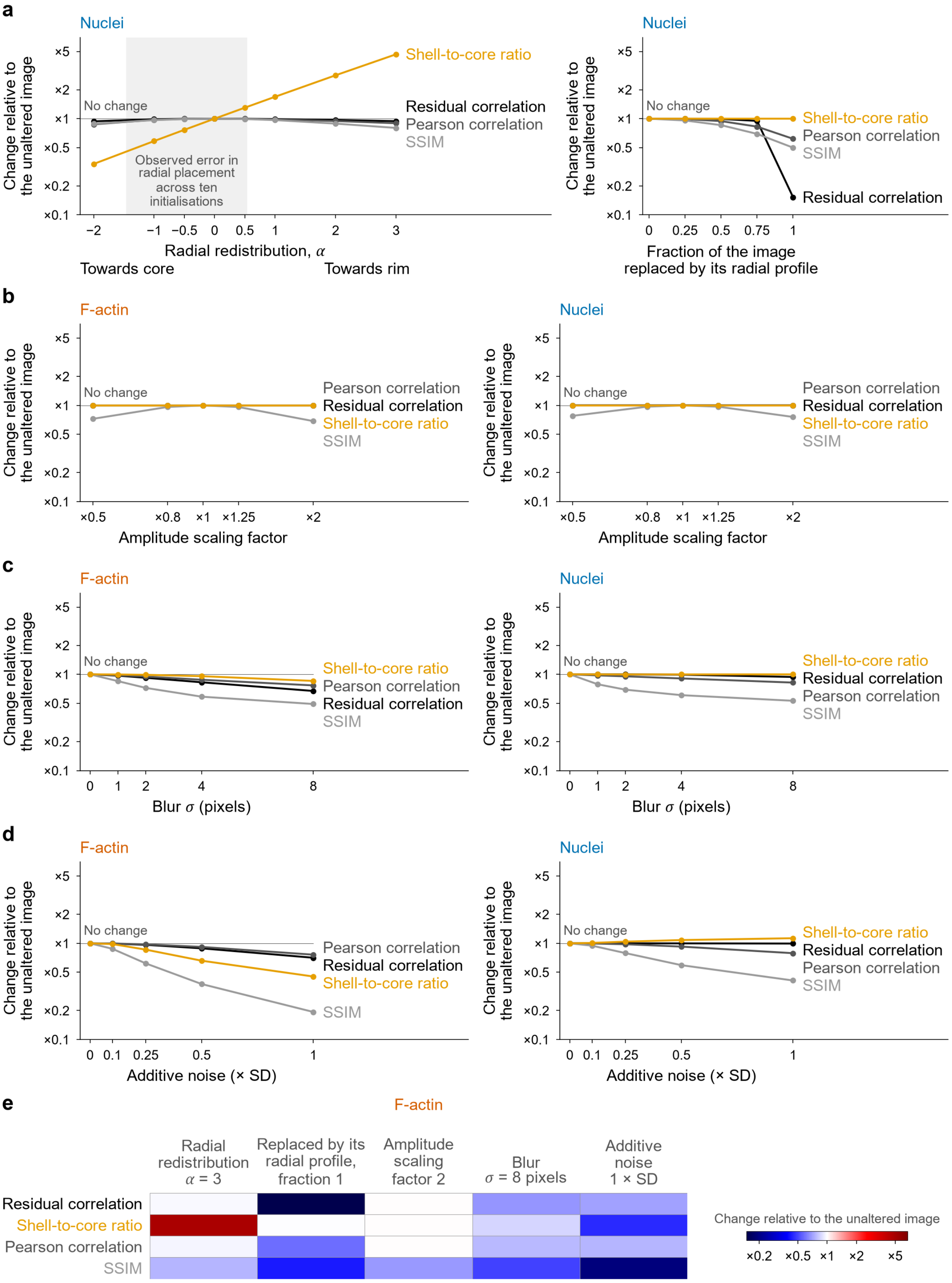

**Supplementary Fig. 6 |** Response of the four measures to controlled alterations in addition to those shown in Fig. 5. Plots show shell-to-core ratio (SCR), residual correlation ($r_{res}$), Pearson correlation, and SSIM as multiples of their values for the unaltered image (medians over the 30 hMSC optical sections), on logarithmic axes. Values above and below ×1 indicate increases and decreases, respectively. (a) Nuclei under radial redistribution and structure replacement. The shaded band marks the range of redistribution corresponding to the median errors in radial placement for nuclei on transfer

to MC3T3-E1 and ATDC5 across ten initialisations. (b) Amplitude scaling, (c) blur, and (d) additive noise, for F-actin and for nuclei. (e) Each measure at the largest setting of each alteration for F-actin (red: increased; blue: decreased). For nuclei, residual correlation was computed on density fields (Methods).

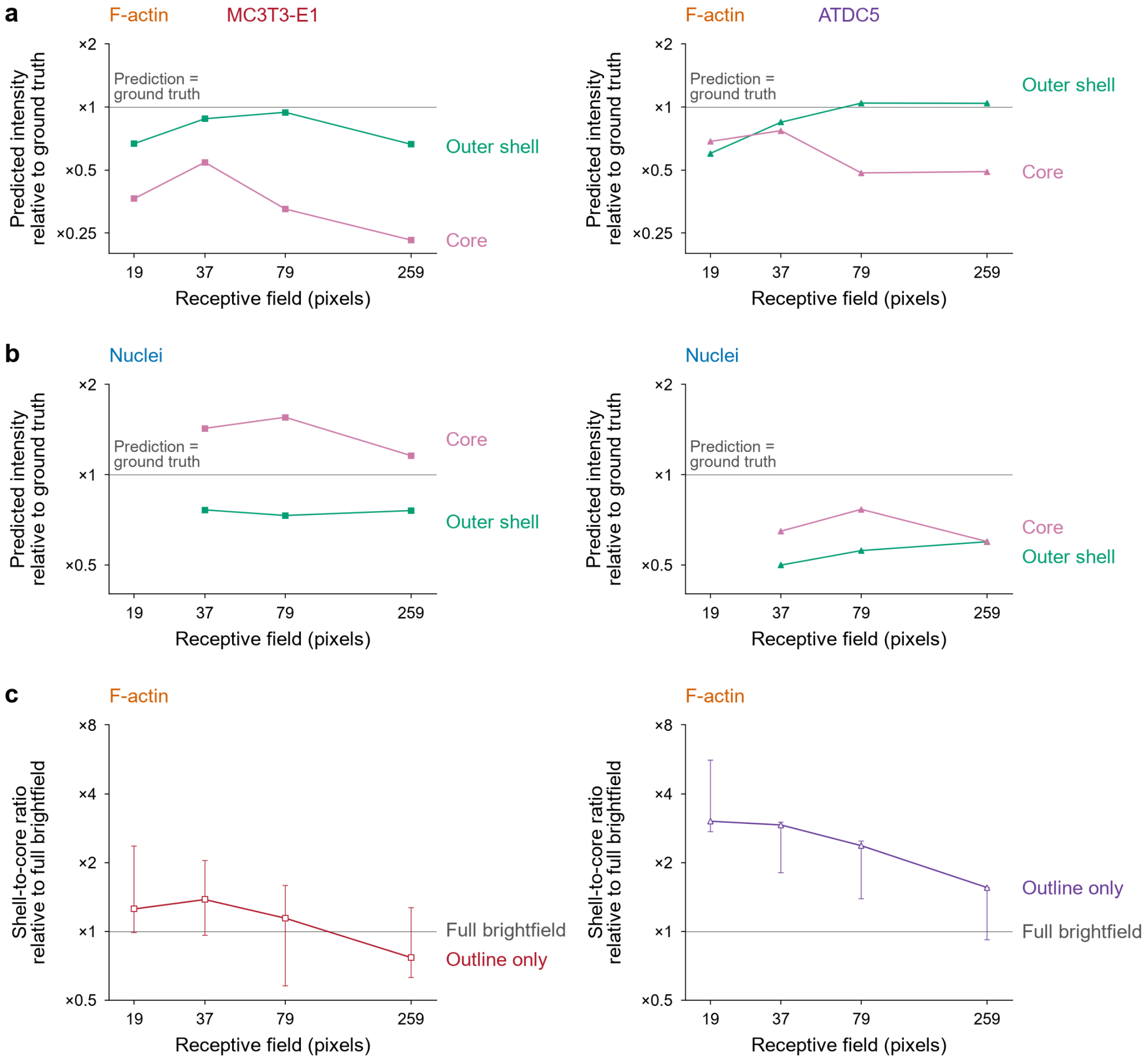

**Supplementary Fig. 7 |** Outer-shell and core intensity, and the outline-only comparison, for the compact networks on transfer to MC3T3-E1 and ATDC5 optical sections. These networks are small convolutional networks that differ only in receptive field. (a) Predicted F-actin intensity relative to the ground truth within the outer shell (green) and the core (pink) against receptive field, as medians across MC3T3-E1 (squares, $n = 11$) and ATDC5 (triangles, $n = 7$) sections at the primary initialisation, on a logarithmic axis. A point below the line at ×1 (Prediction = ground truth) marks a region predicted darker than measured. (b) The same for nuclei, without the 19-pixel setting, which failed the admissibility criterion (Supplementary Table 17). (c) F-actin shell-to-core ratio predicted by the outline-only compact network (hollow markers) relative to that predicted by its full-brightfield counterpart at each receptive field, reported as the exponentiated median of per-section log-ratios. A point above the line at ×1 (Full brightfield) means that the outline-only network predicted a more rim-heavy image than the full-brightfield network. Markers represent the primary initialisation, and bars span variations across ten initialisations.

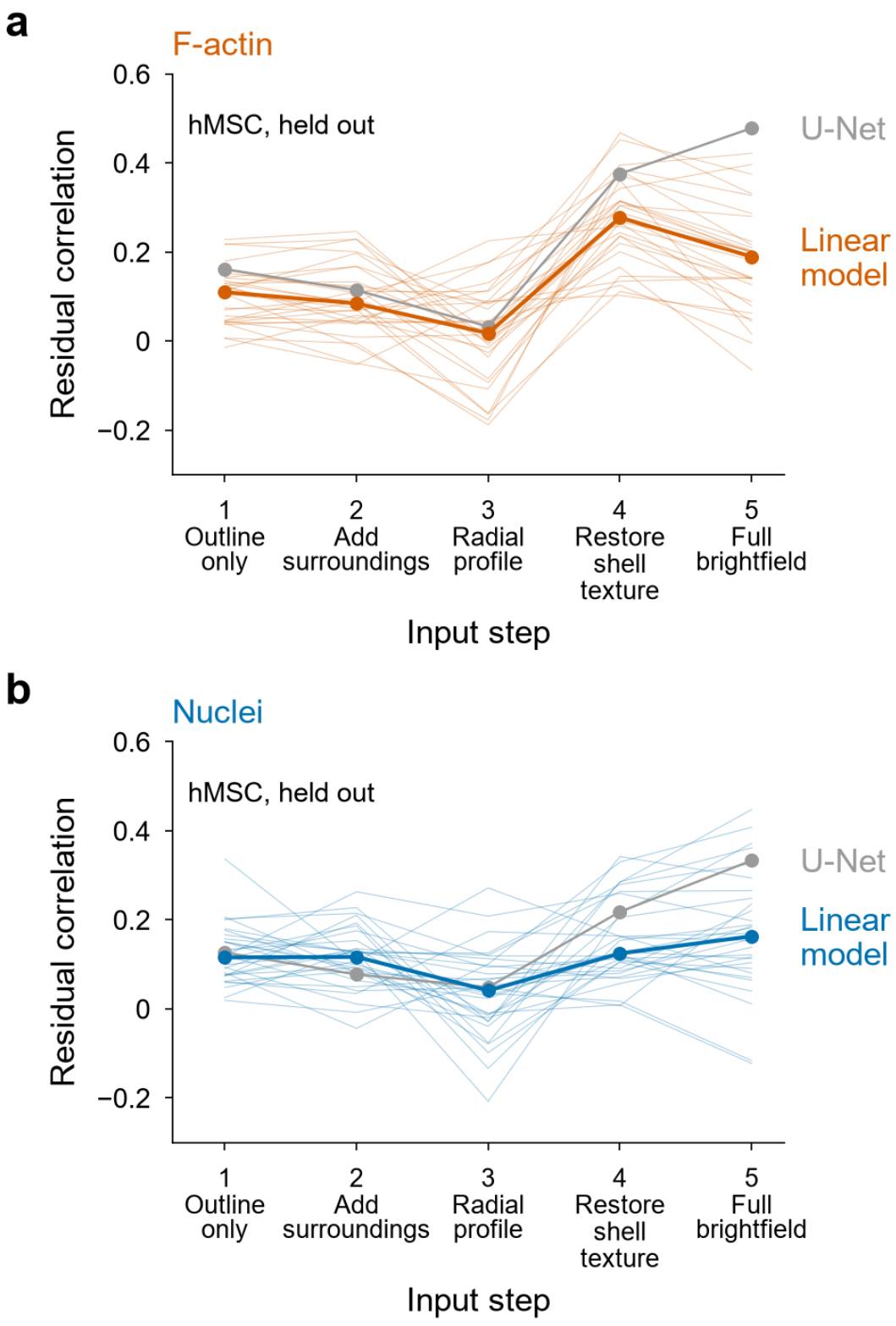

**Supplementary Fig. 8 |** Residual correlation ($r_{res}$) of the linear model across the five input steps for (a) F-actin and (b) nuclei in the 30 hMSC optical sections. Thin lines represent sections, each predicted by the linear model (ridge regression) fitted to sections acquired on the other five imaging days. Thick coloured lines indicate the median of the linear model, and grey lines indicate the median of the U-Net results at the same steps. Higher residual correlation indicates closer local agreement. For nuclei, residual correlation was computed on density fields (Methods).

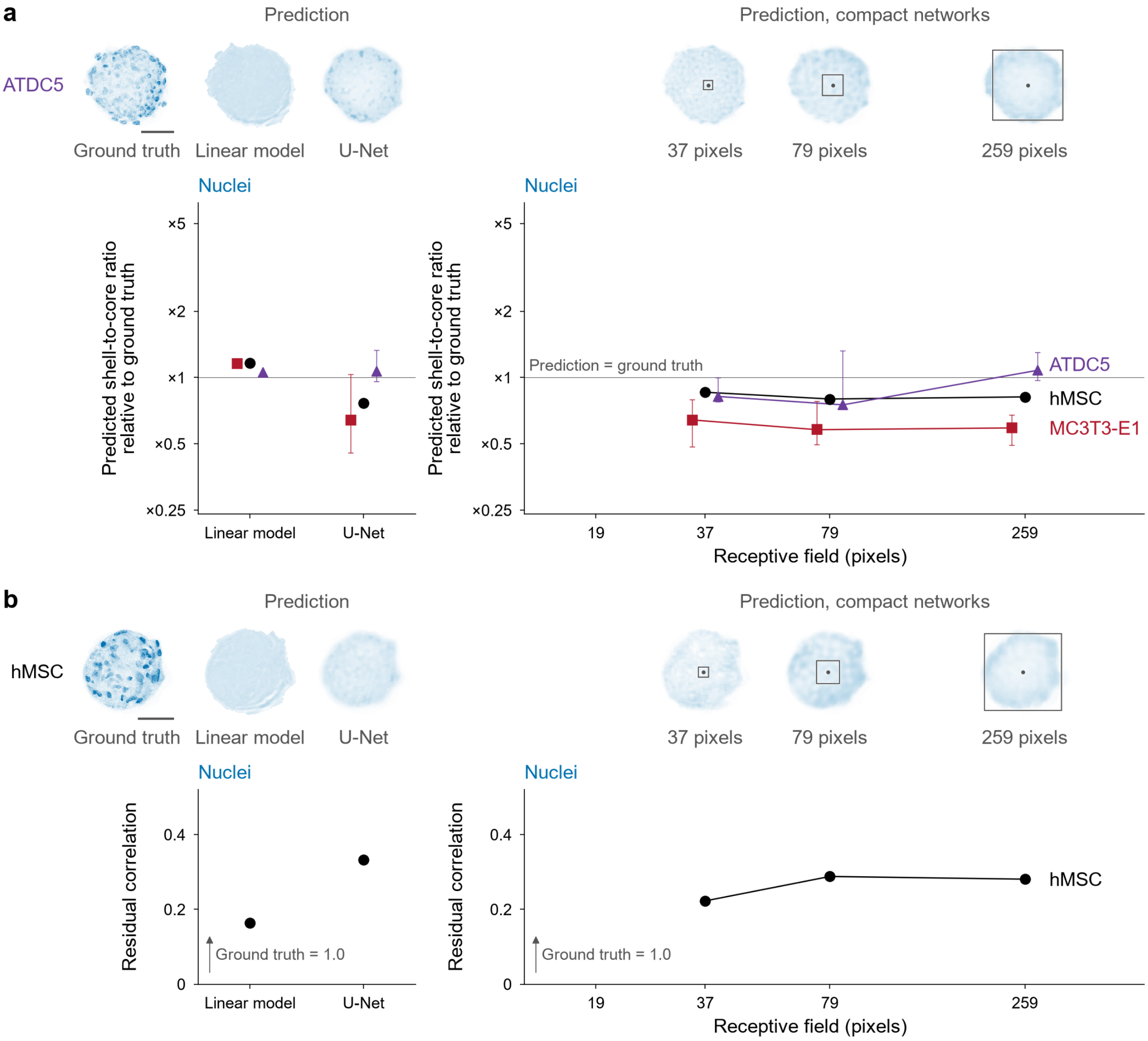

**Supplementary Fig. 9 |** Nuclei error in radial placement and residual correlation across models and receptive fields. The layout follows Fig. 6. (a) Nuclei of an exemplar ATDC5 spheroid as acquired (ground truth) and as predicted by the linear model (ridge regression), the U-Net, and the compact network at receptive fields of 37, 79, and 259 pixels, on one intensity scale; each receptive field is drawn at true scale (square) around the pixel farthest from the outline (dot). Plots show the predicted shell-to-core ratio relative to the ground-truth one across hMSC (black circles, $n = 30$), MC3T3-E1 (red squares, $n = 11$), and ATDC5 (violet triangles, $n = 7$) sections. Markers represent the median over optical sections at the primary initialisation; bars span ten initialisations of each network on the mouse sections. Values above ×1 indicate overestimation of the shell-to-core ratio. (b) The same models for an exemplar hMSC spheroid, with their nuclei residual correlation as medians over the 30 hMSC sections, each predicted by a model trained on sections acquired on the other five imaging days. Higher residual correlation indicates closer local agreement. A prediction identical to the ground truth scores 1. For nuclei, residual correlation was computed on density fields (Methods). The compact network at 19 pixels is not shown, since it failed the admissibility criterion (Supplementary Table 17). Scale bars, 50 μm.

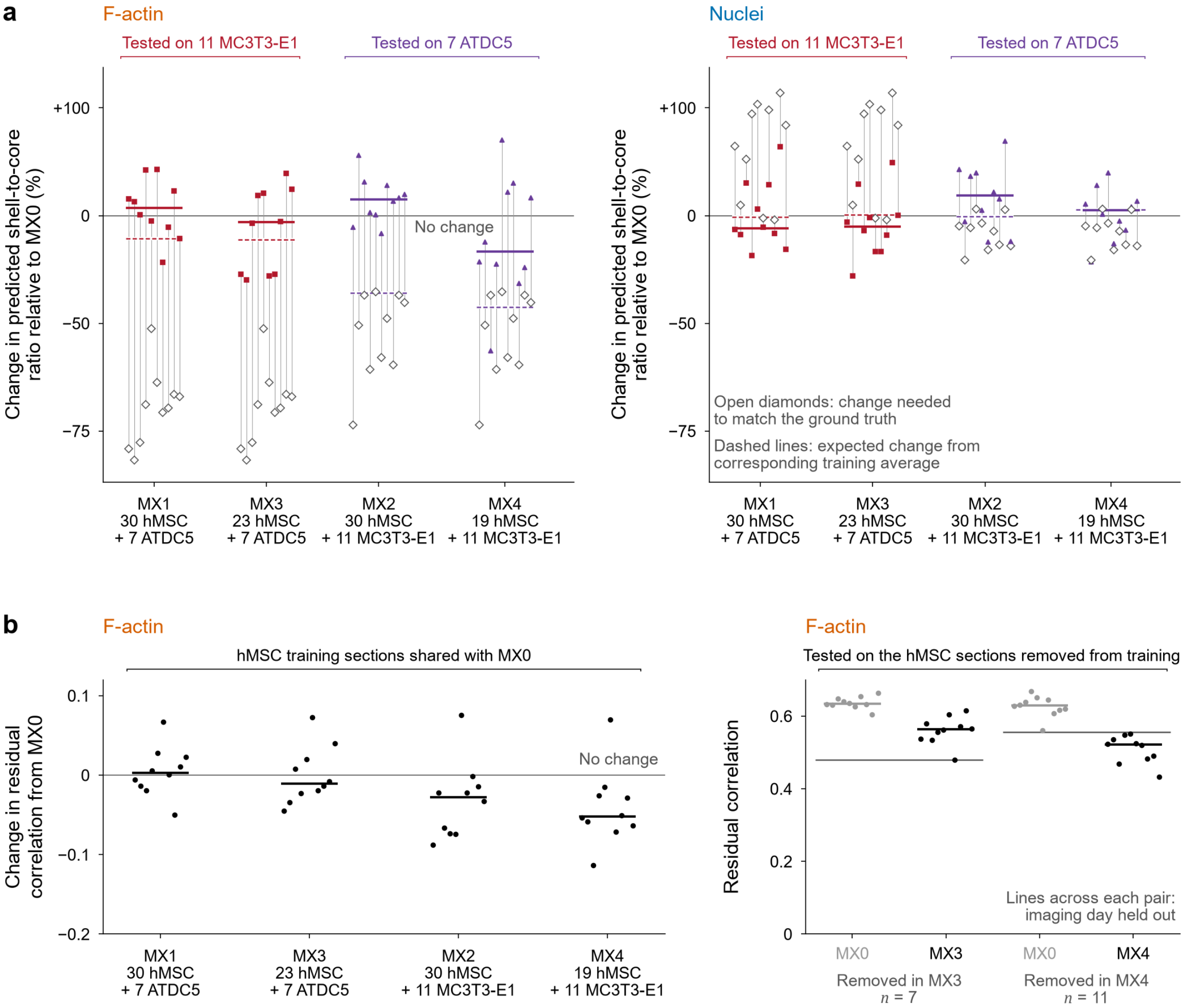

**Supplementary Fig. 10 |** Effect of adding a second cell type to training, compared with MX0 at matched initialisations. The training sets are those of Fig. 7. At each initialisation, each set started from the same weights as MX0. Markers represent the ten initialisations, and solid bars indicate their median. (a) Change in the predicted F-actin and nuclei shell-to-core ratio from the hMSC-only model MX0 at the same initialisation, as the median over the test optical sections, for MX1 and MX3 tested on MC3T3-E1 (red squares, $n = 11$) and MX2 and MX4 tested on ATDC5 (violet triangles, $n = 7$). A point above the zero line (No change) marks a rise from MX0. Dashed lines indicate the change expected from the corresponding training average. Open diamonds, each joined by a line to its marker, indicate the change needed to match the ground-truth ratio at that initialisation. (b) F-actin residual correlation on hMSC sections. The first plot compares each mixed-training model with MX0 on the hMSC sections used to train both models. Negative values indicate lower residual correlation than in MX0. The second plot shows residual correlation on the sections omitted from MX3 ($n = 7$) or MX4 ($n = 11$). Grey markers show the results for MX0, which included these sections in training. Lines across each pair mark the median residual correlation of the same sections when all sections from the corresponding imaging day were held out. Higher residual correlation indicates closer local agreement. All predictions use the full brightfield image.

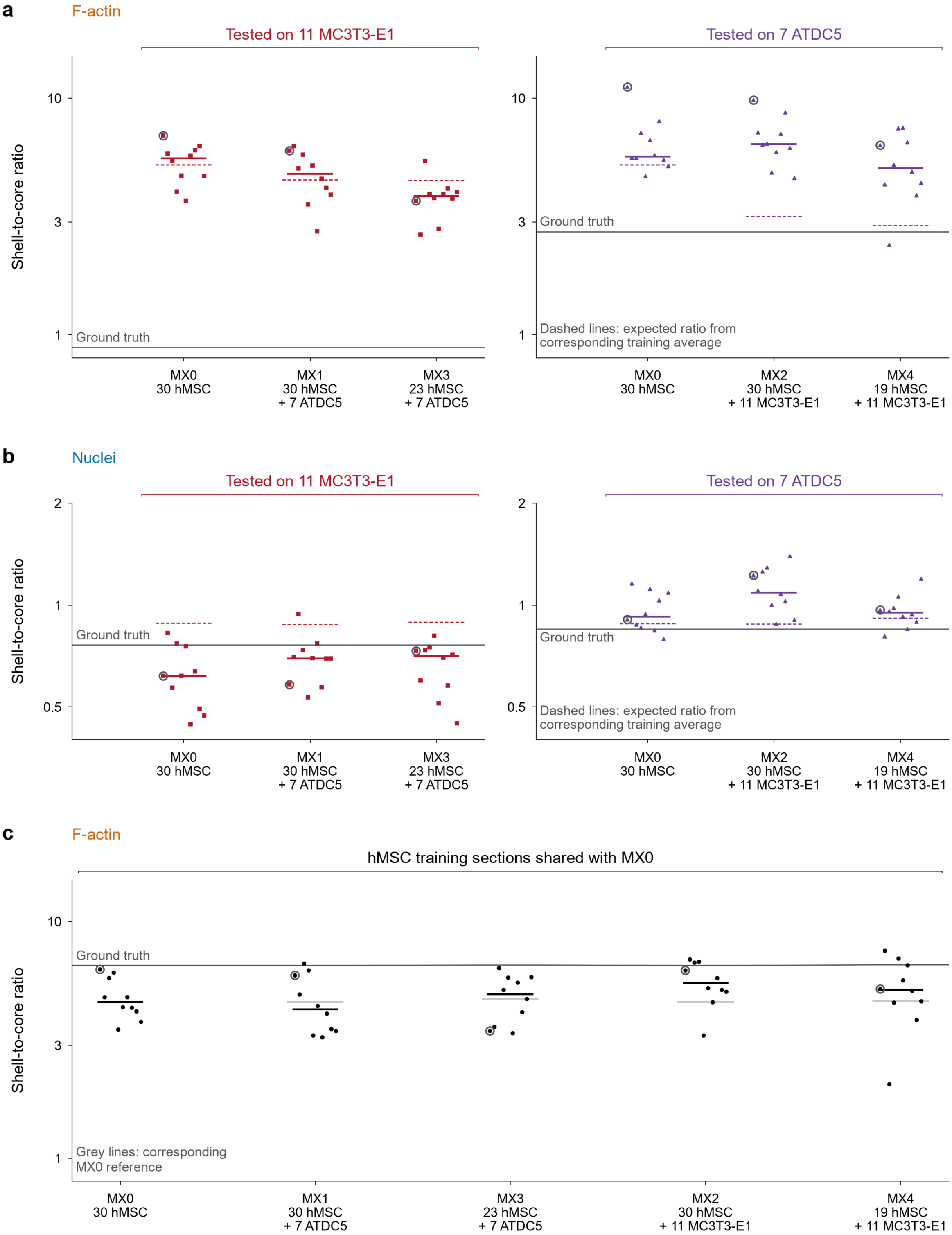

**Supplementary Fig. 11 |** Predicted shell-to-core ratio for the mixed training sets across ten initialisations. (a) F-actin. The plots show the hMSC-only reference MX0 beside the models tested on MC3T3-E1 ($n = 11$; MX1 added the 7 ATDC5 optical sections to the 30 hMSC sections, and MX3 added them in place of 7 hMSC sections) and on ATDC5 ($n = 7$; MX2 added the 11 MC3T3-E1 sections to the 30 hMSC sections, and MX4 added them in place of 11 hMSC sections). (b) Nuclei, for the same models. (c) F-actin on the hMSC training sections shared with MX0. MX0, MX1, and MX2 included all 30 sections, whereas MX3 and MX4 retained 23 and 19 sections, respectively. Light grey lines

indicate MX0 on the sections of each column (corresponding MX0 reference). Markers represent the ten initialisations of a model, each as the median predicted ratio over the sections of its column (ring: primary initialisation), and solid bars indicate the median of the ten initialisations. In (a) and (b), dashed lines indicate the ratio expected from the corresponding training average, the average radial profile of the set’s training images applied to the outline of each test section. Dark grey lines (Ground truth) indicate the median ground-truth ratio of the same sections. A marker above such a line marks a prediction more rim-heavy than the ground truth. The ratio axes are logarithmic.

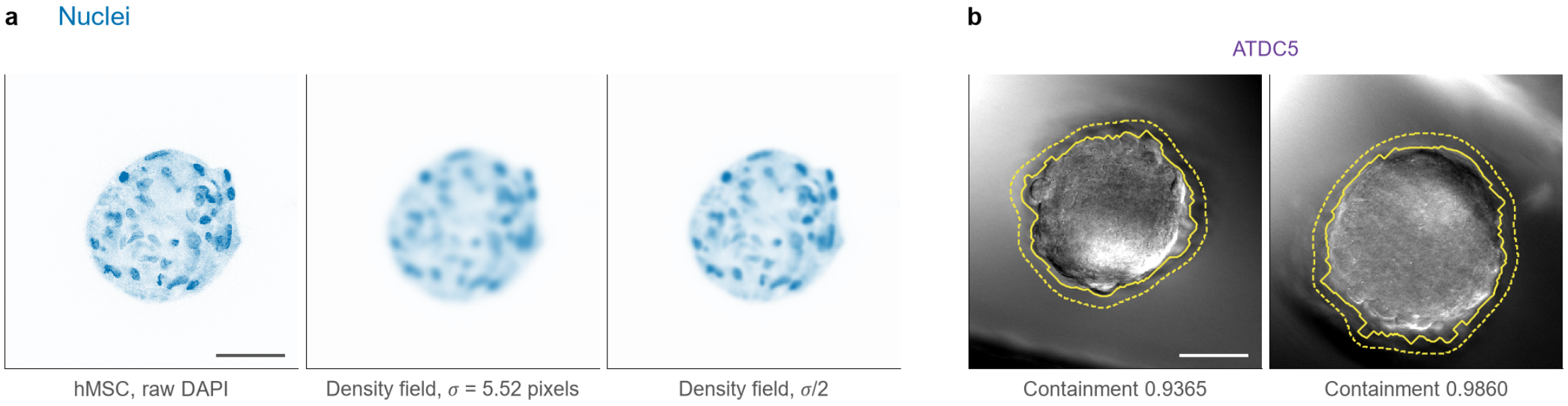

**Supplementary Fig. 12 |** Nuclei density fields and the two optical sections with the lowest containment. (a) Raw DAPI image of an exemplar hMSC spheroid, its density field at $\sigma = 5.52$ pixels, on which residual correlation is computed for nuclei, and its density field at $\sigma/2$, from which the stained region for the footprint correlation is taken (Methods). The three images share one intensity scale and show the whole frame. (b) Brightfield images of the two ATDC5 sections with the lowest containment, with the spheroid mask $M$ (solid line) and the evaluation region $V$ (dashed line). Containment, the fraction of F-actin-positive pixels lying within $V$, is given below each image. Scale bars, 50 μm.

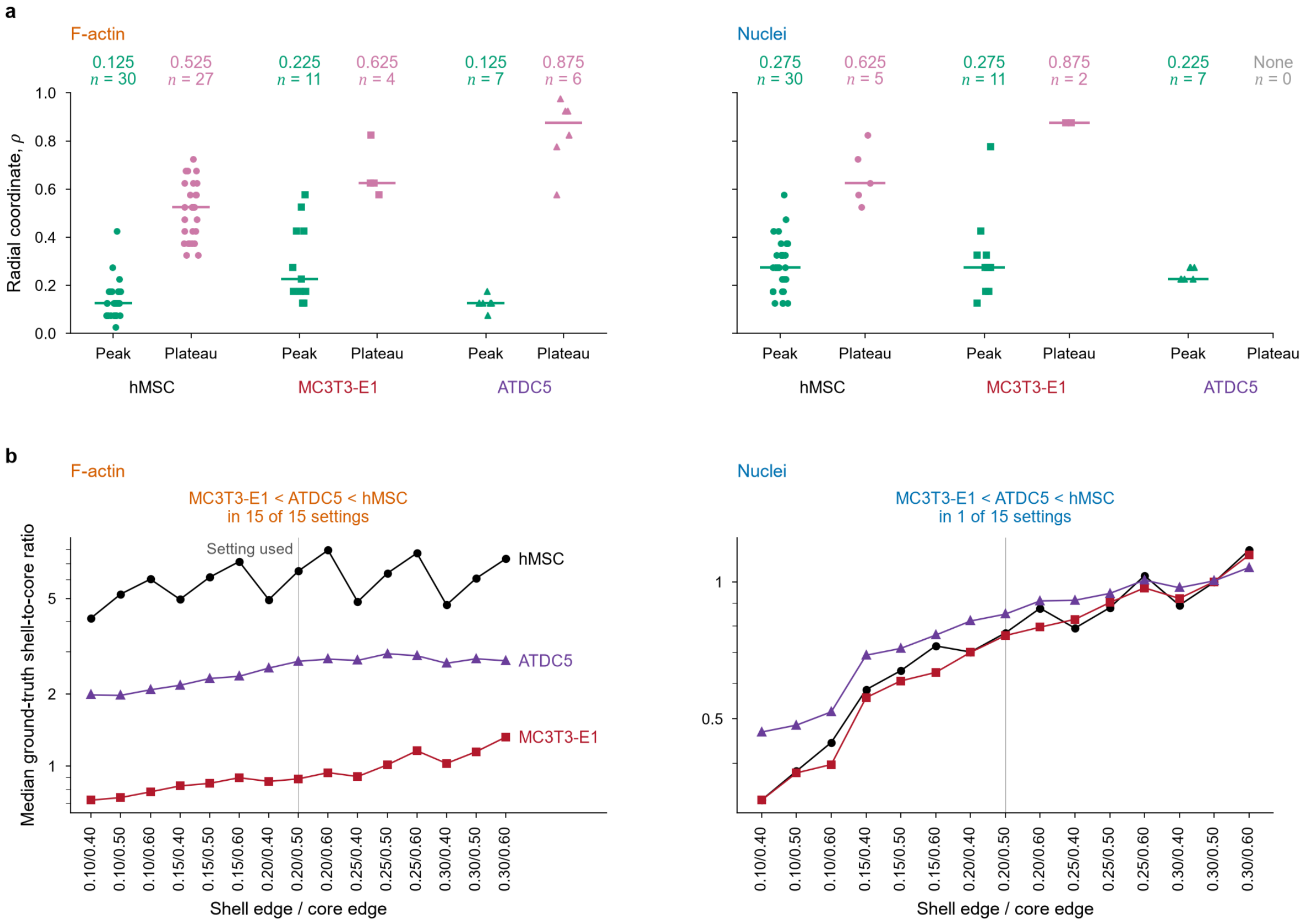

**Supplementary Fig. 13 |** Radial-profile landmarks and sensitivity of the shell-to-core ratio to the band edges. (a) Radial coordinate $\rho$ of the peak (green) and of the plateau (pink) of each section's ground-truth radial profile for F-actin and for nuclei in hMSC ($n = 30$), MC3T3-E1 ($n = 11$), and ATDC5 ($n = 7$) sections. Markers represent optical sections and bars indicate medians. The median and the number of sections on which it rests are printed above each group. A higher marker lies further from the outline. (b) Median ground-truth shell-to-core ratio of each cell type for F-actin and for nuclei across the 15 band settings, with the outer-shell edge from 0.10 to 0.30 and the core edge from 0.40 to 0.60 (given on the axis as shell edge/core edge). A higher point marks a cell type with more intensity in the outer shell relative to the core. The vertical line (Setting used) marks the bands used, and each plot title gives the number of settings in which the three medians kept the order MC3T3-E1 below ATDC5 below hMSC. Colours in (b) indicate cell type (black: hMSC; red: MC3T3-E1; violet: ATDC5).

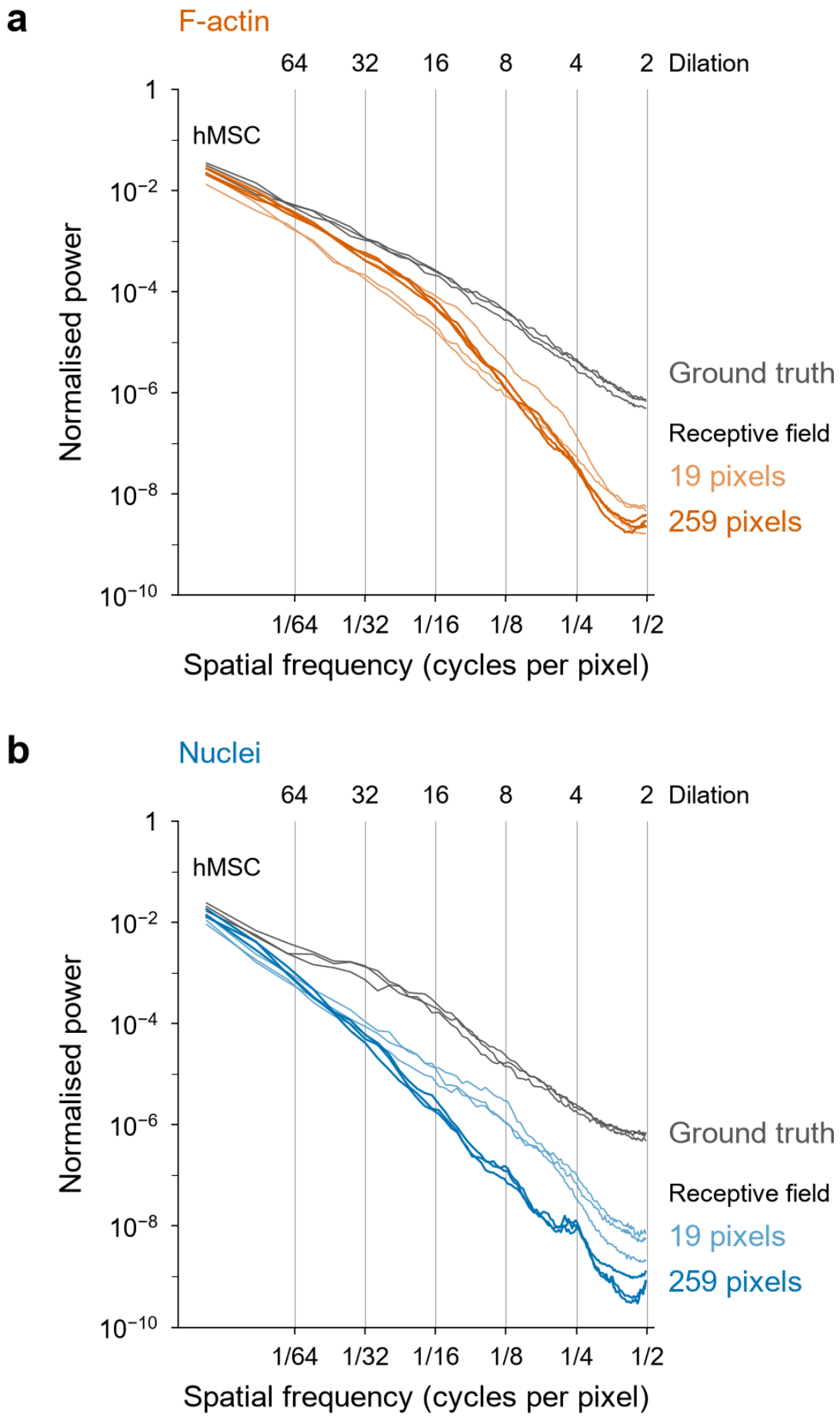

**Supplementary Fig. 14 |** Radial power spectra of compact-network predictions and ground-truth images for (a) F-actin and (b) nuclei. Lines represent three hMSC optical sections, each predicted by the compact networks with receptive fields of 19 pixels (light) and 259 pixels (dark), with the ground-truth images in grey. The networks were trained on all 30 hMSC sections at the primary initialisation, so these three sections were not held out. Power is normalised to its value at zero frequency and plotted against spatial frequency in cycles per pixel; zero frequency and frequencies above 1/2 cycle per pixel are not drawn. Vertical lines mark the frequency at which a lattice pattern from each dilation (2 to 64 pixels) would peak.

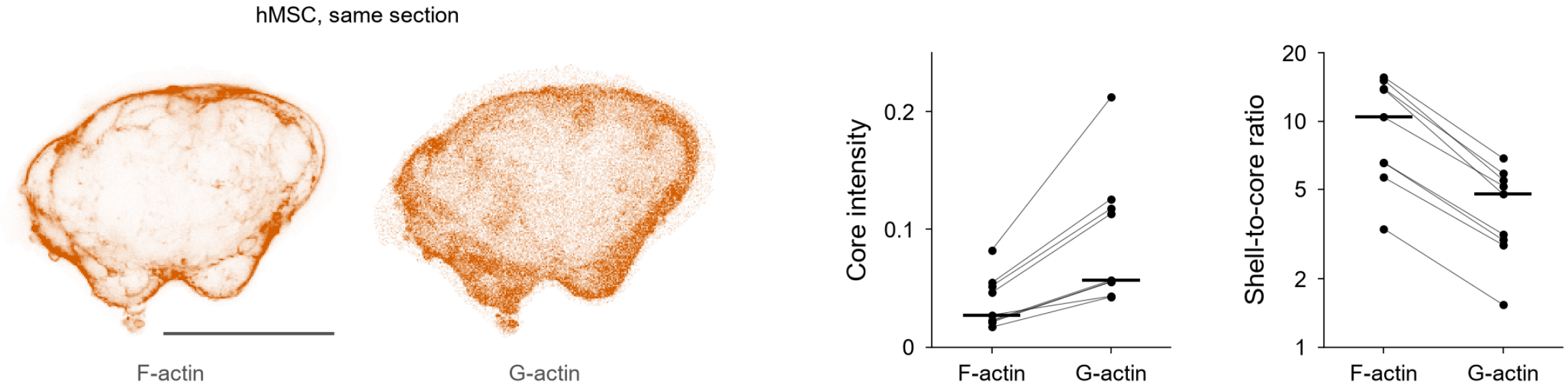

**Supplementary Fig. 15 |** F-actin and G-actin in the same hMSC optical sections. The images show both stains in the same optical section of an hMSC spheroid. The two channels were normalised separately and displayed on the same white-to-orange scale. Plots show the normalised core intensity and the shell-to-core ratio of the two stains for each of the nine doubly stained hMSC optical sections (thin lines), with medians (bars). The ratio axis is logarithmic. A line that rises from F-actin to G-actin marks a section whose G-actin value is higher than its F-actin value. Scale bar, 50 μm.

# Supplementary Tables

**Supplementary Table 1 |** Summary of the full-brightfield and outline-only models by target and cohort

| **Target** | **F-actin** | **F-actin** | **F-actin** | **Nuclei** | **Nuclei** | **Nuclei** |
| --- | --- | --- | --- | --- | --- | --- |
| **Cohort** | **hMSC** | **MC3T3-E1** | **ATDC5** | **hMSC** | **MC3T3-E1** | **ATDC5** |
| **Evaluation** | **Held out** | **Transfer** | **Transfer** | **Held out** | **Transfer** | **Transfer** |
| $n$ | 30 | 11 | 7 | 30 | 11 | 7 |
| Gain in residual correlation within the outer shell, median | 0.309 | 0.238 | 0.221 | 0.261 | 0.415 | 0.405 |
| Gain in residual correlation within the outer shell, $n$ positive | 30 | 10 | 7 | 28 | 10 | 6 |
| Gain in residual correlation within the core, median | 0.043 | 0.020 | 0.009 | 0.053 | 0.138 | 0.256 |
| Gain in residual correlation within the core, $n$ positive | 20 | 7 | 5 | 17 | 9 | 5 |
| Ground-truth core SD, median | 0.023 | 0.095 | 0.049 | 0.046 | 0.070 | 0.045 |
| Relative core residual SD (%) | 28.5 | 8.8 | 7.8 | 40.1 | 31.5 | 34.9 |
| Residual correlation, full-brightfield model, median | 0.48 | 0.35 | 0.29 | 0.33 | 0.44 | 0.44 |
| Residual correlation, outline-only model, median | 0.16 | 0.13 | 0.11 | 0.13 | 0.12 | 0.12 |
| Residual correlation, $n$ full-brightfield model better | 30 | 10 | 7 | 30 | 10 | 7 |
| Pearson correlation, full-brightfield model, median | 0.72 | 0.53 | 0.55 | 0.62 | 0.59 | 0.67 |
| Pearson correlation, outline-only model, median | 0.59 | 0.47 | 0.48 | 0.56 | 0.45 | 0.62 |
| Pearson correlation, $n$ full-brightfield model better | 29 | 6 | 5 | 26 | 11 | 6 |
| SSIM, full-brightfield model, median | 0.56 | 0.37 | 0.48 | 0.49 | 0.42 | 0.45 |
| SSIM, outline-only model, median | 0.53 | 0.44 | 0.47 | 0.48 | 0.39 | 0.42 |
| SSIM, $n$ full-brightfield model better | 26 | 8 | 4 | 25 | 8 | 7 |
| NRMSE, full-brightfield model, median | 0.14 | 0.21 | 0.13 | 0.13 | 0.16 | 0.14 |
| NRMSE, outline-only model, median | 0.17 | 0.20 | 0.11 | 0.15 | 0.17 | 0.14 |
| NRMSE, $n$ full-brightfield model better (lower) | 29 | 4 | 2 | 22 | 7 | 5 |
| Shell-to-core ratio, correlation with the ground truth, full-brightfield model | 0.625 | | | 0.866 | | |
| Shell-to-core ratio, correlation with the ground truth, outline-only model | 0.583 | | | 0.646 | | |
| Shell-to-core ratio, $n$ full-brightfield model nearer the ground truth | 14 | | | 22 | | |

The hMSC columns give results for the 30 hMSC optical sections, each predicted by a model trained on sections from the other five imaging days (held out). The MC3T3-E1 and ATDC5 columns give the 11 and 7 sections of these cell types, predicted by the model trained on all 30 hMSC sections (transfer). All values are at the primary initialisation, and $n$ is the number of sections. The gain in residual correlation is the per-section difference, full-brightfield model (Step 5) minus outline-only model (Step 1). The ground-truth core SD is the standard deviation, in normalised intensity, of the ground truth’s residual within the core. Relative core residual SD is the standard deviation of the predicted residual in the core expressed as a percentage of the corresponding ground-truth value. For nuclei, residual correlation and the core SD were computed on the density field. In the counts of sections in which the full-brightfield model scored better, a tie counts as not better. One tie occurred, in the SSIM of one hMSC F-actin optical section. The Spearman correlation of the shell-to-core ratio with the ground truth is given for the hMSC sections only. The last row gives the number of hMSC sections in which the full-brightfield model’s ratio was nearer the ground-truth ratio on a logarithmic scale. The measures, the regions over which they were computed, and their summaries are defined in the Methods.

**Supplementary Table 2 |** Change in each measure over Steps 3 to 4 and Steps 4 to 5 in the 30 hMSC optical sections

| Target | Transition | Sections | Measure | Conventional-score region | $n$ | $n$ improved | Median | Minimum | Maximum | Lower is better |
| --- | --- | --- | --- | --- | --- | --- | --- | --- | --- | --- |
| F-actin | Steps 3 to 4 | all 30 | residual correlation | $M$ | 30 | 30 | 0.35916 | 0.11776 | 0.77893 | no |
| F-actin | Steps 3 to 4 | all except those from H2 | residual correlation | $M$ | 24 | 24 | 0.37546 | 0.11776 | 0.77893 | no |
| F-actin | Steps 3 to 4 | all 30 | Pearson correlation | $M$ | 30 | 30 | 0.23154 | 0.03919 | 0.74297 | no |
| F-actin | Steps 3 to 4 | all except those from H2 | Pearson correlation | $M$ | 24 | 24 | 0.21310 | 0.03919 | 0.74297 | no |
| F-actin | Steps 3 to 4 | all 30 | SSIM | $M$ | 30 | 27 | 0.12790 | -0.06690 | 0.26160 | no |
| F-actin | Steps 3 to 4 | all except those from H2 | SSIM | $M$ | 24 | 21 | 0.12095 | -0.06690 | 0.26160 | no |
| F-actin | Steps 3 to 4 | all 30 | MAE | $M$ | 30 | 26 | 0.03070 | -0.01510 | 0.07980 | yes |
| F-actin | Steps 3 to 4 | all except those from H2 | MAE | $M$ | 24 | 21 | 0.02745 | -0.01510 | 0.07980 | yes |
| F-actin | Steps 3 to 4 | all 30 | NRMSE | $M$ | 30 | 30 | 0.03580 | 0.00190 | 0.10420 | yes |
| F-actin | Steps 3 to 4 | all except those from H2 | NRMSE | $M$ | 24 | 24 | 0.03090 | 0.00190 | 0.10420 | yes |
| F-actin | Steps 4 to 5 | all 30 | residual correlation | $M$ | 30 | 23 | 0.05983 | -0.15976 | 0.49004 | no |
| F-actin | Steps 4 to 5 | all except those from H2 | residual correlation | $M$ | 24 | 18 | 0.06674 | -0.15976 | 0.49004 | no |
| F-actin | Steps 4 to 5 | all 30 | Pearson correlation | $M$ | 30 | 23 | 0.04574 | -0.13261 | 0.40794 | no |
| F-actin | Steps 4 to 5 | all except those from H2 | Pearson correlation | $M$ | 24 | 18 | 0.04574 | -0.13261 | 0.40794 | no |
| F-actin | Steps 4 to 5 | all 30 | SSIM | $M$ | 30 | 22 | 0.02610 | -0.11520 | 0.14240 | no |
| F-actin | Steps 4 to 5 | all except those from H2 | SSIM | $M$ | 24 | 16 | 0.02370 | -0.11520 | 0.14240 | no |
| F-actin | Steps 4 to 5 | all 30 | MAE | $M$ | 30 | 25 | 0.00600 | -0.03420 | 0.03160 | yes |
| F-actin | Steps 4 to 5 | all except those from H2 | MAE | $M$ | 24 | 19 | 0.00570 | -0.03420 | 0.02060 | yes |
| F-actin | Steps 4 to 5 | all 30 | NRMSE | $M$ | 30 | 23 | 0.00830 | -0.02280 | 0.05580 | yes |
| F-actin | Steps 4 to 5 | all except those from H2 | NRMSE | $M$ | 24 | 18 | 0.01040 | -0.02280 | 0.05580 | yes |
| Nuclei | Steps 3 to 4 | all 30 | residual correlation | $V$ | 30 | 23 | 0.15765 | -0.13884 | 0.69274 | no |
| Nuclei | Steps 3 to 4 | all except those from H2 | residual correlation | $V$ | 24 | 17 | 0.18000 | -0.13884 | 0.69274 | no |
| Nuclei | Steps 3 to 4 | all 30 | Pearson correlation | $V$ | 30 | 19 | 0.01204 | -0.31359 | 0.58088 | no |
| Nuclei | Steps 3 to 4 | all except those from H2 | Pearson correlation | $V$ | 24 | 14 | 0.00497 | -0.31359 | 0.58088 | no |
| Nuclei | Steps 3 to 4 | all 30 | SSIM | $V$ | 30 | 8 | -0.02478 | -0.14194 | 0.15632 | no |
| Nuclei | Steps 3 to 4 | all except those from H2 | SSIM | $V$ | 24 | 7 | -0.02021 | -0.14194 | 0.15632 | no |
| Nuclei | Steps 3 to 4 | all 30 | MAE | $V$ | 30 | 13 | -0.00298 | -0.02672 | 0.03055 | yes |
| Nuclei | Steps 3 to 4 | all except those from H2 | MAE | $V$ | 24 | 12 | -0.00088 | -0.02672 | 0.03055 | yes |
| Nuclei | Steps 3 to 4 | all 30 | NRMSE | $V$ | 30 | 18 | 0.00213 | -0.02466 | 0.04268 | yes |
| Nuclei | Steps 3 to 4 | all except those from H2 | NRMSE | $V$ | 24 | 15 | 0.00357 | -0.02466 | 0.04268 | yes |
| Nuclei | Steps 4 to 5 | all 30 | residual correlation | $V$ | 30 | 27 | 0.19632 | -0.12823 | 0.47799 | no |
| Nuclei | Steps 4 to 5 | all except those from H2 | residual correlation | $V$ | 24 | 23 | 0.21473 | -0.12823 | 0.47799 | no |
| Nuclei | Steps 4 to 5 | all 30 | Pearson correlation | $V$ | 30 | 28 | 0.13910 | -0.04916 | 0.73412 | no |
| Nuclei | Steps 4 to 5 | all except those from H2 | Pearson correlation | $V$ | 24 | 22 | 0.10347 | -0.04916 | 0.60199 | no |
| Nuclei | Steps 4 to 5 | all 30 | SSIM | $V$ | 30 | 27 | 0.07411 | -0.02122 | 0.26930 | no |
| Nuclei | Steps 4 to 5 | all except those from H2 | SSIM | $V$ | 24 | 22 | 0.06779 | -0.01328 | 0.18202 | no |
| Nuclei | Steps 4 to 5 | all 30 | MAE | $V$ | 30 | 28 | 0.01776 | -0.01262 | 0.08005 | yes |
| Nuclei | Steps 4 to 5 | all except those from H2 | MAE | $V$ | 24 | 23 | 0.01602 | -0.00725 | 0.06672 | yes |
| Nuclei | Steps 4 to 5 | all 30 | NRMSE | $V$ | 30 | 28 | 0.02252 | -0.00562 | 0.07962 | yes |
| Nuclei | Steps 4 to 5 | all except those from H2 | NRMSE | $V$ | 24 | 23 | 0.02100 | -0.00316 | 0.07962 | yes |

Rows list, for each target, transition, set of optical sections (all 30 or the 24 remaining after exclusion of imaging day H2, held out for development), and measure, the region over which the conventional scores were computed, the number of sections, the number in which the measure improved, and the median, minimum, and maximum of the per-section change. Every change is signed so that a positive value is an improvement; for MAE and NRMSE, for which lower is better, the sign is reversed. The conventional scores were computed within the spheroid mask $M$ for F-actin and within the evaluation region $V$ for nuclei, and residual correlation within $M$ for both targets.

**Supplementary Table 3 |** Variation with the initialisation of each result that rests on a single trained model

| Result | Quantity | Seed 0 | Seed 1 | Seed 2 | Seed 3 | Seed 4 | Seed 5 | Seed 6 | Seed 7 | Seed 8 | Seed 9 | Positive | Negative |
|---|---|---|---|---|---|---|---|---|---|---|---|---|---|
| Gain in residual correlation over the outline-only model, transfer | MC3T3-E1, F-actin: median gain | 0.1916 | 0.1945 | 0.1531 | 0.2070 | 0.1980 | 0.1348 | 0.1809 | 0.1113 | 0.1702 | 0.1345 | 10 | 0 |
| Gain in residual correlation over the outline-only model, transfer | ATDC5, F-actin: median gain | 0.1970 | 0.2403 | 0.2612 | 0.1706 | 0.2672 | 0.1871 | 0.3055 | 0.2547 | 0.2952 | 0.1755 | 10 | 0 |
| Gain in residual correlation over the outline-only model, transfer | MC3T3-E1, nuclei: median gain | 0.2972 | 0.3166 | 0.2744 | 0.3507 | 0.3400 | 0.3494 | 0.2502 | 0.2656 | 0.3944 | 0.2847 | 10 | 0 |
| Gain in residual correlation over the outline-only model, transfer | ATDC5, nuclei: median gain | 0.2788 | 0.2563 | 0.2550 | 0.2589 | 0.2493 | 0.2960 | 0.2855 | 0.2469 | 0.2763 | 0.2697 | 10 | 0 |
| Gain in residual correlation over the outline-only model, transfer | Evaluations with a gain, of 36 | 34 | 30 | 34 | 31 | 32 | 34 | 33 | 33 | 33 | 31 | | |
| Radial placement, transfer | MC3T3-E1, F-actin: median log-ratio of the predicted to the ground-truth shell-to-core ratio | 1.5005 | 1.5740 | 1.4603 | 1.2154 | 0.7274 | 1.0729 | 1.2660 | 1.2381 | 1.1487 | 1.1665 | 10 | 0 |
| Radial placement, transfer | ATDC5, F-actin: median log-ratio of the predicted to the ground-truth shell-to-core ratio | 1.3467 | 0.7039 | 0.5130 | 0.9887 | 0.4909 | 0.9115 | 0.6614 | 0.9624 | 0.5133 | 0.5583 | 10 | 0 |
| Radial placement, transfer | MC3T3-E1, nuclei: median log-ratio of the predicted to the ground-truth shell-to-core ratio | -0.4476 | -0.0671 | -0.3634 | -0.6545 | -0.7172 | 0.0178 | -0.6807 | 0.0283 | -0.7899 | -0.5817 | 2 | 8 |
| Radial placement, transfer | ATDC5, nuclei: median log-ratio of the predicted to the ground-truth shell-to-core ratio | 0.0679 | 0.2847 | 0.0774 | -0.0425 | 0.0500 | 0.2211 | 0.0997 | 0.1860 | -0.0387 | 0.1961 | 8 | 2 |
| Radial placement, transfer | F-actin: sections with the predicted shell-to-core ratio above the ground truth, of 18 | 18 | 18 | 17 | 18 | 16 | 18 | 18 | 18 | 18 | 17 | | |
| Radial placement, transfer | Nuclei: sections with the predicted shell-to-core ratio above the ground truth, of 18 | 7 | 11 | 9 | 5 | 8 | 12 | 9 | 12 | 3 | 8 | | |
| Radial placement, transfer | MC3T3-E1, F-actin: sections with the predicted shell-to-core ratio within the range of the ground truth, of 11 | 3 | 3 | 5 | 5 | 5 | 6 | 4 | 3 | 5 | 4 | | |
| Radial placement, transfer | ATDC5, F-actin: sections with the predicted shell-to-core ratio within the range of the ground truth, of 7 | 0 | 0 | 1 | 0 | 0 | 0 | 0 | 0 | 0 | 1 | | |
| Radial placement, transfer | MC3T3-E1, nuclei: sections with the predicted shell-to-core ratio within the range of the ground truth, of 11 | 8 | 8 | 8 | 8 | 8 | 7 | 6 | 6 | 8 | 8 | | |
| Radial placement, transfer | ATDC5, nuclei: sections with the predicted shell-to-core ratio within the range of the ground truth, of 7 | 6 | 1 | 5 | 5 | 5 | 2 | 4 | 3 | 5 | 2 | | |
| Residual correlation in the core at Step 5 | MC3T3-E1: nuclei median minus F-actin median | -0.0130 | 0.0251 | -0.1667 | 0.1703 | 0.0084 | 0.1449 | 0.1265 | 0.0578 | -0.0164 | 0.0500 | 7 | 3 |
| Residual correlation in the core at Step 5 | ATDC5: nuclei median minus F-actin median | 0.1929 | 0.2326 | 0.2004 | 0.2434 | 0.2599 | 0.1118 | 0.1549 | 0.2902 | 0.1875 | 0.2360 | 10 | 0 |
| Spearman correlation of the predicted shell-to-core ratio | MC3T3-E1, F-actin: smaller of the coefficients with the ground truth and with the outline-only model | 0.7727 | 0.6636 | 0.6182 | 0.1818 | 0.5545 | 0.6091 | 0.7182 | 0.7909 | 0.7364 | 0.7091 | 10 | 0 |
| Spearman correlation of the predicted shell-to-core ratio | ATDC5, F-actin: smaller of the coefficients with the ground truth and with the outline-only model | -0.7143 | -0.6071 | -0.7500 | -0.5357 | -0.3214 | -0.7143 | -0.7857 | -0.5714 | -0.7143 | -0.8214 | 0 | 10 |
| Spearman correlation of the predicted shell-to-core ratio | MC3T3-E1, nuclei: smaller of the coefficients with the ground truth and with the outline-only model | 0.8091 | 0.7364 | 0.7818 | 0.7909 | 0.7909 | 0.8091 | 0.7636 | 0.1636 | 0.6636 | 0.7909 | 10 | 0 |

| Result | Quantity | Seed 0 | Seed 1 | Seed 2 | Seed 3 | Seed 4 | Seed 5 | Seed 6 | Seed 7 | Seed 8 | Seed 9 | Positive | Negative |
|---|---|---|---|---|---|---|---|---|---|---|---|---|---|
| Spearman correlation of the predicted shell-to-core ratio | ATDC5, nuclei: smaller of the coefficients with the ground truth and with the outline-only model | 0.1071 | 0.6429 | 0.3571 | -0.0714 | 0.2143 | 0.2500 | 0.1429 | 0.5357 | 0.4643 | 0.2857 | 9 | 1 |
| Change in the predicted shell-to-core ratio from MX0, F-actin | MX1 on MC3T3-E1: median log-ratio to MX0 | 0.1085 | 0.0897 | 0.0066 | 0.2943 | -0.0340 | 0.2960 | -0.3002 | -0.0756 | 0.1604 | -0.1484 | 6 | 4 |
| Change in the predicted shell-to-core ratio from MX0, F-actin | MX2 on ATDC5: median log-ratio to MX0 | -0.0761 | 0.3879 | 0.2164 | 0.0192 | 0.0054 | -0.1149 | 0.1945 | 0.0923 | 0.1150 | 0.1355 | 8 | 2 |
| Change in the predicted shell-to-core ratio from MX0, F-actin | MX3 on MC3T3-E1: median log-ratio to MX0 | -0.3754 | -0.4118 | -0.0473 | 0.1309 | 0.1426 | -0.3885 | -0.3788 | -0.0366 | 0.2702 | 0.1710 | 4 | 6 |
| Change in the predicted shell-to-core ratio from MX0, F-actin | MX4 on ATDC5: median log-ratio to MX0 | -0.2971 | -0.1680 | -0.8677 | -0.3106 | 0.4881 | 0.1510 | 0.2089 | -0.4349 | -0.3337 | 0.1152 | 4 | 6 |
| MX4 error in radial placement, F-actin | MX4 on ATDC5: median log-ratio of the predicted to the ground-truth shell-to-core ratio | 0.7613 | 0.3119 | -0.2107 | 0.5487 | 0.9243 | 1.0026 | 0.9819 | 0.8077 | 0.3139 | 0.4882 | 9 | 1 |
| Residual correlation on hMSC sections removed from training, F-actin | MX3: median change from MX0 | -0.0805 | -0.0936 | -0.1216 | -0.1054 | -0.1092 | 0.0034 | -0.1395 | -0.0328 | -0.0486 | -0.0907 | 1 | 9 |
| Residual correlation on hMSC sections removed from training, F-actin | MX4: median change from MX0 | -0.1112 | -0.1000 | -0.1267 | -0.1095 | -0.1310 | -0.0609 | -0.1805 | -0.1331 | -0.1128 | -0.1706 | 0 | 10 |
| Compact networks, F-actin error in radial placement | MC3T3-E1: median log-ratio to the ground truth, 259 px minus 19 px | 0.4022 | 0.3621 | 0.3110 | 0.1958 | 0.3425 | 0.5996 | 0.2840 | -0.1043 | 0.4333 | 0.3236 | 9 | 1 |
| Compact networks, F-actin error in radial placement | MC3T3-E1: smallest step in the median log-ratio to the ground truth between consecutive receptive fields | -0.1630 | 0.0070 | -0.1299 | -0.1864 | -0.1649 | -0.1690 | -0.0967 | -0.1745 | -0.4874 | 0.0815 | 2 | 8 |
| Compact networks, F-actin error in radial placement | ATDC5: median log-ratio to the ground truth, 259 px minus 19 px | 1.1724 | 1.0496 | 1.4200 | 1.0707 | 1.0330 | 1.4571 | 1.3132 | 1.3081 | 1.7203 | 1.3690 | 10 | 0 |
| Compact networks, F-actin error in radial placement | ATDC5: smallest step in the median log-ratio to the ground truth between consecutive receptive fields | 0.2278 | 0.1596 | 0.2877 | 0.0731 | -0.1817 | 0.0601 | 0.1153 | 0.2783 | 0.4658 | 0.2623 | 9 | 1 |
| Compact networks, outline-only against full-brightfield, F-actin | MC3T3-E1, 19 px: median log-ratio of the outline-only to the full-brightfield shell-to-core ratio | 0.2245 | 0.5060 | 0.4657 | 0.6142 | 0.8596 | 0.3058 | 0.4501 | -0.0156 | 0.7561 | 0.5447 | 9 | 1 |
| Compact networks, outline-only against full-brightfield, F-actin | MC3T3-E1, 37 px: median log-ratio of the outline-only to the full-brightfield shell-to-core ratio | 0.3194 | 0.4836 | 0.4123 | 0.0496 | 0.4375 | 0.3094 | -0.0401 | 0.3567 | 0.7142 | 0.1543 | 9 | 1 |
| Compact networks, outline-only against full-brightfield, F-actin | MC3T3-E1, 79 px: median log-ratio of the outline-only to the full-brightfield shell-to-core ratio | 0.1317 | 0.4586 | 0.3227 | -0.1385 | -0.5510 | -0.0826 | 0.1864 | 0.1933 | 0.0307 | -0.0147 | 6 | 4 |
| Compact networks, outline-only against full-brightfield, F-actin | MC3T3-E1, 259 px: median log-ratio of the outline-only to the full-brightfield shell-to-core ratio | -0.2650 | -0.3706 | 0.0717 | -0.4686 | -0.1142 | -0.2671 | 0.0324 | 0.2369 | 0.0539 | -0.2014 | 4 | 6 |
| Compact networks, outline-only against full-brightfield, F-actin | ATDC5, 19 px: median log-ratio of the outline-only to the full-brightfield shell-to-core ratio | 1.1087 | 1.3491 | 1.7223 | 1.1577 | 1.3061 | 1.2967 | 1.3838 | 1.4937 | 1.2518 | 1.0051 | 10 | 0 |
| Compact networks, outline-only against full-brightfield, F-actin | ATDC5, 37 px: median log-ratio of the outline-only to the full-brightfield shell-to-core ratio | 1.0713 | 0.5886 | 1.0991 | 0.7278 | 0.9388 | 0.8335 | 0.7250 | 1.0699 | 0.8309 | 0.7766 | 10 | 0 |
| Compact networks, outline-only against full-brightfield, F-actin | ATDC5, 79 px: median log-ratio of the outline-only to the full-brightfield shell-to-core ratio | 0.8626 | 0.5864 | 0.9073 | 0.4089 | 0.3912 | 0.4896 | 0.5856 | 0.6417 | 0.3275 | 0.6420 | 10 | 0 |
| Compact networks, outline-only against full-brightfield, F-actin | ATDC5, 259 px: median log-ratio of the outline-only to the full-brightfield shell-to-core ratio | 0.4404 | 0.1899 | 0.4357 | 0.0196 | 0.3610 | 0.3960 | 0.3899 | 0.3876 | -0.0886 | 0.1841 | 9 | 1 |
| Relative core residual SD | MC3T3-E1: nuclei over F-actin | 3.5661 | 2.5861 | 6.2145 | 6.2035 | 4.9260 | 3.5344 | 5.1384 | 3.2788 | 4.8091 | 2.6803 | 10 | 0 |

| Result | Quantity | Seed 0 | Seed 1 | Seed 2 | Seed 3 | Seed 4 | Seed 5 | Seed 6 | Seed 7 | Seed 8 | Seed 9 | Positive | Negative |
|---|---|---|---|---|---|---|---|---|---|---|---|---|---|
| Relative core residual SD | ATDC5: nuclei over F-actin | 4.4875 | 2.5058 | 5.2271 | 4.1995 | 3.3154 | 3.7188 | 5.0601 | 3.9933 | 4.5623 | 2.3950 | 10 | 0 |
| Core gain in residual correlation over the outline-only model | MC3T3-E1: nuclei median gain minus F-actin median gain | 0.1178 | 0.0778 | -0.1373 | 0.1246 | -0.0294 | 0.2270 | 0.0349 | 0.0633 | 0.0600 | 0.3206 | 8 | 2 |
| Core gain in residual correlation over the outline-only model | ATDC5: nuclei median gain minus F-actin median gain | 0.2475 | 0.1952 | 0.2043 | 0.1517 | 0.2753 | 0.1992 | 0.1680 | 0.3314 | 0.0362 | 0.2366 | 10 | 0 |

Unless otherwise stated, the manuscript reports values at the primary initialisation, fixed before training (Methods). Each row reports one quantity, under the result it belongs to, with its value at each of the ten initialisations (seed 0 is the primary initialisation) and the number of initialisations at which the value was positive and negative. Unless its label gives a count, a quantity is a median over the optical sections named, of paired per-section differences or of per-section log-ratios (natural logarithms), or a correlation across those sections. For the rows that hold counts of evaluations or of sections, the last two columns do not apply. In the rows on the range of the ground truth, a section is counted when its predicted shell-to-core ratio lies between the lowest and the highest ground-truth ratio of its cell type. In the rows on the Spearman correlation, the quantity is the smaller of two correlations of the predicted shell-to-core ratio across sections, one with the ground-truth ratio and one with the ratio predicted by the outline-only model. The rows for changes from MX0 give the paired log-ratios underlying the percentage changes in Supplementary Fig. 10a. In the compact-network rows, a positive smallest step means that the error in radial placement rose at every step between consecutive receptive fields, and a positive log-ratio of the outline-only to the full-brightfield network means that the outline-only network predicted the more rim-heavy image. For each stain, the relative core residual SD is the standard deviation of the predicted residual in the core divided by that of the ground truth. The table gives the ratio of these values for nuclei and F-actin, with F-actin as the denominator.

**Supplementary Table 4 |** Transfer results of the model trained on one optical section per hMSC spheroid

| Target | Test cell type | $n$ | hMSC training sections | Error in radial placement | Median residual correlation | Sections with the predicted shell-to-core ratio above the ground truth |
| --- | --- | --- | --- | --- | --- | --- |
| F-actin | MC3T3-E1 | 11 | 30 | 3.41 (2.07 to 4.83) | 0.322 (0.212 to 0.389) | 10 to 11 |
| F-actin | MC3T3-E1 | 11 | 27 | 3.65 (2.73 to 4.38) | 0.329 (0.248 to 0.408) | 10 to 11 |
| F-actin | ATDC5 | 7 | 30 | 1.98 (1.63 to 3.84) | 0.342 (0.258 to 0.381) | 6 to 7 |
| F-actin | ATDC5 | 7 | 27 | 2.15 (1.47 to 3.68) | 0.360 (0.275 to 0.390) | 6 to 7 |
| Nuclei | MC3T3-E1 | 11 | 30 | 0.60 (0.45 to 1.03) | 0.410 (0.321 to 0.460) | 1 to 6 |
| Nuclei | MC3T3-E1 | 11 | 27 | 0.74 (0.55 to 1.20) | 0.384 (0.323 to 0.460) | 0 to 6 |
| Nuclei | ATDC5 | 7 | 30 | 1.09 (0.96 to 1.33) | 0.400 (0.365 to 0.444) | 2 to 6 |
| Nuclei | ATDC5 | 7 | 27 | 1.19 (0.90 to 1.51) | 0.371 (0.321 to 0.425) | 2 to 6 |

Rows give, for each target and test cell type, the number of test sections ($n$) and the results of the full-brightfield model trained on all 30 hMSC sections or on one section per hMSC spheroid (27 sections; Supplementary Table 19). Both models were trained at the same ten initialisations. At each initialisation, the error in radial placement is the exponentiated median of the per-section log-ratios of the predicted to the ground-truth shell-to-core ratio (Methods). The median residual correlation is taken over the test sections. Each is given as the median across the ten initialisations, with the lowest and the highest value in parentheses. The last column gives the lowest and the highest number of test sections, across the ten initialisations, in which the predicted shell-to-core ratio exceeded the ground-truth ratio.

**Supplementary Table 5 |** Predicted shell-to-core ratio on the test cell types for each hMSC training set

| Training set | Imaging day omitted | hMSC training sections | Test sections | Median predicted shell-to-core ratio | Median ground-truth shell-to-core ratio | Median error in radial placement (predicted over ground truth, per section) |
|---|---|---|---|---|---|---|
| MC3T3-E1, F-actin | | | | | | |
| All six days | None<br>(all six used) | 30 | 11 | 6.95<br>(3.69 to 6.95 over ten initialisations) | 0.88 | 4.48<br>(2.07 to 4.83 over ten initialisations) |
| Five days | H1 | 28 | 11 | 8.20 | 0.88 | 4.94 |
| Five days | H2 | 24 | 11 | 4.59 | 0.88 | 2.98 |
| Five days | H3 | 19 | 11 | 2.86 | 0.88 | 2.91 |
| Five days | H4 | 24 | 11 | 6.57 | 0.88 | 5.25 |
| Five days | H5 | 27 | 11 | 4.67 | 0.88 | 3.37 |
| Five days | H6 | 28 | 11 | 4.45 | 0.88 | 3.40 |
| ATDC5, F-actin | | | | | | |
| All six days | None (all six used) | 30 | 7 | 11.17 (4.67 to 11.17 over ten initialisations) | 2.73 | 3.84 (1.63 to 3.84 over ten initialisations) |
| Five days | H1 | 28 | 7 | 9.06 | 2.73 | 3.04 |
| Five days | H2 | 24 | 7 | 6.72 | 2.73 | 2.29 |
| Five days | H3 | 19 | 7 | 4.17 | 2.73 | 1.55 |
| Five days | H4 | 24 | 7 | 7.46 | 2.73 | 2.92 |
| Five days | H5 | 27 | 7 | 6.13 | 2.73 | 2.07 |
| Five days | H6 | 28 | 7 | 5.64 | 2.73 | 2.27 |
| MC3T3-E1, nuclei | | | | | | |
| All six days | None (all six used) | 30 | 11 | 0.62 (0.44 to 0.83 over ten initialisations) | 0.76 | 0.64 (0.45 to 1.03 over ten initialisations) |
| Five days | H1 | 28 | 11 | 0.76 | 0.76 | 0.80 |
| Five days | H2 | 24 | 11 | 0.57 | 0.76 | 0.54 |
| Five days | H3 | 19 | 11 | 0.50 | 0.76 | 0.54 |
| Five days | H4 | 24 | 11 | 0.78 | 0.76 | 1.02 |
| Five days | H5 | 27 | 11 | 0.75 | 0.76 | 0.58 |
| Five days | H6 | 28 | 11 | 0.65 | 0.76 | 0.76 |
| ATDC5, nuclei | | | | | | |
| All six days | None (all six used) | 30 | 7 | 0.91 (0.79 to 1.16 over ten initialisations) | 0.85 | 1.07 (0.96 to 1.33 over ten initialisations) |
| Five days | H1 | 28 | 7 | 0.98 | 0.85 | 1.09 |
| Five days | H2 | 24 | 7 | 0.81 | 0.85 | 1.00 |
| Five days | H3 | 19 | 7 | 0.74 | 0.85 | 0.83 |
| Five days | H4 | 24 | 7 | 1.19 | 0.85 | 1.25 |
| Five days | H5 | 27 | 7 | 1.34 | 0.85 | 1.47 |
| Five days | H6 | 28 | 7 | 0.89 | 0.85 | 1.06 |

The table has one block for each test cell type and target. The first row of each block gives the results of the model trained on all 30 hMSC sections. The next six rows give the results of the models from cross-validation, each trained on 19 to 28 sections from five imaging days. All seven models in a block predicted the same 11 MC3T3-E1 or 7 ATDC5 sections, so the median ground-truth ratio is the same in every row of the block. The predicted ratio, the ground-truth ratio, and the error in radial placement are presented as medians across the test sections. The error in radial placement (last column) was summarised as the exponentiated median of per-section log-ratios and is therefore not the quotient of the two medians. All values are at the primary initialisation. For the model trained on all 30 sections, the range over its ten initialisations follows in parentheses. Its median predicted ratio at the primary initialisation was the highest of the ten for F-actin in both cell types, but not for nuclei in either cell type. The six models from cross-validation were trained at the primary initialisation only and are reported one by one, without pooling. All models received the full brightfield image (Step 5).

**Supplementary Table 6 |** Size of the error in radial placement observed on transfer

| Target | Cohort | $n$ | Error in radial placement, median log-ratio | Error in radial placement, ratio | Pearson $r$, log ground-truth $SCR$ with log ratio | Within the range of the alteration | Range of achieved multipliers | Bracketing $\alpha$ | Residual correlation | Pearson correlation | SSIM | MAE | NRMSE |
|---|---|---|---|---|---|---|---|---|---|---|---|---|---|
| F-actin | MC3T3-E1 | 11 | 1.5005 | 4.4839 | -0.309 | Yes | 0.327 to 4.908 | 2.0 to 3.0 | 0.9759 | 0.9710 | 0.7812 | 0.0443 | 0.0774 |
| F-actin | ATDC5 | 7 | 1.3467 | 3.8446 | -0.918 | Yes | 0.327 to 4.908 | 2.0 to 3.0 | 0.9802 | 0.9761 | 0.8134 | 0.0396 | 0.0691 |
| Nuclei | MC3T3-E1 | 11 | -0.4476 | 0.6392 | 0.060 | Yes | 0.338 to 4.674 | -1.0 to -0.5 | 0.9898 | 0.9796 | 0.9738 | 0.0185 | 0.0320 |
| Nuclei | ATDC5 | 7 | 0.0679 | 1.0703 | -0.215 | Yes | 0.338 to 4.674 | 0.0 to 0.5 | 0.9994 | 0.9989 | 0.9980 | 0.0024 | 0.0041 |

The observed errors in radial placement were located on the scale of the radial-redistribution alteration of the ground-truth images of the 30 hMSC optical sections. Rows list, for each target and test cell type, the error in radial placement at the primary initialisation, as the median over $n$ sections of the log-ratio (natural logarithm) of the predicted to the ground-truth shell-to-core ratio (SCR) and as the corresponding ratio. The next column gives the Pearson correlation, across sections, between the logarithm of the ground-truth ratio and that log-ratio. The following columns describe whether the observed ratio lies within the range of shell-to-core multipliers that radial redistribution achieved on the 30 hMSC sections, followed by that range, and the two values of $\alpha$ between which the observed ratio falls; the multiplier achieved at each value of $\alpha$ is given in Supplementary Table 7. The last five columns give residual correlation, Pearson correlation, SSIM, MAE, and NRMSE of the altered image against the unaltered image, interpolated to the observed ratio.

**Supplementary Table 7 |** Response of the four measures to all controlled alterations

| Family | Target | Setting | *n* | Achieved shell-to-core multiplier | Note | Residual correlation, median | Residual correlation, IQR | Error in radial placement (log), median | Error in radial placement (log), IQR | Pearson correlation, median | Pearson correlation, IQR | SSIM, median | SSIM, IQR |
|---|---|---|---|---|---|---|---|---|---|---|---|---|---|
| Unaltered image (control) | F-actin | 0.00 | 30 | | | 1.0000 | 1.0000 to 1.0000 | 0.0000 | 0.0000 to 0.0000 | 1.0000 | 1.0000 to 1.0000 | 1.0000 | 1.0000 to 1.0000 |
| Unaltered image (control) | Nuclei | 0.00 | 30 | | | 1.0000 | 1.0000 to 1.0000 | 0.0000 | 0.0000 to 0.0000 | 1.0000 | 1.0000 to 1.0000 | 1.0000 | 1.0000 to 1.0000 |
| Radial redistribution | F-actin | -2.00 | 30 | 0.3271 | | 0.9725 | 0.9633 to 0.9843 | -1.1175 | -1.1455 to -1.0977 | 0.9520 | 0.9402 to 0.9807 | 0.8465 | 0.8389 to 0.8543 |
| Radial redistribution | F-actin | -1.00 | 30 | 0.5757 | | 0.9945 | 0.9921 to 0.9970 | -0.5521 | -0.5657 to -0.5426 | 0.9921 | 0.9878 to 0.9965 | 0.9527 | 0.9494 to 0.9548 |
| Radial redistribution | F-actin | -0.50 | 30 | 0.7600 | | 0.9987 | 0.9982 to 0.9993 | -0.2745 | -0.2812 to -0.2698 | 0.9983 | 0.9973 to 0.9992 | 0.9875 | 0.9867 to 0.9881 |
| Radial redistribution | F-actin | 0.50 | 30 | 1.3119 | | 0.9989 | 0.9986 to 0.9994 | 0.2715 | 0.2669 to 0.2781 | 0.9986 | 0.9980 to 0.9994 | 0.9877 | 0.9871 to 0.9887 |
| Radial redistribution | F-actin | 1.00 | 30 | 1.7166 | | 0.9961 | 0.9950 to 0.9978 | 0.5403 | 0.5308 to 0.5534 | 0.9951 | 0.9932 to 0.9977 | 0.9552 | 0.9529 to 0.9587 |
| Radial redistribution | F-actin | 2.00 | 30 | 2.9158 | | 0.9864 | 0.9824 to 0.9922 | 1.0701 | 1.0508 to 1.0961 | 0.9834 | 0.9774 to 0.9920 | 0.8602 | 0.8533 to 0.8716 |
| Radial redistribution | F-actin | 3.00 | 30 | 4.9081 | | 0.9731 | 0.9654 to 0.9838 | 1.5909 | 1.5612 to 1.6294 | 0.9677 | 0.9552 to 0.9835 | 0.7598 | 0.7491 to 0.7781 |
| Radial redistribution | Nuclei | -2.00 | 30 | 0.3382 | | 0.9385 | 0.9187 to 0.9487 | -1.0843 | -1.1080 to -1.0772 | 0.8729 | 0.8623 to 0.9001 | 0.8847 | 0.8771 to 0.8899 |
| Radial redistribution | Nuclei | -1.00 | 30 | 0.5853 | | 0.9867 | 0.9811 to 0.9891 | -0.5356 | -0.5465 to -0.5303 | 0.9736 | 0.9678 to 0.9780 | 0.9664 | 0.9630 to 0.9681 |
| Radial redistribution | Nuclei | -0.50 | 30 | 0.7661 | | 0.9970 | 0.9956 to 0.9976 | -0.2664 | -0.2714 to -0.2632 | 0.9940 | 0.9924 to 0.9952 | 0.9912 | 0.9902 to 0.9917 |
| Radial redistribution | Nuclei | 0.50 | 30 | 1.3018 | | 0.9975 | 0.9962 to 0.9980 | 0.2637 | 0.2597 to 0.2680 | 0.9952 | 0.9936 to 0.9964 | 0.9912 | 0.9902 to 0.9918 |
| Radial redistribution | Nuclei | 1.00 | 30 | 1.6900 | | 0.9909 | 0.9863 to 0.9930 | 0.5247 | 0.5162 to 0.5329 | 0.9831 | 0.9771 to 0.9871 | 0.9668 | 0.9634 to 0.9690 |
| Radial redistribution | Nuclei | 2.00 | 30 | 2.8262 | | 0.9691 | 0.9548 to 0.9768 | 1.0389 | 1.0201 to 1.0538 | 0.9451 | 0.9252 to 0.9583 | 0.8888 | 0.8833 to 0.8962 |
| Radial redistribution | Nuclei | 3.00 | 30 | 4.6736 | | 0.9424 | 0.9142 to 0.9542 | 1.5419 | 1.5130 to 1.5642 | 0.8969 | 0.8641 to 0.9205 | 0.8016 | 0.7933 to 0.8127 |
| Structure replacement | F-actin | 0.25 | 30 | | | 0.9986 | 0.9981 to 0.9991 | -0.0001 | -0.0002 to 0.0000 | 0.9902 | 0.9899 to 0.9912 | 0.9342 | 0.9209 to 0.9553 |
| Structure replacement | F-actin | 0.50 | 30 | | | 0.9882 | 0.9842 to 0.9921 | -0.0003 | -0.0005 to -0.0000 | 0.9449 | 0.9431 to 0.9463 | 0.8104 | 0.7812 to 0.8601 |
| Structure replacement | F-actin | 0.75 | 30 | | | 0.9142 | 0.8927 to 0.9382 | -0.0004 | -0.0007 to -0.0001 | 0.8174 | 0.8061 to 0.8362 | 0.6349 | 0.5849 to 0.7155 |
| Structure replacement | F-actin | 1.00 | 30 | | | 0.1483 | 0.1201 to 0.1858 | -0.0005 | -0.0009 to -0.0001 | 0.5810 | 0.5012 to 0.6473 | 0.4264 | 0.3327 to 0.5403 |
| Structure replacement | Nuclei | 0.25 | 30 | | | 0.9992 | 0.9988 to 0.9993 | 0.0000 | -0.0001 to 0.0005 | 0.9899 | 0.9898 to 0.9901 | 0.9582 | 0.9516 to 0.9628 |

| **Family** | **Target** | **Setting** | *n* | **Achieved shell-to-core multiplier** | **Note** | **Residual correlation, median** | **Residual correlation, IQR** | **Error in radial placement (log), median** | **Error in radial placement (log), IQR** | **Pearson correlation, median** | **Pearson correlation, IQR** | **SSIM, median** | **SSIM, IQR** |
|---|---|---|---|---|---|---|---|---|---|---|---|---|---|
| Structure replacement | Nuclei | 0.50 | 30 | | | 0.9934 | 0.9897 to 0.9943 | 0.0001 | -0.0002 to 0.0010 | 0.9436 | 0.9430 to 0.9443 | 0.8568 | 0.8374 to 0.8666 |
| Structure replacement | Nuclei | 0.75 | 30 | | | 0.9486 | 0.9240 to 0.9542 | 0.0002 | -0.0003 to 0.0015 | 0.8272 | 0.8173 to 0.8341 | 0.6951 | 0.6602 to 0.7205 |
| Structure replacement | Nuclei | 1.00 | 30 | | | 0.1528 | 0.1313 to 0.1787 | 0.0003 | -0.0004 to 0.0021 | 0.6178 | 0.5805 to 0.6409 | 0.4998 | 0.4500 to 0.5381 |
| Amplitude scaling | F-actin | 0.50 | 30 | | | 1.0000 | 1.0000 to 1.0000 | 0.0000 | 0.0000 to 0.0000 | 1.0000 | 1.0000 to 1.0000 | 0.7251 | 0.7156 to 0.7446 |
| Amplitude scaling | F-actin | 0.80 | 30 | | | 1.0000 | 1.0000 to 1.0000 | 0.0000 | 0.0000 to 0.0000 | 1.0000 | 1.0000 to 1.0000 | 0.9630 | 0.9617 to 0.9657 |
| Amplitude scaling | F-actin | 1.25 | 30 | | | 1.0000 | 1.0000 to 1.0000 | 0.0000 | 0.0000 to 0.0000 | 1.0000 | 1.0000 to 1.0000 | 0.9612 | 0.9600 to 0.9640 |
| Amplitude scaling | F-actin | 2.00 | 30 | | | 1.0000 | 1.0000 to 1.0000 | 0.0000 | 0.0000 to 0.0000 | 1.0000 | 1.0000 to 1.0000 | 0.6866 | 0.6792 to 0.7048 |
| Amplitude scaling | Nuclei | 0.50 | 30 | | | 1.0000 | 1.0000 to 1.0000 | 0.0000 | 0.0000 to 0.0000 | 0.9995 | 0.9992 to 0.9997 | 0.7789 | 0.7656 to 0.7979 |
| Amplitude scaling | Nuclei | 0.80 | 30 | | | 1.0000 | 1.0000 to 1.0000 | 0.0000 | 0.0000 to 0.0000 | 1.0000 | 1.0000 to 1.0000 | 0.9701 | 0.9683 to 0.9728 |
| Amplitude scaling | Nuclei | 1.25 | 30 | | | 1.0000 | 1.0000 to 1.0000 | 0.0000 | 0.0000 to 0.0000 | 1.0000 | 1.0000 to 1.0000 | 0.9691 | 0.9670 to 0.9715 |
| Amplitude scaling | Nuclei | 2.00 | 30 | | | 1.0000 | 1.0000 to 1.0000 | 0.0000 | 0.0000 to 0.0000 | 0.9999 | 0.9998 to 0.9999 | 0.7585 | 0.7392 to 0.7706 |
| Blur | F-actin | 1.00 | 30 | | | 0.9694 | 0.9641 to 0.9738 | -0.0028 | -0.0037 to -0.0018 | 0.9788 | 0.9755 to 0.9821 | 0.8501 | 0.8259 to 0.8844 |
| Blur | F-actin | 2.00 | 30 | | | 0.9210 | 0.9136 to 0.9339 | -0.0113 | -0.0142 to -0.0087 | 0.9473 | 0.9350 to 0.9539 | 0.7226 | 0.6904 to 0.7847 |
| Blur | F-actin | 4.00 | 30 | | | 0.8270 | 0.8065 to 0.8589 | -0.0438 | -0.0526 to -0.0394 | 0.8787 | 0.8604 to 0.8984 | 0.5860 | 0.5256 to 0.6800 |
| Blur | F-actin | 8.00 | 30 | | | 0.6718 | 0.6395 to 0.7150 | -0.1572 | -0.1788 to -0.1449 | 0.7674 | 0.7487 to 0.8035 | 0.4919 | 0.4175 to 0.5872 |
| Blur | Nuclei | 1.00 | 30 | | Residual correlation insensitive to blur | 1.0000 | 1.0000 to 1.0000 | -0.0005 | -0.0016 to 0.0016 | 0.9755 | 0.9682 to 0.9817 | 0.7887 | 0.7437 to 0.8896 |
| Blur | Nuclei | 2.00 | 30 | | Residual correlation insensitive to blur | 0.9994 | 0.9993 to 0.9994 | -0.0025 | -0.0050 to 0.0071 | 0.9531 | 0.9469 to 0.9588 | 0.6926 | 0.6336 to 0.8200 |
| Blur | Nuclei | 4.00 | 30 | | Residual correlation insensitive to blur | 0.9923 | 0.9918 to 0.9930 | -0.0015 | -0.0184 to 0.0219 | 0.9067 | 0.8961 to 0.9167 | 0.6078 | 0.5512 to 0.7087 |
| Blur | Nuclei | 8.00 | 30 | | Residual correlation insensitive to blur | 0.9392 | 0.9347 to 0.9467 | -0.0002 | -0.0699 to 0.0572 | 0.8212 | 0.7944 to 0.8303 | 0.5313 | 0.4522 to 0.5712 |
| Additive noise | F-actin | 0.10 | 30 | | Shell-to-core ratio lowered by additive noise | 0.9933 | 0.9926 to 0.9938 | -0.0178 | -0.0873 to -0.0001 | 0.9954 | 0.9953 to 0.9955 | 0.8773 | 0.8555 to 0.8866 |
| Additive noise | F-actin | 0.25 | 30 | | Shell-to-core ratio lowered by additive noise | 0.9642 | 0.9610 to 0.9663 | -0.1518 | -0.3931 to -0.0292 | 0.9749 | 0.9739 to 0.9761 | 0.6177 | 0.5779 to 0.6390 |
| Additive noise | F-actin | 0.50 | 30 | | Shell-to-core ratio lowered by additive noise | 0.8868 | 0.8797 to 0.8919 | -0.4163 | -0.8019 to -0.1667 | 0.9175 | 0.9130 to 0.9208 | 0.3773 | 0.3457 to 0.4115 |

| Family | Target | Setting | $n$ | Achieved shell-to-core multiplier | Note | Residual correlation, median | Residual correlation, IQR | Error in radial placement (log), median | Error in radial placement (log), IQR | Pearson correlation, median | Pearson correlation, IQR | SSIM, median | SSIM, IQR |
|---|---|---|---|---|---|---|---|---|---|---|---|---|---|
| Additive noise | F-actin | 1.00 | 30 | | Shell-to-core ratio lowered by additive noise | 0.7079 | 0.6917 to 0.7140 | -0.7945 | -1.3051 to -0.4162 | 0.7620 | 0.7564 to 0.7682 | 0.1934 | 0.1728 to 0.2194 |
| Additive noise | Nuclei | 0.10 | 30 | | | 1.0000 | 1.0000 to 1.0000 | 0.0093 | 0.0031 to 0.0176 | 0.9962 | 0.9960 to 0.9963 | 0.9446 | 0.9370 to 0.9549 |
| Additive noise | Nuclei | 0.25 | 30 | | | 0.9996 | 0.9996 to 0.9997 | 0.0403 | 0.0138 to 0.0741 | 0.9780 | 0.9771 to 0.9787 | 0.7905 | 0.7710 to 0.8111 |
| Additive noise | Nuclei | 0.50 | 30 | | | 0.9985 | 0.9984 to 0.9986 | 0.0777 | 0.0141 to 0.1791 | 0.9243 | 0.9227 to 0.9261 | 0.5926 | 0.5727 to 0.6080 |
| Additive noise | Nuclei | 1.00 | 30 | | | 0.9944 | 0.9936 to 0.9946 | 0.1222 | -0.0366 to 0.3257 | 0.7895 | 0.7851 to 0.7915 | 0.4108 | 0.3966 to 0.4250 |

The alterations were applied to the ground-truth images of the 30 hMSC optical sections. Each altered image was scored against the unaltered image, which is listed first as a control. Rows give, for each family of alteration, target, and setting (in the units of Supplementary Table 18), the number of sections, the shell-to-core multiplier achieved by radial redistribution, a note, and the median and interquartile range (IQR) of residual correlation, the error in radial placement on a logarithmic scale (the natural logarithm of the altered image's shell-to-core ratio over the unaltered image's), Pearson correlation, and SSIM. The notes mark two responses that might not be expected: for nuclei, residual correlation barely changes under blur, because the residual correlation of nuclei is computed after smoothing (Supplementary Methods), and for F-actin, additive noise lowers the shell-to-core ratio. Amplitude scaling is a uniform scaling of intensity.

**Supplementary Table 8 |** Models and training sets

| Model or training set | Architecture | Parameters | Input | Training set ($n$) | Initialisations (seeds) | Evaluated on | Training average |
| --- | --- | --- | --- | --- | --- | --- | --- |
| Full-brightfield model | U-Net, four encoder levels, base width 32, group normalisation, sigmoid output head | 7,765,409 | Brightfield, Step 5 | 19 to 28 hMSC sections in each of six folds, all 30 for transfer | 0 for each fold, 0 to 9 for the model trained on all 30 sections | Held-out hMSC; MC3T3-E1; ATDC5 | |
| Outline-only model | As the full-brightfield model | 7,765,409 | Distance transform $D$ inside $M$, Step 1 | As the full-brightfield model | As the full-brightfield model | As the full-brightfield model | |
| Linear model | Per-pixel linear ridge regression on 13 local features | 14 | Brightfield, Step 5 | As the full-brightfield model | None (closed-form fit) | Held-out hMSC; MC3T3-E1; ATDC5 | |
| Compact network, 19 px | Input convolution and 8 dilated blocks, 32 channels, dilations 1, 1, 1, 1, 1, 1, 1, 1 | 74,913 | Brightfield, Step 5 | As the full-brightfield model | 0 for each fold, 0 to 9 for the model trained on all 30 sections | Held-out hMSC; MC3T3-E1; ATDC5 | |
| Compact network, 37 px | Input convolution and 8 dilated blocks, 32 channels, dilations 1, 2, 4, 1, 2, 4, 1, 2 | 74,913 | Brightfield, Step 5 | As the full-brightfield model | 0 for each fold, 0 to 9 for the model trained on all 30 sections | Held-out hMSC; MC3T3-E1; ATDC5 | |
| Compact network, 79 px | Input convolution and 8 dilated blocks, 32 channels, dilations 1, 2, 4, 8, 16, 1, 2, 4 | 74,913 | Brightfield, Step 5 | As the full-brightfield model | 0 for each fold, 0 to 9 for the model trained on all 30 sections | Held-out hMSC; MC3T3-E1; ATDC5 | |
| Compact network, 259 px | Input convolution and 8 dilated blocks, 32 channels, dilations 1, 2, 4, 8, 16, 32, 64, 1 | 74,913 | Brightfield, Step 5 | As the full-brightfield model | 0 for each fold, 0 to 9 for the model trained on all 30 sections | Held-out hMSC; MC3T3-E1; ATDC5 | |
| MX0 | As the full-brightfield model | 7,765,409 | Brightfield, Step 5 | 30 hMSC | 0 to 9 | 30 hMSC retained; 11 MC3T3-E1; 7 ATDC5 | Mean radial profile of the training images, mapped onto the outline of each evaluated section |
| MX1 | As the full-brightfield model | 7,765,409 | Brightfield, Step 5 | 30 hMSC + 7 ATDC5 (37) | 0 to 9 | 30 hMSC retained; 11 MC3T3-E1 | Mean radial profile of the training images, mapped onto the outline of each evaluated section |
| MX2 | As the full-brightfield model | 7,765,409 | Brightfield, Step 5 | 30 hMSC + 11 MC3T3-E1 (41) | 0 to 9 | 30 hMSC retained; 7 ATDC5 | Mean radial profile of the training images, mapped onto the outline of each evaluated section |
| MX3 | As the full-brightfield model | 7,765,409 | Brightfield, Step 5 | 23 hMSC + 7 ATDC5 (30); 7 hMSC removed | 0 to 9 | 23 hMSC retained; 7 hMSC removed; 11 MC3T3-E1 | Mean radial profile of the training images, mapped onto the outline of each evaluated section |
| MX4 | As the full-brightfield model | 7,765,409 | Brightfield, Step 5 | 19 hMSC + 11 MC3T3-E1 (30); 11 hMSC removed | 0 to 9 | 19 hMSC retained; 11 hMSC removed; 7 ATDC5 | Mean radial profile of the training images, mapped onto the outline of each evaluated section |

The full-brightfield and outline-only models differ only in their input (Step 5 against Step 1). The compact networks share one architecture and parameter count and differ in dilation schedule. The input column gives the inputs for the main model comparisons. The linear model was also evaluated across the five input steps (Supplementary Fig. 8), and the compact networks were also evaluated with the outline alone (Supplementary Fig. 7c and Supplementary Table 17). MX0 to MX4 are the mixed training sets, for which the training average is the mean radial profile of the set’s training images mapped onto the outline of each evaluated section. For held-out hMSC sections, all sections from the same imaging day were excluded from training.

**Supplementary Table 9 |** Predicted intensity relative to the ground truth for the compact networks on transfer and on held-out hMSC sections

| Cohort | Target | Maximum dilation | Receptive field, px | $n$ | Outer shell, ratio | Outer shell, log-ratio | Core, ratio | Core, log-ratio | Error in radial placement, ratio | Error in radial placement, log-ratio | Setting admissible |
|---|---|---|---|---|---|---|---|---|---|---|---|
| MC3T3-E1 | F-actin | 1 | 19 | 11 | 0.6686 | -0.4026 | 0.3654 | -1.0067 | 1.8489 | 0.6146 | yes |
| MC3T3-E1 | F-actin | 4 | 37 | 11 | 0.8786 | -0.1295 | 0.5443 | -0.6082 | 2.2240 | 0.7993 | yes |
| MC3T3-E1 | F-actin | 16 | 79 | 11 | 0.9430 | -0.0586 | 0.3260 | -1.1209 | 3.2534 | 1.1797 | yes |
| MC3T3-E1 | F-actin | 64 | 259 | 11 | 0.6639 | -0.4096 | 0.2318 | -1.4620 | 2.7642 | 1.0167 | yes |
| MC3T3-E1 | Nuclei | 1 | 19 | 11 | 0.9518 | -0.0494 | 1.3622 | 0.3091 | 0.7786 | -0.2502 | no, excluded |
| MC3T3-E1 | Nuclei | 4 | 37 | 11 | 0.7630 | -0.2704 | 1.4273 | 0.3558 | 0.6421 | -0.4430 | yes |
| MC3T3-E1 | Nuclei | 16 | 79 | 11 | 0.7309 | -0.3134 | 1.5540 | 0.4408 | 0.5798 | -0.5451 | yes |
| MC3T3-E1 | Nuclei | 64 | 259 | 11 | 0.7590 | -0.2758 | 1.1577 | 0.1464 | 0.5906 | -0.5267 | yes |
| ATDC5 | F-actin | 1 | 19 | 7 | 0.6005 | -0.5101 | 0.6846 | -0.3789 | 0.7439 | -0.2959 | yes |
| ATDC5 | F-actin | 4 | 37 | 7 | 0.8455 | -0.1678 | 0.7707 | -0.2604 | 0.9342 | -0.0681 | yes |
| ATDC5 | F-actin | 16 | 79 | 7 | 1.0435 | 0.0426 | 0.4845 | -0.7246 | 1.9066 | 0.6453 | yes |
| ATDC5 | F-actin | 64 | 259 | 7 | 1.0409 | 0.0401 | 0.4914 | -0.7106 | 2.4025 | 0.8765 | yes |
| ATDC5 | Nuclei | 1 | 19 | 7 | 0.4614 | -0.7735 | 0.6659 | -0.4066 | 0.7714 | -0.2595 | no, excluded |
| ATDC5 | Nuclei | 4 | 37 | 7 | 0.4993 | -0.6945 | 0.6480 | -0.4339 | 0.8203 | -0.1981 | yes |
| ATDC5 | Nuclei | 16 | 79 | 7 | 0.5582 | -0.5830 | 0.7663 | -0.2662 | 0.7515 | -0.2857 | yes |
| ATDC5 | Nuclei | 64 | 259 | 7 | 0.5974 | -0.5152 | 0.5984 | -0.5135 | 1.0787 | 0.0757 | yes |
| hMSC, held out | F-actin | 1 | 19 | 30 | 0.4847 | -0.7242 | 1.6511 | 0.5014 | 0.3589 | -1.0248 | yes |
| hMSC, held out | F-actin | 4 | 37 | 30 | 0.5702 | -0.5617 | 1.6146 | 0.4791 | 0.4764 | -0.7415 | yes |
| hMSC, held out | F-actin | 16 | 79 | 30 | 0.7550 | -0.2810 | 1.0601 | 0.0584 | 0.6898 | -0.3714 | yes |
| hMSC, held out | F-actin | 64 | 259 | 30 | 0.7710 | -0.2601 | 0.7791 | -0.2496 | 0.7928 | -0.2321 | yes |
| hMSC, held out | Nuclei | 1 | 19 | 30 | 0.7112 | -0.3408 | 0.7206 | -0.3277 | 0.9350 | -0.0672 | no, excluded |
| hMSC, held out | Nuclei | 4 | 37 | 30 | 0.5692 | -0.5635 | 0.7442 | -0.2955 | 0.8575 | -0.1537 | yes |
| hMSC, held out | Nuclei | 16 | 79 | 30 | 0.6632 | -0.4107 | 0.8250 | -0.1924 | 0.7990 | -0.2244 | yes |
| hMSC, held out | Nuclei | 64 | 259 | 30 | 0.5853 | -0.5357 | 0.7036 | -0.3515 | 0.8169 | -0.2022 | yes |

Rows give, for each cohort, target, and receptive field (with the maximum dilation of its schedule; Supplementary Table 16), the number of optical sections and three quantities, each as a ratio and as its natural logarithm: the predicted intensity over the ground-truth intensity within the outer shell, the same within the core, and the error in radial placement, which is the predicted shell-to-core ratio over the ground truth's. All are exponentiated medians of per-section log-ratios at the primary initialisation. In the hMSC rows (hMSC, held out), each section was predicted by the network trained on sections from the other five imaging days. The last column gives the admissibility of each setting (Supplementary Table 17). The 19-pixel setting for nuclei failed the admissibility criterion. Its values are listed for completeness and were excluded from the comparative transfer analysis.

**Supplementary Table 10 |** Experimental conditions and inclusion of the 56 candidate optical sections

| ID | Cohort | Imaging day | Passage | Culture age, days | Channels | Fold | Included | Reason excluded | Containment in $M$ | Containment in $V$ |
|---|---|---|---|---|---|---|---|---|---|---|
| HM001 | hMSC | H1 | P9 | 7 | brightfield C004, F-actin C003, nuclei C001 | H1 | yes | | 0.9977 | 1.0000 |
| HM002 | hMSC | H2 | P4 | | brightfield C004, F-actin C003, nuclei C001 | H2 | yes | | 0.9991 | 1.0000 |
| HM003 | hMSC | H2 | P4 | | brightfield C004, F-actin C003, nuclei C001 | H2 | yes | | 0.9986 | 1.0000 |
| HM004 | hMSC | H2 | P4 | | brightfield C004, F-actin C003, nuclei C001 | H2 | yes | | 0.9932 | 1.0000 |
| HM005 | hMSC | H2 | P4 | | brightfield C004, F-actin C003, nuclei C001 | H2 | yes | | 0.9993 | 1.0000 |
| HM006 | hMSC | H2 | P4 | | brightfield C004, F-actin C003, nuclei C001 | H2 | yes | | 0.9999 | 1.0000 |
| HM007 | hMSC | H2 | P4 | | brightfield C004, F-actin C003, nuclei C001 | H2 | yes | | 0.9949 | 1.0000 |
| HM008 | hMSC | H4 | P11 | 2 | brightfield C004, F-actin C002, nuclei C001 | H4 | yes | | 1.0000 | 1.0000 |
| HM009 | hMSC | H4 | P11 | 2 | brightfield C004, F-actin C002, nuclei C001 | H4 | yes | | 0.9924 | 1.0000 |
| HM010 | hMSC | H4 | P11 | 2 | brightfield C004, F-actin C002, nuclei C001 | H4 | yes | | 0.9963 | 1.0000 |
| HM011 | hMSC | H4 | P11 | 7 | brightfield C004, F-actin C002, nuclei C001 | H4 | yes | | 0.9995 | 1.0000 |
| HM012 | hMSC | H6 | P7 | 2 | brightfield C004, F-actin C002, nuclei C001 | H6 | yes | | 0.9748 | 1.0000 |
| HM013 | hMSC | H6 | P7 | 7 | brightfield C004, F-actin C002, nuclei C001 | H6 | yes | | 0.9999 | 1.0000 |
| HM014 | hMSC | H1 | P4 | 2 | brightfield C004, F-actin C003, nuclei C001 | H1 | yes | | 0.9766 | 1.0000 |
| HM015 | hMSC | H1 | P4 | 7 | brightfield C004, F-actin C003, nuclei C001 | | no | partial neighbouring spheroid at the frame edge | | |
| HM016 | hMSC | H3 | P11 | 2 | brightfield C004, F-actin C003, nuclei C001 | H3 | yes | | 0.9978 | 1.0000 |
| HM017 | hMSC | H3 | P11 | 7 | brightfield C004, F-actin C003, nuclei C001 | H3 | yes | | 0.9925 | 1.0000 |
| HM018 | hMSC | H3 | P11 | 2 | brightfield C004, F-actin C003, nuclei C001 | H3 | yes | | 0.9948 | 1.0000 |
| HM019 | hMSC | H3 | P11 | 7 | brightfield C004, F-actin C003, nuclei C001 | H3 | yes | | 0.9976 | 1.0000 |
| HM020 | hMSC | H5 | P4 | 2 | brightfield C004, F-actin C002, nuclei C001 | H5 | yes | | 0.9591 | 1.0000 |
| HM021 | hMSC | H5 | P4 | | brightfield C004, F-actin C002, nuclei C001 | H5 | yes | | 0.9870 | 0.9995 |
| HM022 | hMSC | H5 | P4 | | brightfield C004, F-actin C002, nuclei C001 | H5 | yes | | 0.9988 | 1.0000 |
| HM023 | hMSC | H3 | P11 | 2 | brightfield C004, F-actin C003, nuclei C001 | H3 | yes | | 0.9609 | 1.0000 |
| HM024 | hMSC | H3 | P11 | 2 | brightfield C004, F-actin C003, nuclei C001 | H3 | yes | | 0.9707 | 1.0000 |
| HM025 | hMSC | H3 | P11 | 7 | brightfield C004, F-actin C003, nuclei C001 | | no | partial neighbouring spheroid at the frame edge | | |
| HM026 | hMSC | H3 | P11 | 2 | brightfield C004, F-actin C003, nuclei C001 | H3 | yes | | 0.9641 | 1.0000 |
| HM027 | hMSC | H3 | P11 | 2 | brightfield C004, F-actin C003, nuclei C001 | H3 | yes | | 0.9483 | 1.0000 |
| HM028 | hMSC | H3 | P11 | 2 | brightfield C004, F-actin C003, nuclei C001 | | no | partial neighbouring spheroid at the frame edge | | |
| HM029 | hMSC | H3 | P11 | 7 | brightfield C004, F-actin C003, nuclei C001 | H3 | yes | | 0.9998 | 1.0000 |
| HM030 | hMSC | H3 | P11 | 2 | brightfield C004, F-actin C003, nuclei C001 | H3 | yes | | 0.9950 | 1.0000 |
| HM031 | hMSC | H3 | P11 | 2 | brightfield C004, F-actin C003, nuclei C001 | H3 | yes | | 0.9649 | 1.0000 |
| HM032 | hMSC | H4 | P12 | 2 | brightfield C004, F-actin C003, nuclei C001 | H4 | yes | | 0.9793 | 1.0000 |
| HM033 | hMSC | H4 | P12 | 2 | brightfield C004, F-actin C003, nuclei C001 | H4 | yes | | 0.9124 | 1.0000 |
| MC011 | MC3T3-E1 | M5 | | 2 | brightfield C004, F-actin C003, nuclei C001 | | yes | | 0.9991 | 1.0000 |
| MC012 | MC3T3-E1 | M5 | | 7 | brightfield C004, F-actin C003, nuclei C001 | | yes | | 0.9998 | 1.0000 |
| MC016 | MC3T3-E1 | M6 | | 2 | brightfield C004, F-actin C003, nuclei C001 | | yes | | 0.9990 | 1.0000 |
| MC017 | MC3T3-E1 | M6 | | 2 | brightfield C004, F-actin C003, nuclei C001 | | yes | | 0.9993 | 1.0000 |
| MC018 | MC3T3-E1 | M6 | | 2 | brightfield C004, F-actin C003, nuclei C001 | | no | part of a neighbouring spheroid intruding into the frame | | |
| MC019 | MC3T3-E1 | M6 | | 7 | brightfield C004, F-actin C003, nuclei C001 | | yes | | 1.0000 | 1.0000 |
| MC029 | MC3T3-E1 | M1 | | | brightfield C004, F-actin C002, nuclei C001 | | no | out of focus | | |
| MC030 | MC3T3-E1 | M1 | | | brightfield C004, F-actin C002, nuclei C001 | | yes | | 0.9975 | 1.0000 |
| MC032 | MC3T3-E1 | M2 | | | brightfield C004, F-actin C003, nuclei C001 | | no | out of focus | | |
| MC033 | MC3T3-E1 | M2 | | | brightfield C004, F-actin C003, nuclei C001 | | no | out of focus | | |
| MC034 | MC3T3-E1 | M3 | | 2 | brightfield C004, F-actin C003, nuclei C001 | | yes | | 0.9920 | 0.9996 |

| ID | Cohort | Imaging day | Passage | Culture age, days | Channels | Fold | Included | Reason excluded | Containment in $M$ | Containment in $V$ |
|---|---|---|---|---|---|---|---|---|---|---|
| MC035 | MC3T3-E1 | M4 | | | brightfield C004, F-actin C003, nuclei C001 | | yes | | 0.9870 | 0.9998 |
| MC051 | MC3T3-E1 | M7 | P38 | | brightfield C004, F-actin C003, nuclei C001 | | yes | | 0.9911 | 1.0000 |
| MC052 | MC3T3-E1 | M7 | P38 | | brightfield C004, F-actin C003, nuclei C001 | | yes | | 0.9379 | 0.9998 |
| MC053 | MC3T3-E1 | M7 | P38 | | brightfield C004, F-actin C003, nuclei C001 | | no | saturated brightfield frame | | |
| MC054 | MC3T3-E1 | M7 | P38 | | brightfield C004, F-actin C003, nuclei C001 | | yes | | 0.9861 | 1.0000 |
| AT012 | ATDC5 | A2 | P20 | | brightfield C004, F-actin C003, nuclei C001 | | yes | | 0.9862 | 1.0000 |
| AT013 | ATDC5 | A2 | P20 | | brightfield C004, F-actin C003, nuclei C001 | | yes | | 0.9933 | 1.0000 |
| AT014 | ATDC5 | A2 | P20 | | brightfield C004, F-actin C003, nuclei C001 | | yes | | 0.9964 | 1.0000 |
| AT015 | ATDC5 | A1 | P18 | | brightfield C004, F-actin C003, nuclei C001 | | yes | | 0.9842 | 0.9860 |
| AT016 | ATDC5 | A1 | P18 | | brightfield C004, F-actin C003, nuclei C001 | | yes | | 0.9878 | 1.0000 |
| AT017 | ATDC5 | A1 | P18 | | brightfield C004, F-actin C003, nuclei C001 | | yes | | 0.9904 | 1.0000 |
| AT018 | ATDC5 | A1 | P18 | | brightfield C004, F-actin C003, nuclei C001 | | yes | | 0.9343 | 0.9365 |

Rows give the identifier, cohort, imaging day, passage, culture age in days, channel assignment of brightfield, F-actin, and nuclei (C001, DAPI at 405 nm; C002, Alexa Fluor 488; C003, Alexa Fluor 546; C004, transmitted light), the fold for included hMSC sections, the inclusion decision and any reason for exclusion, and the fraction of F-actin-positive pixels within the spheroid mask $M$ and within the evaluation region $V$ (containment). Imaging days are numbered within each cohort (H1–H6 for hMSC, M1–M7 for MC3T3-E1, and A1–A2 for ATDC5). Each fold is identified by the imaging day held out for evaluation. H2 was held out for development. Neither section from M2 was included. Blank cells indicate missing or inapplicable values. Culture age was left blank for eight hMSC sections (HM002–HM007, HM021, and HM022) because the recorded culture ages were inconsistent. G-actin was recorded in channel C002 for the nine included sections used in the fluorescence detection control (HM023, HM024, HM026, HM027, and HM029–HM033).

**Supplementary Table 11 |** Availability of paired brightfield and fluorescence images for assessing cytoskeletal organisation in intact cell aggregates

| Resource | System | Label-free input | Fluorescence targets | Paired | Exclusion | Access |
| --- | --- | --- | --- | --- | --- | --- |
| Cytoland (Liu et al., Nat. Mach. Intell.) | HEK293T, A549 and BJ-5ta monolayers; zebrafish neuromast in vivo | quantitative phase, reconstructed from brightfield stacks | nuclei, membrane | yes | no paired brightfield | BioImage Archive S-BIAD1702; CC BY 4.0; read 3 October 2026 |
| CellVisioner (Xu et al., 2023) | cultured cells, several lines | DIC | F-actin, nuclei | yes | 2D culture | not retrievable by the stated route (GitHub xjtu-mia/CellVisioner: code only, and the dataset link in its README no longer opens); attempted 4 October 2026; no request made |
| LabelFreeTracker training set (Kok et al., Cell Rep. Phys. Sci. 2025) | mouse intestinal organoids, live, crypt and lumen | brightfield (confocal transmitted light) | nuclei (H2B-mCherry), membrane (E-cadherin-GFP) | yes | no cytoskeletal target | not retrievable by the stated route (data on request; no request made); read 3 October 2026 |
| AMOLF intestinal organoid time lapses (Huelsz-Prince et al., eLife 2022) | mouse intestinal organoids, live, crypt and lumen | brightfield (confocal transmitted light), confirmed in the deposit | nuclei (H2B-mCherry) | yes | no cytoskeletal target | Zenodo 7197573; CC BY 4.0; read 4 October 2026 |
| Light My Cells (Kauffmann et al., Sci. Data 2026) | cultured cells, 30 studies, 8 centres | brightfield, phase contrast, DIC | nuclei, mitochondria, tubulin, actin | yes | 2D culture | BioImage Archive S-BIAD1047; CC BY 4.0; read 4 October 2026 |
| Allen Institute label-free (Ounkomol et al., Nat. Methods 2018) | hiPSC colonies on glass, stacks of a monolayer | brightfield | per-structure sets including actin filaments, nucleoli, membrane | yes | 2D culture | downloads.allencell.org; Allen Institute terms of use; read 4 October 2026 |
| BBBC021 and BBBC036 (Broad Bioimage Benchmark Collection) | MCF-7 and U2OS monolayers | none | DNA, F-actin, tubulin (BBBC021); Cell Painting (BBBC036) | no | 2D culture | bbbc.broadinstitute.org; CC BY 3.0 (BBBC036), licence not stated (BBBC021); read 4 October 2026 |
| BBBC006 (Broad Bioimage Benchmark Collection) | U2OS monolayer | none | Hoechst, phalloidin | no | 2D culture | bbbc.broadinstitute.org; CC0; read 4 October 2026 |
| H9c2 correlative brightfield and fluorescence (Opstad et al., Sci. Data 2024) | H9c2 cardiomyoblast monolayer | brightfield | mitochondria, vesicles | yes | 2D culture | DataverseNO HQDBYF and 11LLTW; CC0; read 4 October 2026 |
| VIRVS (Wyrzykowska et al., Sci. Data 2025) | virus-infected cell monolayers | brightfield (two of five viruses) | infection reporters | yes | 2D culture | RODARE records 3129, 3742 and 3900; CC BY 4.0; read 4 October 2026 |
| Bovine satellite cell label-free (Sinha et al., arXiv 2410.13685) | bovine satellite cells in culture | brightfield | DAPI, Pax7 | yes | 2D culture | no repository stated; licence not stated; read 4 October 2026 |
| Multimodal cytoskeletal microscopy dataset (Aljapur et al., Sci. Data 2026) | 2,253 single HeLa cells | brightfield, RICM | actin, focal adhesions, microtubules; widefield, TIRF, confocal | yes | 2D culture | Zenodo 19326705; CC BY 4.0; read 4 October 2026 |
| HistoBIT3D (Song et al., arXiv 2605.22000) | bulk duodenum and kidney tissue | BIT phase (epi-illuminated) | Hoechst, eosin | yes | no paired brightfield | GitHub aasong113/HistoBIT3D_VirtualStaining; licence not stated; read 4 October 2026 |
| Bruch et al., HT-29 spheroids (Commun. Biol. 2025) | HT-29 spheroids, fixed and cleared | none described | SiR-actin, DAPI | no | no paired brightfield | Zenodo 11240362; CC BY 4.0; read 4 October 2026 |
| Tumour-stroma spheroid multicultures (Diosdi et al., Sci. Data 2025, Horvath lab) | tri-culture spheroids, light-sheet | none | Hoechst nuclei; CellTracker-labelled lines | no | no paired brightfield | Figshare collection 10.6084/m9.figshare.c.7357135; CC BY 4.0; read 4 October 2026 |
| Airway organoids (Dryad 5tb2rbpgq, 2026) | apical-out airway organoids with dECM microparticles | brightfield | dECM microparticle fluorescence (autofluorescence, Cy5), paired; immunostains (E-cadherin, acetylated tubulin, MUC5AC, TP63, CCSP, DAPI), unpaired | yes | no paired cytoskeletal target | Dryad 10.5061/dryad.5tb2rbpgq; CC0; read 4 October 2026 |
| PhaseFIT (Light Sci. Appl. 2023) | 2.5D intestinal organoids, live | phase contrast | nuclei, secretory and stem-cell markers | yes | no paired brightfield | Dropbox shared folder MiniGut, processed images (raw images on request); licence not stated; read 4 October 2026 |

| Resource | System | Label-free input | Fluorescence targets | Paired | Exclusion | Access |
| --- | --- | --- | --- | --- | --- | --- |
| Cardiac organoid fluorescence colourisation (Kandula et al., 2025) | hPSC-derived cardiac organoids, whole-organoid widefield | phase contrast | TNNT2-GFP, CDH5-mOrange lineage reporters | yes | no paired brightfield | not retrievable by the stated route (data on request; no request made); read 5 October 2026 |
| 3D pluripotent stem cell differentiation on chip (Atwell et al., Cell Rep. Methods 2023) | hiPSC aggregates in a microfluidic chip, live and fixed | brightfield (confocal) | DAPI | yes | no cytoskeletal target | Zenodo 7014598; CC BY 4.0; read 3 October 2026 |
| JUMP Cell Painting (cpg0000 pilot, cpg0016) | U2OS and A549 monolayers | brightfield, three z-planes | Cell Painting, phalloidin included | yes | 2D culture | Cell Painting Gallery, AWS Open Data; CC0; read 4 October 2026 |
| Cleared carcinoma spheroids (Diosdi et al., Data in Brief 2021, Horvath lab) | 90 spheroids, 3 lines, 5 clearing protocols; light-sheet | brightfield, of slides at 2.5x | DRAQ5 | no | no paired brightfield | Figshare collection 10.6084/m9.figshare.c.5051999; GPL 3.0+; read 4 October 2026 |

The culture system, label-free input, fluorescence targets, and pairing are given as reported in each corresponding publication or deposit site. Paired means that the label-free and fluorescence images were acquired of the same field in one sitting. Exclusions were checked in this order: a three-dimensional specimen (2D culture), a paired brightfield channel (no paired brightfield), and a cytoskeletal target paired with brightfield (no cytoskeletal target or no paired cytoskeletal target). Where a resource holds several image sets, the set nearest to the requirements of this work was judged. Access describes the repository and licence of each dataset as reported on the date shown. Not retrievable means that the data could not be obtained through the route stated in the publication on the date shown; no request was made to the authors.

**Supplementary Table 12 |** Image-processing parameters

| Group | Parameter | Value | Unit |
| --- | --- | --- | --- |
| Spheroid mask $M$ | Gaussian smoothing before Sobel, $\sigma$ | 1 | px, native frame |
| Spheroid mask $M$ | Sobel magnitude threshold | 90 | percentile |
| Spheroid mask $M$ | Frame margin cleared | 0.03 | fraction of frame side |
| Spheroid mask $M$ | Closing iterations at a 532 px frame, scaled with frame side, at least 3 | 15 | iterations |
| Spheroid mask $M$ | Component size floor | 0.02 | fraction of frame area |
| Spheroid mask $M$ | Component kept | nearest the frame centre | |
| Evaluation region $V$ | Dilation | 12 | px, 256 × 256 frame |
| Evaluation region $V$ | Gaussian blur, $\sigma$ | 8 | px, 256 × 256 frame |
| Evaluation region $V$ | Threshold on the blurred mask | 0.5 | |
| Evaluation region $V$ | Erosion | 0 | px, 256 × 256 frame |
| Evaluation region $V$ | Frame on which $V$ is built, before resizing to 512 × 512 working frame | 256 | px, frame side |
| Radial coordinate $\rho$ | Outer-shell band | 0.0 to 0.2 | $\rho$ |
| Radial coordinate $\rho$ | Core band | 0.5 to 1.0 | $\rho$ |
| Radial coordinate $\rho$ | Radial bins | 20 | bins |
| Nuclei smoothing scale | Nuclear component floor | 9 | pixels of area, 512 × 512 frame |
| Nuclei smoothing scale | Connectivity | 8-connected | |
| Nuclei smoothing scale | Equivalent radius | $\sqrt{(area/\pi)}$ | px, 512 × 512 frame |
| Nuclei smoothing scale | Smoothing scale, $\sigma$ | 5.5218 | px, 512 × 512 frame |
| Inspection flags | Containment flag threshold, inspection only | 0.98 | fraction of the F-actin extent |
| Inspection flags | Frame occupancy by $V$, flag threshold, inspection only | 0.5 | fraction of frame area |

The first column groups the parameters by the spheroid mask, the evaluation region, the radial coordinate, and the nuclei smoothing scale. Each row gives the parameter, its value, and its unit. The two flags in the last rows only marked optical sections for inspection. No section was excluded on either flag.

**Supplementary Table 13 |** Image-processing constants derived from the data

| Constant | Value | Module |
| --- | --- | --- |
| Frame minimum, F-actin, 8-bit grey levels | 7 to 8.5 (median 8) | offset_check.py |
| Normalisation shift, F-actin, per cent | median 53.56, maximum 207.76 | offset_check.py |
| Frame minimum, nuclei, 8-bit grey levels | 7 to 10.5 (median 9) | offset_check.py |
| Normalisation shift, nuclei, per cent | median 12.52, maximum 47.86 | offset_check.py |
| Nuclei smoothing scale $\sigma$, rule | median, over the 24 optical sections used for training when imaging day H2 was held out, of each image’s median component radius | nuclei_audit.py |
| Nuclei smoothing scale $\sigma$, pixels | 5.5218 | nuclei_ladder.py |
| Nuclear component count, median per training image | 38.5 | nuclei_ladder.py |
| Outer-shell and core bands, $\rho$ | outer shell 0 to 0.2, core 0.5 to 1 | band_support.py |
| Radial-profile landmarks, hMSC, F-actin, $\rho$ | medians: peak 0.125 ($n = 30$), half-maximum 0.275 ($n = 30$), plateau 0.525 ($n = 27$) | band_support.py |
| Radial-profile landmarks, MC3T3-E1, F-actin, $\rho$ | medians: peak 0.225 ($n = 11$), half-maximum 0.625 ($n = 11$), plateau 0.625 ($n = 4$) | band_support.py |
| Radial-profile landmarks, ATDC5, F-actin, $\rho$ | medians: peak 0.125 ($n = 7$), half-maximum 0.225 ($n = 7$), plateau 0.875 ($n = 6$) | band_support.py |
| Radial-profile landmarks, hMSC, nuclei, $\rho$ | medians: peak 0.275 ($n = 30$), half-maximum 0.625 ($n = 27$), plateau 0.625 ($n = 5$) | band_support.py |
| Radial-profile landmarks, MC3T3-E1, nuclei, $\rho$ | medians: peak 0.275 ($n = 11$), half-maximum 0.650 ($n = 10$), plateau 0.875 ($n = 2$) | band_support.py |
| Radial-profile landmarks, ATDC5, nuclei, $\rho$ | medians: peak 0.225 ($n = 7$), half-maximum 0.775 ($n = 7$), plateau not reached | band_support.py |
| Band-edge grid, $\rho$ | outer-shell edge 0.1 to 0.3, core edge 0.4 to 0.6, 15 settings | band_support.py |

Each row gives the constant, its value, and the module of the released code that computes it. The constants are the frame minima and the change in the shell-to-core ratio caused by subtracting the frame minimum, in either direction, as a percentage of the ratio without the subtraction (normalisation shift; Supplementary Methods), the nuclei smoothing scale and the number of nuclear components, the band edges, the radial-profile landmarks of each cell type and target, and the band-edge grid.

**Supplementary Table 14 |** Definitions of the five input steps

| Step | Name | Inside $M$ | Outside $M$ | Change from the previous step |
| --- | --- | --- | --- | --- |
| 1 | $D$, outline only | $D$ | 0 | the distance transform alone; no brightfield anywhere |
| 2 | $D$ + brightfield outside the mask | $D$ | $B$ | brightfield outside $M$; inside $M$ unchanged |
| 3 | $R(B)$, radial profile | $R(B)$ | $B$ | inside $M$, $D$ replaced by the radial profile $R(B)$ of the brightfield |
| 4 | $R(B)$ + residual in the outer shell | $R(B)$, plus $B - R(B)$ in the outer shell | $B$ | the residual $B - R(B)$ restored in the outer shell only |
| 5 | $B$, full brightfield | $B$ | $B$ | the residual restored in the interior; the full brightfield |

Rows list, per step, its name, the content inside and outside the spheroid mask $M$, and the change from the previous step, where $D$ is the distance transform of $M$, $B$ the brightfield image, and $R(B)$ its radial profile.

**Supplementary Table 15 |** Local image features of the linear model

| Feature | Definition | Smoothing scales, px | Regularisation weight |
| --- | --- | --- | --- |
| 1 | The input itself | 1, 2, 4, 8 | 1.0 |
| 2 | Gaussian mean, $\sigma$ = 1 px | 1, 2, 4, 8 | 1.0 |
| 3 | Local standard deviation, $\sigma$ = 1 px | 1, 2, 4, 8 | 1.0 |
| 4 | Gradient magnitude, $\sigma$ = 1 px | 1, 2, 4, 8 | 1.0 |
| 5 | Gaussian mean, $\sigma$ = 2 px | 1, 2, 4, 8 | 1.0 |
| 6 | Local standard deviation, $\sigma$ = 2 px | 1, 2, 4, 8 | 1.0 |
| 7 | Gradient magnitude, $\sigma$ = 2 px | 1, 2, 4, 8 | 1.0 |
| 8 | Gaussian mean, $\sigma$ = 4 px | 1, 2, 4, 8 | 1.0 |
| 9 | Local standard deviation, $\sigma$ = 4 px | 1, 2, 4, 8 | 1.0 |
| 10 | Gradient magnitude, $\sigma$ = 4 px | 1, 2, 4, 8 | 1.0 |
| 11 | Gaussian mean, $\sigma$ = 8 px | 1, 2, 4, 8 | 1.0 |
| 12 | Local standard deviation, $\sigma$ = 8 px | 1, 2, 4, 8 | 1.0 |
| 13 | Gradient magnitude, $\sigma$ = 8 px | 1, 2, 4, 8 | 1.0 |

Rows give the features, which are the input itself and its Gaussian mean, local standard deviation, and gradient magnitude at smoothing scales of 1, 2, 4, and 8 pixels. The last two columns are the same in every row and give the four smoothing scales and the regularisation weight of the fit (1.0). The features were standardised before fitting.

**Supplementary Table 16 |** Dilation schedules of the compact networks

| Maximum dilation | Schedule | Receptive field, px | Dilated blocks | Channels per block | Parameters |
|---|---|---|---|---|---|
| 1 | 1, 1, 1, 1, 1, 1, 1, 1 | 19 | 8 | 32 | 74,913 |
| 4 | 1, 2, 4, 1, 2, 4, 1, 2 | 37 | 8 | 32 | 74,913 |
| 16 | 1, 2, 4, 8, 16, 1, 2, 4 | 79 | 8 | 32 | 74,913 |
| 64 | 1, 2, 4, 8, 16, 32, 64, 1 | 259 | 8 | 32 | 74,913 |

Each network consists of a $3 \times 3$ input convolution, eight blocks of dilated $3 \times 3$ convolutions, and a $1 \times 1$ sigmoid head (Methods). Rows give, for each maximum dilation, the dilation of the eight blocks in order, the resulting receptive field in pixels, the number of dilated blocks, the channels per block, and the parameter count of the whole network, which is the same at every receptive field.

**Supplementary Table 17 |** Admissibility of each compact-network setting on the training cell type

| Target | Receptive field, px | Held-out imaging day | $n$ | Step 1 median | Step 5 median | Fold passes | Setting admissible |
|---|---|---|---|---|---|---|---|
| F-actin | 19 | H1 | 2 | 0.1797 | 0.2319 | yes | yes |
| F-actin | 19 | H2 | 6 | 0.0851 | 0.2362 | yes | yes |
| F-actin | 19 | H3 | 11 | 0.0950 | 0.2415 | yes | yes |
| F-actin | 19 | H4 | 6 | 0.1326 | 0.3571 | yes | yes |
| F-actin | 19 | H5 | 3 | 0.1390 | 0.3536 | yes | yes |
| F-actin | 19 | H6 | 2 | 0.1724 | 0.2529 | yes | yes |
| F-actin | 37 | H1 | 2 | 0.1838 | 0.2947 | yes | yes |
| F-actin | 37 | H2 | 6 | 0.1011 | 0.2329 | yes | yes |
| F-actin | 37 | H3 | 11 | 0.1245 | 0.2578 | yes | yes |
| F-actin | 37 | H4 | 6 | 0.1451 | 0.3627 | yes | yes |
| F-actin | 37 | H5 | 3 | 0.1766 | 0.4464 | yes | yes |
| F-actin | 37 | H6 | 2 | 0.2366 | 0.3637 | yes | yes |
| F-actin | 79 | H1 | 2 | 0.2179 | 0.3879 | yes | yes |
| F-actin | 79 | H2 | 6 | 0.1620 | 0.4525 | yes | yes |
| F-actin | 79 | H3 | 11 | 0.1214 | 0.4395 | yes | yes |
| F-actin | 79 | H4 | 6 | 0.1580 | 0.3670 | yes | yes |
| F-actin | 79 | H5 | 3 | 0.2105 | 0.5719 | yes | yes |
| F-actin | 79 | H6 | 2 | 0.3292 | 0.3765 | yes | yes |
| F-actin | 259 | H1 | 2 | 0.2796 | 0.4262 | yes | yes |
| F-actin | 259 | H2 | 6 | 0.2095 | 0.4883 | yes | yes |
| F-actin | 259 | H3 | 11 | 0.1461 | 0.4418 | yes | yes |
| F-actin | 259 | H4 | 6 | 0.0967 | 0.3362 | yes | yes |
| F-actin | 259 | H5 | 3 | 0.2561 | 0.5242 | yes | yes |
| F-actin | 259 | H6 | 2 | 0.2855 | 0.4347 | yes | yes |
| Nuclei | 19 | H1 | 2 | 0.1550 | 0.1837 | yes | no, excluded |
| Nuclei | 19 | H2 | 6 | 0.1178 | 0.2906 | yes | no, excluded |
| Nuclei | 19 | H3 | 11 | 0.1358 | 0.1448 | yes | no, excluded |
| Nuclei | 19 | H4 | 6 | 0.1667 | -0.0691 | no | no, excluded |
| Nuclei | 19 | H5 | 3 | 0.1262 | 0.0733 | no | no, excluded |
| Nuclei | 19 | H6 | 2 | 0.1439 | 0.1391 | no | no, excluded |
| Nuclei | 37 | H1 | 2 | 0.0918 | 0.2553 | yes | yes |
| Nuclei | 37 | H2 | 6 | 0.1233 | 0.3277 | yes | yes |
| Nuclei | 37 | H3 | 11 | 0.1237 | 0.1699 | yes | yes |
| Nuclei | 37 | H4 | 6 | 0.1598 | 0.2284 | yes | yes |
| Nuclei | 37 | H5 | 3 | 0.1171 | 0.3192 | yes | yes |
| Nuclei | 37 | H6 | 2 | 0.1591 | 0.2032 | yes | yes |
| Nuclei | 79 | H1 | 2 | 0.1694 | 0.2889 | yes | yes |
| Nuclei | 79 | H2 | 6 | 0.1616 | 0.3132 | yes | yes |
| Nuclei | 79 | H3 | 11 | 0.0472 | 0.2952 | yes | yes |
| Nuclei | 79 | H4 | 6 | 0.1367 | 0.1546 | yes | yes |
| Nuclei | 79 | H5 | 3 | 0.1650 | 0.2919 | yes | yes |
| Nuclei | 79 | H6 | 2 | 0.1383 | 0.2771 | yes | yes |
| Nuclei | 259 | H1 | 2 | 0.1367 | 0.3199 | yes | yes |
| Nuclei | 259 | H2 | 6 | 0.1374 | 0.3697 | yes | yes |
| Nuclei | 259 | H3 | 11 | 0.0779 | 0.2435 | yes | yes |
| Nuclei | 259 | H4 | 6 | 0.0490 | 0.2117 | yes | yes |
| Nuclei | 259 | H5 | 3 | 0.2489 | 0.2800 | yes | yes |
| Nuclei | 259 | H6 | 2 | 0.0552 | 0.3437 | yes | yes |

Rows give, for each target, receptive field, and held-out imaging day, the number of optical sections and the median residual correlation at Step 1 and at Step 5, whether the fold passes (Step 5 positive and above Step 1), and whether the setting is admissible. All six folds must pass for a setting to be admissible. The one setting that failed, nuclei at 19 pixels, is marked as excluded.

**Supplementary Table 18 |** Definitions and settings of the controlled alterations

| Family | Definition | Settings | Number of settings | Rescaled |
|---|---|---|---|---|
| Unaltered image (control) | Control: the unaltered ground truth, scored against itself. | 0 | 1 | no |
| Radial redistribution | Ground truth within $M$ multiplied by $\exp(-\alpha\rho)$, where $\rho$ is the radial coordinate (0 at the rim, 1 at the deepest point), then rescaled to the ground truth's total intensity within $M$; $\alpha > 0$ moves intensity towards the rim and $\alpha < 0$ towards the core. | -2, -1, -0.5, 0.5, 1, 2, 3 | 7 | yes |
| Structure replacement | Ground truth within $M$ blended with its own mean intensity in 64 bins of $\rho$, as $(1 - f) \times$ ground truth $+ f \times$ that profile at fraction $f$, then rescaled to the ground truth's total intensity within $M$; at $f = 1$ the image within $M$ varies with $\rho$ alone. | 0.25, 0.5, 0.75, 1 | 4 | yes |
| Amplitude scaling | Ground truth within $M$ multiplied by a constant factor, without rescaling. | 0.5, 0.8, 1.25, 2 | 4 | no |
| Blur | Whole image convolved with an isotropic Gaussian of standard deviation $\sigma$ pixels, then rescaled within $M$ to the ground truth's total intensity there. | 1, 2, 4, 8 | 4 | yes |
| Additive noise | Zero-mean Gaussian noise added within $M$, its standard deviation the stated multiple of the ground truth's within $M$; negative values set to zero, without rescaling. | 0.1, 0.25, 0.5, 1 | 4 | no |

Rows give, for each family of alteration, the operation applied to the ground-truth image, its settings, their number, and whether the altered image was rescaled to the total intensity of the ground-truth image within $M$. The unaltered image is listed first as a control.

**Supplementary Table 19 |** Spheroids that contributed two optical sections

| Cell type | Imaging day | Sections | Acquisition | Separation along the optical axis, µm | Interval between acquisitions | Section kept for the model trained on one section per spheroid |
| --- | --- | --- | --- | --- | --- | --- |
| hMSC | H3 | HM023, HM024 | one z-stack | 24.30 | | HM023 |
| hMSC | H3 | HM026, HM027 | one z-stack | 16.20 | | HM026 |
| hMSC | H4 | HM009, HM010 | imaged twice, single-plane scans | | 76 s | HM009 |
| MC3T3-E1 | M6 | MC016, MC017 | one z-stack | 14.28 | | |
| MC3T3-E1 | M7 | MC051, MC052 | imaged twice, z-stacks | | 41 min | |

Rows give, for each spheroid that contributed two optical sections, the cell type, the imaging day, and the two sections. The two sections were exported from one z-stack, or the spheroid was imaged twice. For a z-stack, the separation along the optical axis is the difference between the plane numbers of the two sections multiplied by the spacing between planes. For a spheroid imaged twice, the interval is the time between the two acquisitions. The last column gives the hMSC section kept for the model trained on one section per spheroid (Supplementary Table 4). A blank cell marks a quantity that does not apply.

**Supplementary Table 20 |** Results counted by optical section and by spheroid

| Cell type | Quantity | Initialisation | By section | By spheroid | Lowest across the choices | Highest across the choices | Choices |
|---|---|---|---|---|---|---|---|
| MC3T3-E1 | Sections, or spheroids | 0 | 11 | 9 | 9 | 9 | 4 |
| MC3T3-E1 | F-actin: error in radial placement | 0 | 4.4839 | 4.4839 | 4.0109 | 4.6994 | 4 |
| MC3T3-E1 | Nuclei: error in radial placement | 0 | 0.6392 | 0.6392 | 0.6147 | 0.6482 | 4 |
| MC3T3-E1 | F-actin: median ground-truth shell-to-core ratio | 0 | 0.8843 | 0.8843 | 0.7986 | 0.8843 | 4 |
| MC3T3-E1 | F-actin: median predicted shell-to-core ratio | 0 | 6.9517 | 5.3636 | 5.3636 | 5.3636 | 4 |
| MC3T3-E1 | Nuclei: median ground-truth shell-to-core ratio | 0 | 0.7618 | 0.7902 | 0.6032 | 0.8196 | 4 |
| MC3T3-E1 | F-actin: median residual correlation | 0 | 0.3476 | 0.3476 | 0.3476 | 0.3476 | 4 |
| MC3T3-E1 | Nuclei: median residual correlation | 0 | 0.4410 | 0.4421 | 0.4410 | 0.4421 | 4 |
| MC3T3-E1 | F-actin: predictions with the shell-to-core ratio above the ground truth | 0 | 11 | 9 | 9 | 9 | 4 |
| MC3T3-E1 | F-actin: predictions with a gain in residual correlation over the outline-only model | 0 | 10 | 8 | 8 | 9 | 4 |
| MC3T3-E1 | Nuclei: predictions with a gain in residual correlation over the outline-only model | 0 | 10 | 8 | 8 | 8 | 4 |
| MC3T3-E1 | F-actin: Spearman correlation of the predicted shell-to-core ratio with the ground truth | 0 | 0.7909 | 0.8167 | 0.7667 | 0.8167 | 4 |
| MC3T3-E1 | F-actin: Spearman correlation of the predicted shell-to-core ratio with the outline-only model | 0 | 0.7727 | 0.8167 | 0.8000 | 0.8167 | 4 |
| MC3T3-E1 | Nuclei: Spearman correlation of the predicted shell-to-core ratio with the ground truth | 0 | 0.8182 | 0.8333 | 0.7833 | 0.8667 | 4 |
| MC3T3-E1 | Nuclei: Spearman correlation of the predicted shell-to-core ratio with the outline-only model | 0 | 0.8091 | 0.9167 | 0.8500 | 0.8667 | 4 |
| MC3T3-E1 | F-actin: predictions within the range of the ground truth | 0 | 3 | 3 | 3 | 3 | 4 |
| MC3T3-E1 | Nuclei: predictions within the range of the ground truth | 0 | 8 | 6 | 6 | 6 | 4 |
| MC3T3-E1 | F-actin: error in radial placement, lowest of the ten initialisations | 0 to 9 | 2.0696 | 1.8766 | 1.8766 | 1.8766 | 4 |
| MC3T3-E1 | F-actin: error in radial placement, highest of the ten initialisations | 0 to 9 | 4.8260 | 4.4839 | 4.0241 | 4.8680 | 4 |
| MC3T3-E1 | F-actin: error in radial placement, median of the ten initialisations | 0 to 9 | 3.4103 | 3.4591 | 3.1941 | 3.6665 | 4 |
| MC3T3-E1 | Nuclei: error in radial placement, lowest of the ten initialisations | 0 to 9 | 0.4539 | 0.4539 | 0.4313 | 0.4539 | 4 |
| MC3T3-E1 | Nuclei: error in radial placement, highest of the ten initialisations | 0 to 9 | 1.0287 | 0.9351 | 0.8159 | 1.0287 | 4 |
| MC3T3-E1 | Nuclei: error in radial placement, median of the ten initialisations | 0 to 9 | 0.5991 | 0.6650 | 0.5254 | 0.6873 | 4 |
| hMSC | Sections, or spheroids | 0 | 30 | 27 | 27 | 27 | 8 |
| hMSC | F-actin: median residual correlation, full-brightfield model | 0 | 0.4785 | 0.4791 | 0.4778 | 0.4791 | 8 |
| hMSC | F-actin: median residual correlation, outline-only model | 0 | 0.1617 | 0.1615 | 0.1604 | 0.1657 | 8 |
| hMSC | F-actin: predictions in which the full-brightfield model exceeds the outline-only model | 0 | 30 | 27 | 27 | 27 | 8 |
| hMSC | Nuclei: median residual correlation, full-brightfield model | 0 | 0.3332 | 0.3392 | 0.3273 | 0.3392 | 8 |
| hMSC | Nuclei: median residual correlation, outline-only model | 0 | 0.1268 | 0.1232 | 0.1189 | 0.1232 | 8 |
| hMSC | Nuclei: predictions in which the full-brightfield model exceeds the outline-only model | 0 | 30 | 27 | 27 | 27 | 8 |
| hMSC | F-actin: median ground-truth shell-to-core ratio | 0 | 6.5081 | 6.5406 | 6.2176 | 6.5406 | 8 |
| hMSC | Nuclei: median ground-truth shell-to-core ratio | 0 | 0.7725 | 0.7175 | 0.7175 | 0.7410 | 8 |
| hMSC | F-actin: median gain in residual correlation within the outer shell, Step 1 to Step 5 | 0 | 0.3090 | 0.3039 | 0.3039 | 0.3074 | 8 |
| hMSC | F-actin: median gain in residual correlation within the core, Step 1 to Step 5 | 0 | 0.0428 | 0.0478 | 0.0447 | 0.0478 | 8 |
| hMSC | F-actin: relative core residual SD, per cent | 0 | 28.5374 | 25.6340 | 25.6340 | 26.9101 | 8 |
| hMSC | Nuclei: relative core residual SD, per cent | 0 | 40.1456 | 38.4308 | 38.4308 | 41.2212 | 8 |
| hMSC | F-actin: median change in residual correlation, Steps 3 to 4 | 0 | 0.3592 | 0.3659 | 0.3524 | 0.3659 | 8 |
| hMSC | F-actin: median change in residual correlation, Steps 4 to 5 | 0 | 0.0598 | 0.0487 | 0.0487 | 0.0585 | 8 |
| hMSC | Nuclei: median change in residual correlation, Steps 3 to 4 | 0 | 0.1577 | 0.1475 | 0.1475 | 0.1678 | 8 |
| hMSC | Nuclei: median change in residual correlation, Steps 4 to 5 | 0 | 0.1963 | 0.1819 | 0.1753 | 0.1819 | 8 |
| hMSC | F-actin: Spearman correlation of the predicted with the ground-truth shell-to-core ratio, full-brightfield model | 0 | 0.6254 | 0.6288 | 0.5568 | 0.6557 | 8 |
| hMSC | F-actin: Spearman correlation of the predicted with the ground-truth shell-to-core ratio, outline-only model | 0 | 0.5826 | 0.5855 | 0.5232 | 0.6551 | 8 |

| Cell type | Quantity | Initialisation | By section | By spheroid | Lowest across the choices | Highest across the choices | Choices |
| --- | --- | --- | --- | --- | --- | --- | --- |
| hMSC | Nuclei: Spearman correlation of the predicted with the ground-truth shell-to-core ratio, full-brightfield model | 0 | 0.8656 | 0.8803 | 0.8626 | 0.9127 | 8 |
| hMSC | Nuclei: Spearman correlation of the predicted with the ground-truth shell-to-core ratio, outline-only model | 0 | 0.6463 | 0.6618 | 0.6148 | 0.7051 | 8 |
| hMSC | F-actin: median Pearson correlation | 0 | 0.7188 | 0.7132 | 0.7131 | 0.7243 | 8 |
| hMSC | F-actin: median SSIM | 0 | 0.5632 | 0.5611 | 0.5611 | 0.5652 | 8 |
| hMSC | F-actin: median NRMSE | 0 | 0.1444 | 0.1453 | 0.1443 | 0.1453 | 8 |

Rows give, for MC3T3-E1 and hMSC, each result counted by optical section and by spheroid. ATDC5 is not listed, since no ATDC5 spheroid contributed two sections. The MC3T3-E1 rows give transfer results, and the hMSC rows give held-out predictions. Initialisation 0 is the primary initialisation, and 0 to 9 marks the lowest, the highest, or the median over the ten initialisations. For the count by spheroid, the values of the two sections of each spheroid were averaged before the median or the count was taken. Shell-to-core ratios and standard deviations were averaged on a logarithmic scale, and correlations and conventional scores arithmetically. The last three columns give the lowest and the highest value over every choice of one section per spheroid, and the number of choices. In the rows that hold counts, the by-section column counts sections and the next three columns count spheroids.